\documentclass[letterpaper,journal]{IEEEtran}
\usepackage{amsmath}
\usepackage{algorithm, algorithmic}
\usepackage{textcomp}
\usepackage[cmintegrals]{newtxmath}
\usepackage{listings}
\usepackage{comment}
\usepackage{bm}
\usepackage{array}
\usepackage[caption=false,font=normalsize,labelfont=sf,textfont=sf]{subfig}
\usepackage{stfloats}
\usepackage{url}
\usepackage{verbatim}
\usepackage{graphicx}
\usepackage{booktabs}       
\usepackage{tabularx}
\usepackage{colortbl}
\usepackage{soul}
\usepackage{float}
\usepackage[table]{xcolor}
\usepackage{tikz}
\usetikzlibrary{arrows.meta,positioning,calc}
\usepackage{ragged2e} 
\usepackage{siunitx}
\DeclareSIUnit{\RPM}{RPM}
\DeclareSIUnit{\FPS}{FPS}
\DeclareSIUnit{\pp}{pp}
\DeclareSIUnit{\dBSPL}{dB\,SPL}
\DeclareSIUnit{\decade}{decade}
\DeclareSIUnit{\octave}{octave}
\DeclareSIUnit{\file}{file}
\DeclareSIUnit{\GB}{GB}
\DeclareSIUnit{\MB}{MB}
\DeclareSIUnit[quantity-product = {}]{\percent}{\%}
\usepackage[backend=biber, style=ieee, sorting=none]{biblatex}
\AtBeginBibliography{\footnotesize\setlength{\bibitemsep}{0.2ex}\setlength{\parsep}{0ex}}
\DeclareBibliographyAlias{standard}{manual}
\DeclareSourcemap{
  \maps[datatype=bibtex]{
    \map{
      \step[fieldset=file, null]
    }
    \map{
      \step[fieldsource=doi, final]
      \step[typesource=online, typetarget=unpublished]
      \step[fieldset=url, null]
      \step[fieldset=urldate, null]
    }
  }
}

\usepackage[hidelinks]{hyperref} 
\usepackage[nohyperlinks,printonlyused]{acronym}

\newcolumntype{L}{>{\RaggedRight\arraybackslash}X}
\graphicspath{{./figures/}}
\begin{document}

\title{CARLAcoustics: An Open-Source, Modular Approach to Dynamic Acoustic Generation for the CARLA Simulator}

\author{Patrick Rebling, Lino Merz, Philipp Nenninger, Reiner Kriesten \\
	Institute of Energy Efficient Mobility \\
	Karlsruhe University of Applied Sciences \\
	\texttt{\{patrick.rebling, meli1011, philipp.nenninger, reiner.kriesten\}@h-ka.de}
}

\markboth{}%
{Rebling \MakeLowercase{\textit{et al.}}: CARLAcoustics}

\maketitle

\begin{abstract}
	\boldmath
	Driving simulators model visual rendering and dynamics in detail, yet vehicle and traffic acoustics remain largely absent. Because \ac{CARLA} lacks native audio, researchers must run silent simulations or maintain custom engine forks. We present CARLAcoustics, a modular client-side framework that adds dynamic vehicle and environmental audio to CARLA via its Python \ac{API} and \ac{OpenAL} without modifying simulator source code. CARLAcoustics maps telemetry to combustion and electric powertrains, tire-pavement contact, wind, Doppler shifts, and semantic ambient zones, and approximates cabin attenuation with a two-stage biquad filter. Evaluation covers three parts: (1)~pitch-resampled engine harmonic verification and single-vehicle cabin calibration (\qty{3.52}{\dB} \ac{RMSE} over \qty{100}{\Hz}--\qty{16}{\kHz}, tied with a single high-shelf stage while the \qty{45}{\Hz} peaking stage lowers \qty{40}{\Hz}--\qty{16}{\kHz} error from \num{4.65} to \qty{4.08}{\dB}, plus filter-before-resampling drift analysis); (2)~co-hosted runtime benchmarks up to \num{50} spawned vehicles (\num{10}-vehicle render cap), giving \qty{5.13}{\ms} median and \qty{6.91}{\ms} p95 client main-loop execution time (not end-to-end audio latency) at \qty{14.2}{\Hz} traffic-state refresh, and \qty{1.27}{\ms}/\qty{6.85}{\ms} perspective switches; and (3)~an exploratory fixed-order online perception study ($N = 52$), where out-of-view hazard identification was higher for audio-enabled than preceding silent clips, pure-audio lateral localization exceeded chance, and highway speed estimates shifted upward from visual underestimation, with asymmetric front--back ambiguity under static generic \acp{HRTF}. MIT-licensed code and open-licensed demonstration audio assets are available at \url{https://git.ieem-ka.de/simulator-environments/carlaverse/carlacoustics}.
\end{abstract}


\acresetall

\section{Introduction}
\label{sec:introduction}

The open-source \ac{CARLA} simulator \cite{dosovitskiyCARLAOpenUrban2017} is a standard platform for \ac{AD} and \ac{HITL} mobility research \cite{pendletonPerceptionPlanningControl2017, schwartingPlanningDecisionMakingAutonomous2018}. Despite its mature visual, physics, and optical sensor pipelines, stock \ac{CARLA} ships without native vehicle or traffic audio and exposes no client-side audio \ac{API}. Community requests for built-in acoustic support have remained open for several years \cite{carla_issue_1787}. Researchers who need vehicle sound must either accept silent client views or maintain custom C++ forks of \ac{CARLA}'s Unreal Engine server, which complicates upgrades across simulator releases.

This acoustic gap matters because driving relies on auditory cues alongside vision \cite{kemenyEvaluatingPerceptionDriving2003, stantonStateofscienceSituationAwareness2017, prpicPerspectiveReviewRole2024}. Although the human horizontal visual field spans roughly \qty{200}{\degree} \cite{dagnelieVisualProstheticsPhysiology2011, strasburgerPeripheralVisionPattern2011}, and desktop setups restrict this view even further, cameras and human vision remain constrained by line of sight. Horns, emergency sirens, tire noise, and approaching powertrains alert drivers to hazards outside the forward view or behind visual occlusions \cite{hoMultisensoryDriverImplications2008}. Inside the cabin, engine, tire, and wind sounds also provide continuous velocity feedback; when these cues are missing or attenuated, drivers in simulators systematically underestimate speed and adopt less consistent speed control \cite{mullenSimulatorValidityBehaviours2011, prpicPerspectiveReviewRole2024, meratDrivingSimulatorStudy2011, hellierInfluenceAuditoryFeedback2011}.

This paper introduces CARLAcoustics, a modular client-side framework that reconstructs vehicle and environmental audio for \ac{CARLA} using standard Python client telemetry and \ac{OpenAL}. Because audio synthesis and spatialization execute in an external client process rather than inside the \ac{CARLA} server, the framework requires no modifications to simulator source code, avoiding custom Unreal Engine builds and remaining drop-in compatible with stock \ac{CARLA} releases. Its synthesis pipeline combines kinematic drivetrain reconstruction with sample-based modulation of combustion and electric powertrains, tire-pavement rolling contact, aeroacoustic wind, native 3D Doppler shifts, semantic ambient zones, and a lightweight biquad approximation of airborne cabin damping. The implementation is developed and tested on Microsoft Windows 10/11 with \ac{CARLA}~0.9.16; while its software dependencies are cross-platform and the client-side architecture could in future work be extended toward virtual microphone-array rendering for machine-hearing research \cite{schulzHearingWhatYou2021, marchegianiHowWellCan2022}, the present study focuses on system architecture, acoustic verification and calibration, runtime characterization, and human multimedia perception.

Specifically, the contributions of this paper are:
\begin{enumerate}
	\item \textbf{Decoupled Client-Side Audio Architecture:} An open-source Python and \ac{OpenAL} framework for \ac{CARLA} that synthesizes and spatializes ego-vehicle, multi-agent traffic, and semantic environmental audio from standard client telemetry without modifying the simulator core, incorporating a right-handed coordinate basis transformation, shared in-memory \ac{PCM} buffer caching, and pre-staged perspective asset pools.
	\item \textbf{Telemetry-Driven Synthesis and Cabin Filtering Specification:} Explicit, reproducible mathematical mappings from \ac{CARLA} vehicle states to combustion and electric powertrain layers, tire-road and wind noise, emergency siren priority overrides, and a two-biquad airborne cabin attenuation cascade, together with an explicit characterization of its approximations and pitch-resampling interactions.
	\item \textbf{Multi-Level Technical and Perceptual Evaluation:} Harmonic order verification against a reference engine synthesizer, single-vehicle in-situ sweep calibration and baseline comparison of the cabin filter, soft-real-time runtime characterization up to \num{50} spawned vehicles (\num{10}-vehicle rendered cap), and an exploratory online multimedia perception study ($N = 52$) examining hazard detection, lateral and front--back localization, perceived realism, and speed estimation.
\end{enumerate}

The remainder of this paper is organized as follows. Section~\ref{sec:background} reviews the role of auditory feedback in driving simulation, the physical sound-generation mechanisms of road vehicles, and existing simulator audio architectures. Section~\ref{sec:framework} details the CARLAcoustics software design, spatial coordinate formulation, synthesis equations, channel budgeting, and cabin \ac{DSP} pipeline. Section~\ref{sec:eval_obj} presents engine harmonic verification, cabin filter calibration and pitch-shift analysis, and runtime benchmarks. Section~\ref{sec:eval_sub} reports the exploratory multimedia perception study ($N = 52$) and its methodological scope, Section~\ref{sec:con} summarizes conclusions and priorities for future work, and Appendices~\ref{app:nomenclature}--\ref{app:survey} provide the symbol nomenclature alongside extended calibration, runtime, and study reporting details.

\section{Background and State of the Art}
\label{sec:background}

This section establishes three design considerations for simulator audio: the perceptual role of sound, the physical mechanisms needed for vehicle synthesis, and the integration trade-offs of available audio backends.

\subsection{The Psychophysics of Driving: Why Sound Matters}

Auditory feedback complements vision in speed perception, spatial awareness, and immersion \cite{kemenyEvaluatingPerceptionDriving2003, prpicPerspectiveReviewRole2024, blauertSpatialHearingPsychophysics1996}. The literature below motivates dynamic vehicle acoustics in simulation and outlines adjacent application domains; the present paper focuses on driver-oriented client integration and multimedia perception rather than closed-loop driving, pedestrian trials, or virtual microphone-array rendering.

\subsubsection{Auditory Feedback and Speed Perception}

Engine, tire, and wind sounds provide continuous auditory cues to vehicle speed. Video-based speed-choice studies associate attenuated in-cabin noise with faster preferred driving speeds \cite{horswillDevelopmentValidationApplication1999, prpicPerspectiveReviewRole2024}, and driving-game experiments report higher speeds and more violations when engine feedback is absent or quiet, even with a visible speedometer \cite{hellierInfluenceAuditoryFeedback2011}. Similarly, target-speed tasks without a speedometer show less consistent speed control when vehicle noise is removed, particularly at higher target speeds \cite{meratDrivingSimulatorStudy2011}. Together, these studies motivate reproducing telemetry-coupled pitch and level variations rather than treating audio as a static background layer.

\subsubsection{Simulator Sickness and Sensory Conflict Theory}

Sensory conflict theory links motion sickness to mismatches between incoming sensory signals and internal motion expectations \cite{reasonMotionSickness1975}, a mismatch that is prominent in fixed-base simulators where visual motion lacks matching vestibular cues \cite{wojciechowskiSensoryConflictSimulator2024}. Although spatial audio does not eliminate this underlying visuo-vestibular conflict, studies reporting auditory influences on presence, perceived self-motion, and visually induced motion sickness motivate temporally coherent vehicle soundscapes \cite{larsson2004perception, keshavarzDemonstratingPotentialDynamic2014, gil-carvajalDrivingSimulatorUsing2024}.

\subsubsection{Vulnerable Road Users and Regulatory Acoustic Requirements}

Pedestrian- and cyclist-in-the-loop research extends acoustic requirements outside the cabin, where traffic sounds aid judgments of approaching vehicles under restricted visibility \cite{machadoCARMEnCARlaBasedMultiAgent2026, reblingHighlyModularImmersiveHumanintheLoop2025}. Vehicle electrification further motivates reproducing mandatory low-speed acoustic warning signals \cite{unece_r138}, and experimental work showing that warning-source placement affects detection highlights the relevance of 3D spatial rendering \cite{achtemeierSuperiorSideSound2020}. These findings point toward future multi-listener and regulatory warning-sound extensions beyond the driver-centered scope of the present study.

\subsubsection{Machine Hearing: Future Acoustic Sensor Simulation}

Acoustic sensing also offers a complementary modality for automated vehicles when optical sensors face occlusion \cite{marchegianiHowWellCan2022}. Real-world microphone-array studies demonstrate vehicle localization around visually obstructed intersections \cite{schulzHearingWhatYou2021} as well as emergency-siren detection \cite{sunEmergencyVehiclesAudio2021}. Because urban diffraction and reflections affect physical microphone-array recordings differently than direct-path listener rendering, CARLAcoustics currently focuses on human-listener audio, with physically grounded propagation and virtual sensor arrays left as future extensions.

\subsection{Approaches to Vehicle Sound Synthesis and Acoustic Source Mechanics}
\label{sec:acoustic-modelling}

To reproduce realistic audio cues, driving simulators require synthesis techniques that reflect the underlying physical generation mechanisms while maintaining real-time execution.

\subsubsection{Physics-Based vs. Sample-Based Synthesis}

Vehicle sound synthesis research generally falls into two categories: procedural physical modeling and sample-based synthesis.

Procedural physical modeling generates sound by solving differential equations related to combustion chamber thermodynamics, structural mechanical vibrations, and fluid dynamics \cite{biesEngineeringNoiseControl2017}. Examples of procedural physical modeling include waveguide synthesis and numerical finite-element solvers. While this approach allows for continuous dynamic variability and eliminates the need for recordings, it can be computationally demanding, particularly when many concurrent sound sources (e.g., an entire traffic population) must be synthesized. In complex simulation platforms like \ac{CARLA}, which manage extensive graphics rendering, sensor pipelines, and agent logic, such solvers compete for the same computational resources. Furthermore, physical models require detailed engine and vehicle parameters (e.g., combustion chamber geometry, intake and exhaust layout) that are typically not available for the generic vehicle blueprints of an open-source simulator, and their tuning toward a specific target vehicle sound is laborious.

Sample-based synthesis, which employs granular and wavetable techniques, is widely adopted for interactive real-time simulations. This method captures field recordings of vehicles across calibrated operational states, such as steady rotational speeds and loads, and dynamically modulates buffer pitch, gain, and spectral filtering according to live vehicle telemetry. For research simulators, this approach offers two practical advantages: it preserves the nonlinear harmonic textures and resonances of recorded real-world acoustic phenomena, and its pitch-shifting and buffer-mixing operations impose substantially lower \ac{CPU} overhead than numerical solvers, preserving compute resources for physics, graphics, and sensor rendering.

\subsubsection{Automotive Acoustic Source Decomposition and Physical Mechanics}
\label{chp:drive_noise}

To establish a physically grounded acoustic representation, simulation architectures draw on the theoretical and empirical principles of automotive acoustics. Rather than treating a vehicle as an indivisible monolithic sound emitter, realistic modeling decomposes exterior and interior vehicle emissions into discrete, coupled physical mechanisms \cite{zellerHandbuchFahrzeugakustikGrundlagen2018}. From a computational perspective, this decomposition is advantageous for real-time simulation. Decoupling individual acoustic drivers, such as crankshaft rotation, rolling contact, and aerodynamic turbulence, allows each domain to be governed by lightweight kinematic telemetry variables instead of computationally expensive numerical multiphysics solvers.

Specifically, we decompose the vehicle acoustic environment into five primary physical emission domains: (1) \ac{ICE} powertrain mechanics, (2) \ac{EV} traction motor and inverter harmonics, (3) \ac{TPIN}, (4) turbulent aeroacoustic boundary layers, and (5) salient active signaling cues subjected to kinematic Doppler shifts. The governing mechanisms and scaling variables of each domain are described below and summarized in Table~\ref{tab:acoustic_sources}.

\paragraph{Internal Combustion Engine Powertrain}
In conventional vehicles, the \ac{ICE} constitutes a primary sound source, governed by engine load, normalized throttle position $u_{\mathrm{th}} \in [0, 1]$, and crankshaft rotational speed $n$ (in $\text{min}^{-1}$ or \ac{RPM}). Thermomechanical combustion cycles generate periodic gas-pressure pulses through the intake and exhaust tracts, while reciprocating piston slap and valve-train mechanics contribute structural impact noise \cite{zellerHandbuchFahrzeugakustikGrundlagen2018}. Radiated acoustic power $P_{\text{ac}}$ scales nonlinearly with rotational speed ($P_{\text{ac}} \propto n^k$, empirically $k \approx 3\text{--}4$) and engine load. In the frequency domain, \ac{ICE} emissions exhibit pronounced harmonic structures governed by engine firing orders
\begin{equation}
	f_i = i \cdot \frac{n}{60}
\end{equation}
where $i$ is the order index and the resulting frequencies scale with engine speed $n$ and cylinder count $N_{\text{cyl}}$. As rotational speed rises, fundamental firing frequencies and their harmonics shift upward proportionally, altering both spectral centroid and \ac{SPL}.

\paragraph{Electric Vehicle Powertrain}
Unlike internal combustion vehicles, \acp{EV} lack cyclic combustion pulses, making high-frequency electromagnetically excited acoustic noise from the traction motor and power inverter prominently perceptible \cite{tschoekeElektrifizierungAntriebsstrangsGrundlagen2019}. Radial electromagnetic forces acting across the stator teeth and rotor air gap (radial Maxwell stress waves) induce structural deformations of the stator core, radiating tonal slotting and pole harmonic frequencies $f_{\text{slot}}$ that scale with rotor rotational speed $n$, slot/pole count $N_{\text{slots}}$, and fundamental electrical inverter frequency $f_{\text{fund}}$ \cite{tschoekeElektrifizierungAntriebsstrangsGrundlagen2019}. Furthermore, inverter \ac{PWM} carrier switching generates discrete harmonic sidebands (\qty{2}{\kHz} to \qty{16}{\kHz}). At velocities below \qty{20}{\km\per\hour}, \ac{UNECE} Regulation No.~138 mandates an \ac{AVAS} to alert pedestrians \cite{unece_r138}.

\paragraph{Tire-Pavement Interaction Noise}
At vehicle velocities exceeding approximately \qtyrange{30}{50}{\km\per\hour} for passenger cars (depending on drivetrain load, and at even lower speeds for electric vehicles), \ac{TPIN} surpasses powertrain noise as the dominant exterior acoustic emitter \cite{zellerHandbuchFahrzeugakustikGrundlagen2018, nowakSoundSourceIdentification2023}. \ac{TPIN} arises from two coupled physical mechanisms reinforced by geometric amplification \cite{zellerHandbuchFahrzeugakustikGrundlagen2018, nowakSoundSourceIdentification2023}. First, mechanical tire vibrations driven by tread block impact, road surface texture excitation, running deflections, and tread adhesion (stick-slip and stick-snap effects) excite radial and tangential carcass modes that radiate predominantly in the low-to-mid frequency range (e.g., modeled up to \qty{600}{\Hz} \cite{nowakSoundSourceIdentification2023} and extending to roughly \qty{1}{\kHz} \cite{zellerHandbuchFahrzeugakustikGrundlagen2018}). Second, rapid compression and expansion of air within cavities between the tread pattern and pavement at the leading and trailing contact-patch edges generate higher-frequency aerodynamic air-pumping noise, with overall tire-pavement noise and groove resonances peaking around \qty{700}{\Hz} to \qty{1}{\kHz}; additionally, the curvature between tire and pavement forms a horn-like geometry (the horn effect) that amplifies radiated sound on non-absorbing surfaces \cite{zellerHandbuchFahrzeugakustikGrundlagen2018, nowakSoundSourceIdentification2023}. Emitted A-weighted sound pressure levels $L_{\text{tire}}(v)$ follow an empirical logarithmic speed dependence
\begin{equation}
	L_{\text{tire}}(v) = L_{\text{tire}}(v_0) + 10a \log_{10}\frac{v}{v_0}
\end{equation}
governed by vehicle longitudinal velocity $v$, reference velocity $v_0$, and a pavement-dependent speed exponent $a$ (typically $a \approx 3$, i.e., $10a \approx \qty{30}{\dB}$, for dense asphalt and $a \approx 2.5$, or \qty{25}{\dB}, for porous pavements, up to $a \approx 3\text{--}4$ in pass-by measurements, corresponding to radiated acoustic power $P_{\text{tire}} \propto v^3$ for $a = 3$) \cite{zellerHandbuchFahrzeugakustikGrundlagen2018, nowakSoundSourceIdentification2023}.

\paragraph{Aeroacoustics (Wind Noise)}
Aeroacoustic emissions originate from turbulent boundary layer flow separation around exterior vehicle geometry, particularly A-pillars, side mirrors, wheel wells, and underbody structures. Because passenger vehicles operate at low Mach numbers ($M \ll 1$), unconfined turbulent quadrupole noise ($\propto v^8$ via Lighthill's acoustic analogy \cite{lighthillSoundGeneratedAerodynamically1952}) is negligible compared to turbulent fluctuations interacting with rigid vehicle surfaces and glazing (acoustic dipoles scaling with $\propto v^6$ via Curle's analogy \cite{curleInfluenceSolidBoundaries1955}). The resulting broadband noise increases rapidly with vehicle road speed and ambient wind velocity.

\paragraph{Salient Signaling Cues and Kinematic Doppler Modeling}
Active acoustic emitters, such as emergency vehicle sirens, generate high-output frequency-modulated tonal sweeps ranging from \qty{500}{\Hz} to \qty{3}{\kHz} (wail cycles at \qtyrange{0.1}{0.5}{\Hz} and yelp cycles at \qtyrange{2}{5}{\Hz}) that reach sound pressure levels of \qtyrange{110}{120}{\dBSPL} at a reference distance of \qty{1}{\m} \cite{emergencywarninglightsanddevicesstandardscommitteeEmergencyVehicleSirens, sunEmergencyVehiclesAudio2021}. 

Spatial motion between moving vehicles and observers introduces kinematic Doppler shifts. The perceived frequency $f_L$ at the listener is governed by 3D line-of-sight velocity projections:
\begin{equation}
	\label{eq:doppler_vector}
	f_L = f_0 \left( \frac{c - \mathbf{v}_L \cdot \mathbf{u}_{SL}}{c - \mathbf{v}_S \cdot \mathbf{u}_{SL}} \right)
\end{equation}
where $f_0$ is the emitted source frequency, $c$ is the ambient speed of sound in air, $\mathbf{v}_S$ and $\mathbf{v}_L$ are the translational velocity vectors of the source and listener, and 
\begin{equation}
	\label{eq:u_sl}
	\mathbf{u}_{SL} = \frac{\mathbf{p}_L - \mathbf{p}_S}{\|\mathbf{p}_L - \mathbf{p}_S\|}
\end{equation}
is the unit line-of-sight vector directed from source position $\mathbf{p}_S$ to listener position $\mathbf{p}_L$. Accordingly, $\mathbf{v}_{L} \cdot \mathbf{u}_{SL}$ and $\mathbf{v}_{S} \cdot \mathbf{u}_{SL}$ denote the corresponding scalar radial velocity projections.

Table~\ref{tab:acoustic_sources} summarizes the five primary automotive acoustic source categories, detailing their governing physical mechanisms, characteristic spectral bands, velocity scaling exponents, and corresponding real-time synthesis architectures.
\begin{table*}[t]
	\centering
	\caption{Decomposition of Automotive Acoustic Sources, Physical Generation Mechanics, Operational Scaling Laws, and Real-Time Simulation Architectures}
	\label{tab:acoustic_sources}
	\scriptsize
	\renewcommand{\arraystretch}{1.3}
	\begin{tabularx}{\linewidth}{@{} l >{\RaggedRight}X l >{\RaggedRight}X >{\RaggedRight\arraybackslash}X @{}}
		\toprule
		\textbf{Source Category} & \textbf{Physical Generation Mechanism} & \textbf{Dominant Spectrum} & \textbf{Operational Scaling Laws} & \textbf{Literature Synthesis Approaches} \\
		\midrule
		\textbf{ICE Powertrain} & Piston combustion dynamics, valve-train mechanical impact, intake/exhaust gas pressure pulses \cite{zellerHandbuchFahrzeugakustikGrundlagen2018} & \qty{20}{\Hz}--\qty{2}{\kHz} & Harmonic engine orders $f_i = i \cdot \frac{n}{60}$; Rotational speed scaling ($P_{\text{ac}} \propto n^k$, $k \approx 3\text{--}4$) with load-dependent offset & Granular/wavetable synthesis with dynamic load-dependent pitch and gain modulation \\
		\addlinespace
		\textbf{EV Powertrain} & Radial Maxwell stress waves across stator/rotor air gap, inverter PWM carrier switching harmonics \cite{tschoekeElektrifizierungAntriebsstrangsGrundlagen2019} & \qtyrange{1}{16}{\kHz} & Rotor-slot harmonics $f_{\text{slot}} = N_{\text{slots}}\frac{n}{60} \pm 2f_{\text{fund}}$ (induction; pole/slot orders in PM); \acs{UNECE} R138 \acs{AVAS} ($v \le 20\text{\,km/h}$) \cite{unece_r138} & Additive sinusoidal/FM synthesis combined with resampled inverter switching bands \\
		\addlinespace
		\textbf{Tire-Road (TPIN)} & Tread element impact, carcass flexural waves, air-pumping, horn effect amplification (\qtyrange[retain-explicit-plus]{+10}{20}{\dB}) \cite{zellerHandbuchFahrzeugakustikGrundlagen2018, nowakSoundSourceIdentification2023} & \qty{400}{\Hz}--\qty{4}{\kHz} & Radiated level $L_{\text{tire}}(v) = L_{\text{tire}}(v_0) + 10a \log_{10}(v/v_0)$ with $a \approx 3\text{--}4$; Dominant above \qtyrange{30}{50}{\km\per\hour} & Multi-band filtered pink noise cross-faded with speed-modulated granular surface loops \\
		\addlinespace
		\textbf{Aeroacoustics} & Turbulent boundary layer flow separation at A-pillars, side mirrors, wheel wells, and underbody \cite{lighthillSoundGeneratedAerodynamically1952} & \qty{100}{\Hz}--\qty{3}{\kHz} & Quadrupole acoustic power $\propto v^8$; Surface dipole power $\propto v^6$ (dominates at $M \ll 1$) & Velocity-modulated amplitude gain stages ($\propto v^3$, power $\propto v^6$) driving \ac{IIR} filter networks \\
		\addlinespace
		\textbf{Sirens / Signaling} & Electronic (historically pneumatic) siren drivers producing wail, yelp, or two-tone patterns \cite{emergencywarninglightsanddevicesstandardscommitteeEmergencyVehicleSirens, sunEmergencyVehiclesAudio2021} & \qty{500}{\Hz}--\qty{3}{\kHz} & Kinematic 3D line-of-sight Doppler shift $f_L = f_0 (c - \mathbf{v}_L \cdot \mathbf{u}_{SL}) / (c - \mathbf{v}_S \cdot \mathbf{u}_{SL})$; \qtyrange{110}{120}{\dBSPL} at \qty{1}{\m} & Frequency-modulated periodic oscillators with dynamic per-frame pitch resampling \\
		\bottomrule
	\end{tabularx}
\end{table*}

\subsubsection{Acoustic Asset Acquisition Principles}
\label{subsubsec:audio_quality}

Translating the physical emission mechanisms summarized in Table~\ref{tab:acoustic_sources} into an operational sample-based architecture requires clean, acoustically isolated audio source assets for each decoupled component. Consequently, field acquisition requires high \ac{SNR} and careful acoustic isolation to prevent crosstalk between independent vehicle mechanisms. In particular, isolating tire-pavement rolling noise from combustion harmonics often relies on controlled on-track coast-down procedures with disengaged drivetrains \cite{predaCoastTestTheoretical2010}, while powertrain components require near-field directional capturing to attenuate extraneous reflections. Conversely, holistic pass-by and binaural cabin recordings capture composite multi-source superposition across discrete speed profiles, establishing benchmark references for empirical validation \cite{rumseySoundRecordingApplications2014}.

Prior to real-time integration, raw audio assets undergo systematic conditioning: gain normalization, corrective spectral filtering to remove background contamination, and pitch-synchronous period extraction with zero-crossing phase alignment. This helps looping sample buffers maintain continuous dynamic range and minimizes phase cancellation and boundary click artifacts when modulated across dynamic simulation states.

These physical mechanisms define the governing variables required for perceptually plausible synthesis. Section~\ref{sec:framework} describes how CARLAcoustics maps the corresponding CARLA telemetry to computationally lightweight sample-based audio layers.

\subsection{Comparative Analysis of Audio Frameworks and Spatial Engines}

Table~\ref{tab:sim_audio_extended} compares simulator audio integrations, propagation engines, and middleware. These categories solve different problems: a spatial backend does not itself provide vehicle synthesis or simulator integration. KXStudio Carla, the audio-plugin host, is also distinct from the \ac{CARLA} driving simulator \cite{carla_plugin_host, dosovitskiyCARLAOpenUrban2017}.

\begin{table*}[tp]
	\centering
	\caption{Comparative Analysis of Audio Capabilities: Commercial vs. Open Source Solutions}
	\label{tab:sim_audio_extended}
	\scriptsize
	\setlength{\tabcolsep}{4pt}
	\renewcommand{\arraystretch}{1.04}
	
	\begin{tabularx}{\linewidth}{@{} l l >{\hsize=1.25\hsize\RaggedRight}X >{\hsize=0.75\hsize\RaggedRight\arraybackslash}X @{}}
		\toprule
		\textbf{Framework} & \textbf{Engine / Tech} & \textbf{Key Features \& Limitations} & \textbf{Detailed Target Use Case} \\
		\midrule
		
		\multicolumn{4}{@{}l}{\textit{\textbf{Commercial \& Proprietary Solutions}}} \\
		\addlinespace[0.15em]
		
		VI-grade \cite{vi-gradeVISimSoundAcousticsVehicle} & VI-SimSound & 
		\textbf{Features:} Deeply integrated into the \acs{NVH} ecosystem; connects to multiple concurrent simulators. \textbf{Limitation:} Specialized, high licensing cost, often server-based. & 
		\textbf{Automotive \acs{OEM} \acs{NVH}:} Vehicle sound development and vibration analysis at major manufacturers. \\ 
		
		AVL Platforms \cite{avlAVLEXCITEMultibody} & EXCITE Acoustics & 
		\textbf{Features:} \ac{WBT}; specialized in e-motor noise simulation. \textbf{Limitation:} Computationally intensive. & 
		\textbf{Powertrain Radiation Analysis:} Simulation of sound radiation from engines and transmissions. \\
		
		AVSimulation \cite{avsimulationSCANeRAVSimulation2024} & Native + Ansys & 
		\textbf{Features:} Hybrid approach (Plug-in); Ansys integration for psychoacoustics; high-fidelity reproduction. & 
		\textbf{High-Fidelity \acs{NVH}:} Subjective evaluation of interior noise; general high-end simulation. \\
		
		Cruden Panthera \cite{crudenPantheraDrivingSimulator} & FMOD (via Unity) & 
		\textbf{Features:} Middleware integration; provides ``Vestibular Cues'' (suggests motion via audio). \textbf{Limitation:} Dependent on Unity/FMOD pipeline. & 
		\textbf{Motorsport / \ac{DIL}:} Racing simulators requiring driver feedback via sound and motion platforms. \\
		
		IPG CarMaker \cite{ipgautomotivegmbhCarMaker} & SoundMaker Prof. \cite{adletecSoundMakerProfessional} & 
		\textbf{Features:} Custom Profile Wizard for quick creation; supports networked HiL via custom \acs{OpenAL}. & 
		\textbf{Vehicle Dynamics \& HiL:} Real-time ECU testing; hardware decoupling. \\
		
		rFpro \cite{rfproAutomotiveSimulationFahrsimulation} & Wwise & 
		\textbf{Features:} Granular synthesis with ultra-low latency; Physics Binding. & 
		\textbf{Physics Binding:} Audio reacts directly to physical parameters (e.g., tire slip/grip loss). \\
		
		NVIDIA DRIVE Sim \cite{NVIDIA_DRIVE_Sim} & VRWorks Audio \cite{NVIDIA_VRWorks_2019} & 
		\textbf{Features:} Wave-based physics; models diffraction/occlusion. & 
		\textbf{Autonomous Vehicles (\acs{AV}):} Training AI models to locate acoustic signals (e.g., sirens). \\
		
		BeamNG.tech \cite{beamng_tech} & FMOD & 
		\textbf{Features:} Procedural sounds based on chassis stress; Soft-Body physics. & 
		\textbf{Crash Datasets:} Generation of data for accident scenarios; physical damage simulation. \\
		
		VTI Audio \cite{vtiSimulatorFacilities2025} & UE5 / Prop. & 
		\textbf{Features:} Specialized in road surface vibrations. Proprietary solution in UE5. & 
		\textbf{Infrastructure Research:} Haptic feedback; investigation of road surface textures. \\
		
		\midrule
		
		\multicolumn{4}{@{}l}{\textit{\textbf{Open Source \& Accessible Frameworks}}} \\
		\addlinespace[0.15em]
		
		\rowcolor{gray!15} 
		\textbf{CARLAcoustics (Ours)} & \textbf{Python + \acs{OpenAL}} & 
		\textbf{Features:} Zero-fork client-side reconstruction; telemetry-driven sample synthesis \& spatial rendering. \textbf{Limitation:} Line-of-sight point sources; perceptual cabin approximation. & 
		\textbf{Client-Side Simulator Audio:} Interactive driving scenarios, traffic soundscapes, and perceptual studies. \\ 
		
		DReyeVR \cite{silveraDReyeVRDemocratizingVirtual2022} & CarlaUE4 (0.9.13) & 
		\textbf{Features:} \ac{VR} driver interface, eye tracking, basic ego engine/gear/signal sounds. \textbf{Limitation:} Custom server-side C++ CarlaUE4 fork tied to older \ac{CARLA} release. & 
		\textbf{VR Behavioural Studies:} Driver attention and human-autonomy interaction in VR. \\
		
		CARMEn \cite{machadoCARMEnCARlaBasedMultiAgent2026} & CarlaUE4 + Steam Audio & 
		\textbf{Features:} Multi-agent \ac{XR}, binaural driver/pedestrian VR; acoustic material tags. \textbf{Limitation:} Direct server-side CarlaUE4 C++ modifications. & 
		\textbf{Multi-Agent Interaction:} Pedestrian crossing risk evaluation and driver-pedestrian interaction. \\
		
		carla\_auditory \cite{priest2025auditory} & \ac{CARLA} 0.9.15 + PulseAudio & 
		\textbf{Features:} Emergency siren sound assets; closed-loop \acs{SVM} classifier for yielding. \textbf{Limitation:} Relies on OS audio loopback interception; lacks tick sync. & 
		\textbf{Closed-Loop Siren Detection:} Validating autonomous yielding to emergency vehicles. \\
		
		CARLA \cite{dosovitskiyCARLAOpenUrban2017} & Unreal 4/5 & 
		\textbf{Features:} Underlying UE4/5 audio engine. \textbf{Limitation:} Ships without vehicle/traffic audio or client Audio \acs{API}; Python client is silent. & 
		\textbf{Open-Source \acs{AD} Research:} Standard for autonomous driving (audio unaddressed). \\
		
		\acs{LGSVL} \cite{rongLGSVLSimulatorHigh2020} & Unity & 
		\textbf{Status:} \textit{Deprecated}. \textbf{Limitation:} Relied purely on Unity Audio; requires extensive refactoring. & 
		\textbf{\acs{AD} Stack Validation:} Past validation of autonomy software stacks. \\
		
		Webots \cite{cyberboticsltd.Webots2026} & Speaker/Mic & 
		\textbf{Features:} Logical audibility checks only. \textbf{Limitation:} Low audio fidelity. & 
		\textbf{Robotics Validation:} Testing simple sensor inputs for robots. \\
		
		TrafficSoundSim \cite{damianoFrameworkAcousticSimulation2024} & Python & 
		\textbf{Features:} High Fidelity, dedicated variable-delay physics. \textbf{Limitation:} Pure audio simulation (Blind; no visual rendering or \acs{HITL}). & 
		\textbf{Acoustic Datasets:} Creation of pure audio databases for Machine Learning. \\
		
		AirSim \cite{shahAirSimHighFidelityVisual2018} & UE4 / Unity & 
		\textbf{Features:} Basic ego-car template loop. \textbf{Limitation:} Car-only engine sound toggle (muted by default \cite{airsim_settings, airsim_issue_3122}). & 
		\textbf{Drone \& Car Dynamics:} Aerial/ground simulation (audio is secondary). \\
		
		\midrule
		
		\multicolumn{4}{@{}l}{\textit{\textbf{Spatial Propagation Engines \& Middleware}}} \\
		\addlinespace[0.15em]
		
		Valve Steam Audio \cite{steamaudio2024} & Geometrical Acoustics & 
		\textbf{Features:} Ray/beam tracing (Intel Embree); dynamic \acs{BVH} mesh occlusion; pathing diffraction. & 
		\textbf{Interactive 3D / XR:} Real-time spatial acoustics for complex dynamic scenes. \\
		
		Project Acoustics \cite{ProjectAcousticsSoftware} & Wave Acoustics (\acs{FDTD}) & 
		\textbf{Features:} Offline wave equation solver; physical diffraction and resonance. \textbf{Limitation:} Pre-baked static meshes only (zero dynamic occluders). & 
		\textbf{Architectural Acoustics:} Accurate indoor/outdoor wave phenomena. \\
		
		PyRoomAcoustics \cite{scheiblerPyroomacousticsPythonPackage2018} & \acs{ISM} + Ray Tracing & 
		\textbf{Features:} Multi-channel microphone array simulation; Python \acs{DSP} algorithms. \textbf{Limitation:} High computational overhead for real-time closed loops. & 
		\textbf{Microphone Array ML:} Offline synthetic audio generation for \acs{DoA} and beamforming. \\
		
		FMOD Studio \cite{firelighttechnologiesptyltdFMOD} & Middleware (High) & 
		\textbf{Features:} Extensive modulation \acs{API}; Industry Standard. & 
		\textbf{AAA Games:} Foundation for complex integrations; no-code tools for sound designers. \\
		
		\acs{OpenAL} \cite{OpenALCrossPlatform} & \acs{API} (Low Level) & 
		\textbf{Features:} Low-overhead 3D audio \acs{API} (C/C++); spatial positioning, distance curves, Doppler, and \acs{HRTF}. & 
		\textbf{Cross-Platform:} Lightweight, platform-agnostic spatial audio solution. \\
		
		\bottomrule
	\end{tabularx}
\end{table*}

\subsubsection{The Commercial Standard vs. The Open-Source Gap}

Commercial platforms combine vehicle acoustics with specialized simulator or \ac{NVH} workflows, but their licensing and integration requirements differ from those of an inspectable, client-side research extension. Examples and their reported capabilities are summarized in Table~\ref{tab:sim_audio_extended} \cite{vi-gradeVISimSoundAcousticsVehicle, avlAVLEXCITEMultibody, crudenPantheraDrivingSimulator, rfproAutomotiveSimulationFahrsimulation, NVIDIA_DRIVE_Sim, NVIDIA_VRWorks_2019, vtiSimulatorFacilities2025}.

Open-source driving simulators provide uneven audio support. Stock \ac{CARLA} lacks the vehicle-audio pipeline addressed here; AirSim's documented engine-sound setting provides a limited ego-car loop rather than multi-agent vehicle acoustics \cite{dosovitskiyCARLAOpenUrban2017, shahAirSimHighFidelityVisual2018, airsim_settings, airsim_issue_3122}. Other approaches include \ac{LGSVL} and Webots, while standalone pass-by tools such as TrafficSoundSim target acoustic synthesis rather than an integrated visual driving task \cite{rongLGSVLSimulatorHigh2020, cyberboticsltd.Webots2026, damianoFrameworkAcousticSimulation2024}. The relevant gap is therefore not the absence of audio software, but an accessible integration of dynamic vehicle sound with standard simulator telemetry.

\subsubsection{Prior Acoustic Implementations in CARLA}

Existing CARLA extensions demonstrate several integration routes. DReyeVR adds ego-vehicle sounds through Unreal Engine source modifications \cite{silveraDReyeVRDemocratizingVirtual2022}. CARMEn integrates Steam Audio into the simulator engine for multi-agent acoustic scenes \cite{machadoCARMEnCARlaBasedMultiAgent2026}. These approaches gain access to engine-level capabilities but require maintaining a modified simulator build.

The carla\_auditory pipeline instead captures host audio for siren classification and automated yielding \cite{priest2025auditory}. Its operating-system loopback introduces a different synchronization and deployment dependency. Geometry-based Python tools can also support microphone-array synthesis, although their computational cost must be evaluated for dynamic closed-loop workloads \cite{scheiblerPyroomacousticsPythonPackage2018}. These precedents motivate separating sound generation, propagation, and simulator coupling when comparing architectures.

\subsubsection{Acoustic Propagation Engines and Spatial Solvers}

Backend selection balances propagation fidelity against integration and runtime constraints. For CARLAcoustics, the target backend must provide (1)~soft-real-time state updates (typically within \qtyrange{10}{20}{\ms}), (2)~bounded concurrent source counts under multi-agent traffic, (3)~operation without modifying the simulator core, (4)~inspectable, reusable open-source components, (5)~availability on Windows and Linux, and (6)~distance attenuation, 3D spatial positioning, Doppler shifts, and optional binaural rendering.

Steam Audio provides geometric propagation features including occlusion and diffraction-related pathing \cite{steamaudio2024}. Project Acoustics uses offline wave-based simulation and runtime probe queries, favoring precomputed scene geometry \cite{ProjectAcousticsSoftware}. PyRoomAcoustics supports image-source and ray-tracing methods for microphone-array applications \cite{scheiblerPyroomacousticsPythonPackage2018}. These capabilities are valuable, but they introduce geometry, preprocessing, or computational requirements beyond basic telemetry-driven source rendering.

\ac{OpenAL} provides the lower-level spatial cues needed by CARLAcoustics without requiring a scene-wave solver \cite{OpenALCrossPlatform}. It is therefore a practical backend for the present client-side integration, with geometric occlusion and diffraction left outside its current scope. Cross-platform backend availability should not be confused with validation of this implementation on every operating system.

\subsubsection{Architectural Paradigms: Server-Fork vs. Client-Side Reconstruction}

Table~\ref{tab:arch_comparison} summarizes the principal integration trade-off. Server-side modifications provide direct access to simulator geometry, physics, and audio graphs, but tie the acoustic pipeline to a custom engine build. A separate client reconstructs sound from public telemetry and avoids that maintenance dependency, while giving up unassisted access to engine-internal acoustic data.

Neither architecture is universally superior. CARLAcoustics selects client-side reconstruction because upgrade compatibility, bounded rendering cost, and zero-fork deployment are central requirements. Its resulting propagation and telemetry limitations are explicit parts of that engineering trade-off, rather than claims of physical equivalence to an engine-integrated solver.

\begin{table}[t]
	\centering
	\caption{Architectural Comparison: Server-Side Fork vs. Decoupled Client-Side Reconstruction}
	\label{tab:arch_comparison}
	\scriptsize
	\renewcommand{\arraystretch}{1.2}
	\begin{tabularx}{\columnwidth}{@{} >{\RaggedRight\bfseries}p{1.8cm} >{\RaggedRight}X >{\RaggedRight\arraybackslash}X @{}}
		\toprule
		\textbf{Dimension} & \textbf{Server-Side Engine Fork} & \textbf{Client-Side Reconstruction (Ours)} \\
		\midrule
		\textbf{Engine Access} & Direct access to Unreal Engine submix, rigid bodies, and mesh geometry & Telemetry API streams only (actor state vectors, transform matrices) \\
		\addlinespace
		\textbf{Fidelity Potential} & High for ray-traced mesh occlusions and diffraction & High for telemetry-driven synthesis; geometric occlusion requires approximations \\
		\addlinespace
		\textbf{Maintenance Burden} & High (divergent engine fork, merge conflicts on simulator upgrades) & Low (zero-fork, runs as standard independent client) \\
		\addlinespace
		\textbf{Portability} & Tightly bound to specific engine versions and build toolchains & Portable across CARLA releases and OS targets, provided the client \acs{API} remains stable \\
		\addlinespace
		\textbf{Core Sim Impact} & Audio rendering competes directly with physics and vision loops & Decoupled execution; no audio processing on the simulator server \\
		\bottomrule
	\end{tabularx}
\end{table}

\section{The CARLAcoustics Framework}
\label{sec:framework}
\label{sec:concept}
\label{sec:implementation}

To address the lack of native auditory feedback in \ac{CARLA} without requiring modifications to the simulator source code, we developed CARLAcoustics: a modular, client-side acoustic simulation framework. Unlike commercial solutions that require proprietary licenses or engine-level integration, CARLAcoustics operates as a decoupled Python client that leverages the low-level \ac{OpenAL} \ac{API} to deliver synchronized spatial audio with a low computational footprint. This section presents the architectural design, software structure, physics-driven synthesis pipelines, and runtime optimization strategies of the framework.

\subsection{System Architecture and Data Flow}
\label{sec:system_architecture}

As discussed in Section~\ref{sec:background}, CARLAcoustics implements the decoupled client-side reconstruction paradigm. The framework operates as an autonomous client process connected to the \ac{CARLA} server via its standard Python API, leaving the simulator core untouched. In distributed multi-simulator ecosystems such as CARLAverse \cite{reblingCARLAverseHighlyModular2026}, this decoupling is essential because independent client nodes (driving, cycling, and pedestrian) can synthesize local spatial audio on each participant's workstation against unmodified CARLA servers.

\begin{figure*}[!t]
	\begin{center}
		\includegraphics[width=0.98\textwidth]{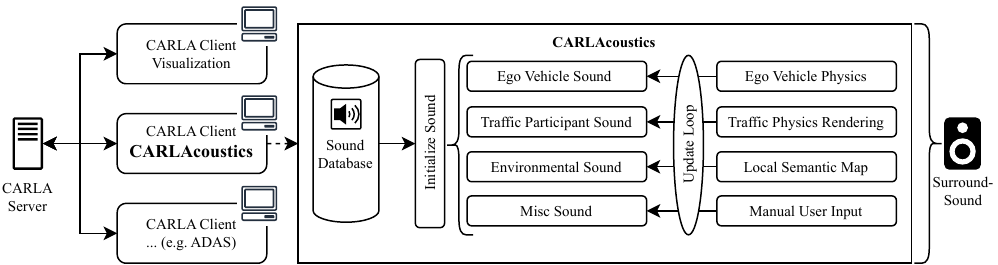}
	\end{center}
	\caption{CARLAcoustics System Architecture. The framework operates as a dedicated \ac{CARLA} client, synthesizing and spatializing audio independently of visual rendering and external clients. It initializes sound sources from an audio database and dynamically modulates them in a runtime update loop driven by physics telemetry and semantic map data to produce spatial audio.}
	\label{fig:concept_overall}
\end{figure*}

Figure~\ref{fig:concept_overall} illustrates the overall system architecture and continuous execution pipeline. The framework operates across two principal phases.

\subsubsection{Initialization Phase}

The system loads audio assets from a structured acoustic library to configure distinct modules, including ego-vehicle emissions, surrounding traffic participants, and ambient environmental soundscapes. Static vehicle parameters (such as tire dimensions, final drive ratios, and transmission gearing) are cached locally upon actor discovery to avoid redundant API polling during runtime.

\subsubsection{Dynamic Update Loop}

Coupled to the simulator via per-frame tick callbacks and a background telemetry-polling thread, the engine continuously processes incoming state streams at a configurable update rate (default \qty{100}{\Hz}, or stepped externally per simulation tick). For the ego vehicle, instantaneous velocity, throttle position, and control inputs are mapped to engine rotational speed and acoustic load regimes. For ambient traffic, relative positions and kinematic vectors drive distance-based spatial culling and native \ac{OpenAL} Doppler calculations. Simultaneously, local coordinates query a semantic map grid to trigger location-appropriate environmental soundscapes. The resulting audio signals are spatialized and rendered in real time through \ac{OpenAL}, providing directional cues that support situational awareness and driver immersion.

\subsection{Software Architecture and Audio Backend}
\label{sec:software_architecture}

\begin{figure}[!b]
	\centering
	\begin{tikzpicture}[
		x=1cm, y=1cm,
		umlbox/.style={
			rectangle,
			rounded corners=2pt,
			draw=black,
			line width=0.65pt,
			fill=white,
			font=\scriptsize,
			minimum height=0.56cm,
			inner xsep=3.5pt,
			inner ysep=2.5pt,
			align=center
		},
		hubbox/.style={
			umlbox,
			draw=black!80,
			line width=0.95pt,
			fill=gray!12,
			font=\scriptsize\bfseries
		},
		comp/.style={
			-{Diamond[length=2.2mm,width=1.5mm]},
			line width=0.65pt,
			draw=black
		},
		assoc/.style={
			-{Straight Barb[length=1.8mm,width=1.6mm]},
			line width=0.65pt,
			draw=black
		},
		mult/.style={
			font=\tiny,
			inner sep=1.2pt
		}
	]
		\node[umlbox, minimum width=2.15cm] (LM)  at (-3.25,  0.00) {ListenerManager};
		\node[hubbox, minimum width=1.80cm] (SE)  at (-0.65,  0.00) {SoundEngine};
		\node[umlbox, minimum width=3.35cm] (VSC) at ( 2.65,  0.00) {VehicleSoundController};

		\node[umlbox, minimum width=2.00cm] (SM)  at (-0.65, -1.25) {SoundManager};
		\node[umlbox, minimum width=3.35cm] (EVSC) at (2.65, -1.25) {EgoVehicleSoundController};

		\node[umlbox, minimum width=2.15cm] (AC)  at (-3.25, -2.45) {AudioConverter};
		\node[umlbox, minimum width=2.05cm] (SR)  at (-0.65, -2.45) {SourceRegistry};
		\node[umlbox, minimum width=1.85cm] (ML)  at ( 1.95, -2.45) {MapLoader};

		\draw[comp] (LM.east) -- (SE.west);
		\draw[comp] (VSC.west) -- (SE.east);
		\draw[comp] (SM.north) -- (SE.south);
		\draw[comp] (EVSC.north) -- ++(0, 0.34) -| ([xshift=0.45cm]SE.south);
		\node[mult, anchor=south west] at ($(EVSC.north)+(0.03,0.03)$) {0..1};

		\draw[assoc] (EVSC.west) -- (SM.east);

		\coordinate (smBus) at (-0.65, -1.86);
		\draw[line width=0.65pt] (AC.north) |- (smBus);
		\draw[line width=0.65pt] (ML.north) |- (smBus);
		\draw[comp] (SR.north) -- (SM.south);
	\end{tikzpicture}
	\caption{Core CARLAcoustics UML class structure. The central SoundEngine composes ListenerManager, VehicleSoundController, SoundManager, and (when an ego vehicle is present, 0..1) EgoVehicleSoundController (filled diamonds denote composition). Both controllers are dedicated audio-trigger modules owned by SoundEngine rather than \ac{CARLA} driving controllers; EgoVehicleSoundController dispatches driver input events to SoundManager (open arrow), which in turn composes AudioConverter, SourceRegistry, and MapLoader.}
	\label{fig:UML_SE}
\end{figure}
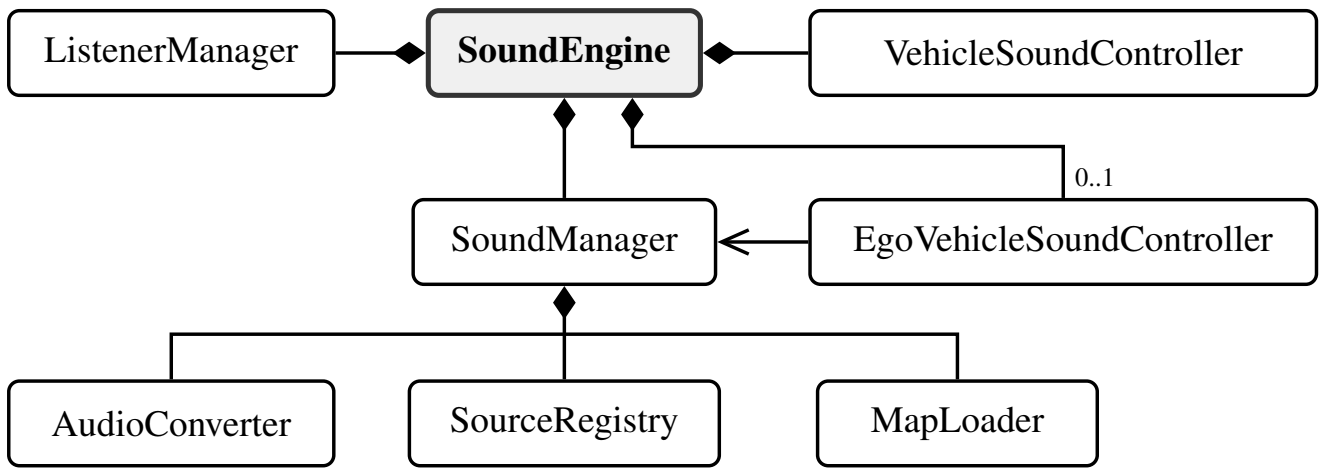

The framework is organized as a modular object-oriented architecture in Python, illustrated in the UML class diagram in Figure~\ref{fig:UML_SE}. Individual modules are configured via external configuration files, decoupling scenario-specific tuning from core synthesis logic to support flexibility and extensibility.

The primary components and their functional roles are structured as follows:
\begin{itemize}
	\item \textbf{SoundEngine:} Orchestrates initialization, actor discovery, collision-sensor attachment, runtime stepping, and deterministic shutdown.
	\item \textbf{SoundManager:} Creates, modulates, and releases vehicle and environmental sources; encapsulates SourceRegistry, which caches decoded in-memory \ac{OpenAL} audio buffers across lightweight source handles, tracks allocated versus actively playing voices, and guarantees clean resource release at shutdown.
	\item \textbf{MapLoader:} Parses the semantic map grid, assigning localized point and area soundscapes to geographic zones.
	\item \textbf{ListenerManager:} Updates the virtual listener's 3D position, velocity, and orientation vectors in \ac{OpenAL} coordinates according to the active observer mode.
	\item \textbf{VehicleSoundController and EgoVehicleSoundController:} Dedicated audio-input controllers owned by SoundEngine (distinct from \ac{CARLA}'s vehicle dynamics controller) that assign keyboard triggers to sound-related functions such as emergency vehicle sirens, horn activation, seatbelt alerts, and cabin radio controls.
	\item \textbf{AudioConverter:} Performs stereo-to-mono downmixing and PCM format conversion (including an in-process RIFF/WAVE integer and IEEE-float fast path). Under standard \ac{OpenAL}~1.1 and \ac{OpenAL} Soft's default automatic source-spatialization setting (retained in our configuration), monophonic buffers are 3D-spatialized whereas stereo streams play unspatialized.
\end{itemize}

\subsubsection{Audio Backend, System Assumptions, and Spatial Formulation}
\label{sec:spatial_formulation}

CARLAcoustics uses \ac{OpenAL} Soft interfaced in Python via PyOpenAL. \ac{OpenAL} Soft provides C-level software mixing, distance attenuation (Inverse Distance Clamped model), kinematic Doppler shifting, and binaural \ac{HRTF} rendering with low \ac{CPU} overhead. In the \ac{OpenAL}~1.1 Inverse Distance Clamped specification \cite{OpenALCrossPlatform}, source--listener Euclidean distance $d$ is clamped to $[d_{\text{ref}}, d_{\max}]$ (between the source reference distance and maximum distance bounds) before computing distance attenuation, and the attenuated source gain is clamped to the per-source minimum and maximum gain bounds (default $[0, 1]$) prior to multiplication by listener gain. Because CARLAcoustics leaves the maximum distance bound at \ac{OpenAL}'s floating-point maximum default while culling active emitters within $R_{\text{data}} = \qty{100}{\m}$ (and localized map point sources within their configured effective radii), the upper distance clamp never binds in our rendered range, reducing the configured distance attenuation factor to
\begin{equation}
	\label{eq:openal_attenuation}
	G_{\text{att}}(d) = \frac{d_{\text{ref}}}{d_{\text{ref}} + \rho\!\left(\max(d, d_{\text{ref}}) - d_{\text{ref}}\right)},
\end{equation}
where $d_{\text{ref}}$ is the reference distance and $\rho$ is the roll-off factor. Under default per-source gain bounds $[0, 1]$, a pre-attenuation source gain $G_{\text{src}} > 1.0$ extends far-field audibility while clamping the distance-attenuated source gain to unity inside $d \le d_{\text{ref}}$; in the public release, SourceRegistry raises the per-source maximum gain bound above unity to match $G_{\text{src}}$ whenever $G_{\text{src}} > 1.0$ (via \ac{OpenAL} Soft's AL\_SOFT\_gain\_clamp\_ex extension) so that for boosted point emitters (such as localized ambient zones or pedestrian-collision alerts), the unity cap is not applied to the distance-attenuated source gain before listener gain is applied.

\paragraph{System Assumptions and Tested Scope}
In the runtime execution model, listener poses and driver inputs are updated via simulator tick callbacks, while a background daemon thread polls vehicle telemetry within the outer data radius at a target period $T_{\text{target}} = 10\text{\,ms}$ (\qty{100}{\Hz}). Given a measured polling duration $T_{\text{poll}}$ and standalone main-loop update duration $T_{\text{step}}$, thread yielding and deadline-compensated pacing follow
\begin{align}
	\Delta t_{\text{poll}}  &= \max\!\left(1\text{\,ms},\, T_{\text{target}} - T_{\text{poll}}\right), \label{eq:poll_sleep} \\
	\Delta t_{\text{sleep}} &= \max\!\left(0,\, T_{\text{target}} - T_{\text{step}}\right), \label{eq:loop_sleep}
\end{align}
guaranteeing thread yielding whenever $T_{\text{poll}} > T_{\text{target}}$; alternatively, the update step can be invoked directly inside a synchronous \ac{CARLA} client loop.

Regarding platform coverage, all implementation tests and benchmarks in this work were executed on x86-64 workstations running Microsoft Windows 10/11 with Python~3.12 and \ac{CARLA}~0.9.16. Although the underlying dependencies of the current release (Python, \ac{OpenAL} Soft, SciPy, and FFmpeg) are cross-platform and repository installer hooks include Linux paths, native Linux execution has not yet been benchmarked here.

For binaural playback, \ac{OpenAL} Soft mixes at \qty{44.1}{\kHz} or \qty{48}{\kHz}, applying built-in generic \ac{HRTF} filters when headphone output is detected or enabled in the audio configuration. Stereo headphones are recommended to preserve \acp{ITD} and \acp{ILD}; for physical loudspeaker rigs, \ac{HRTF} processing should be disabled to avoid transaural crosstalk coloration.

\paragraph{Coordinate System Transformation}
\ac{CARLA} uses Unreal Engine's left-handed coordinate frame ($+X$ forward, $+Y$ right, $+Z$ up), whereas \ac{OpenAL} uses a right-handed frame ($-Z$ forward, $+X$ right, $+Y$ up). Converting between them maps \ac{CARLA} coordinates $(x_{\text{C}}, y_{\text{C}}, z_{\text{C}})$ to \ac{OpenAL} coordinates $(x_{\text{AL}}, y_{\text{AL}}, z_{\text{AL}})$ via the orthogonal basis-change matrix $\mathbf{M}_{\text{C}\to\text{AL}}$:
\begin{equation}
	\label{eq:coord_trans}
	\begin{bmatrix} x_{\text{AL}} \\ y_{\text{AL}} \\ z_{\text{AL}} \end{bmatrix} =
	\begin{bmatrix}
		0 & 1 & 0 \\
		0 & 0 & 1 \\
		-1 & 0 & 0
	\end{bmatrix}
	\begin{bmatrix} x_{\text{C}} \\ y_{\text{C}} \\ z_{\text{C}} \end{bmatrix} =
	\begin{bmatrix} y_{\text{C}} \\ z_{\text{C}} \\ -x_{\text{C}} \end{bmatrix}.
\end{equation}
Applying $\mathbf{M}_{\text{C}\to\text{AL}}$ consistently to all source and listener positions, velocities, and orientation vectors correctly aligns frontal sources with \ac{OpenAL}'s forward hemisphere while preserving Euclidean distances and Doppler radial velocities. Automated unit tests verify this transformation across cardinal directions and arbitrary 3D listener rotations.

\paragraph{Spatial State Formulation}
The listener state $\mathbf{s}_L$ (driver cabin, chase camera, or free spectator) and the state $\mathbf{s}_i$ of each monophonic point source $i$ are represented in \ac{OpenAL} coordinates as
\begin{equation}
	\mathbf{s}_L = \left( \mathbf{p}_L, \, \mathbf{v}_L, \, \mathbf{u}_{\text{at}, L}, \, \mathbf{u}_{\text{up}, L} \right), \qquad
	\mathbf{s}_i = \left( \mathbf{p}_i, \, \mathbf{v}_i \right),
\end{equation}
where $\mathbf{u}_{\text{at}, L}$ and $\mathbf{u}_{\text{up}, L}$ denote the listener's forward (``at'') and ``up'' unit orientation vectors, and $\mathbf{p}_i, \mathbf{v}_i$ denote the 3D position and velocity vectors of source $i$. Sub-component emitters incorporate local chassis offsets transformed into world space prior to applying $\mathbf{M}_{\text{C}\to\text{AL}}$ (e.g., forward engine-bay offsets, individual wheel hubs when performance mode is disabled, and cabin-centered interior radio sources), whereas diffuse stereo ambient streams (city and semantic area loops) play unspatialized.

\subsection{Physics-Driven Audio Synthesis}
\label{sec:physics_synthesis}

Building on the physical source mechanisms reviewed in Section~\ref{chp:drive_noise} and Table~\ref{tab:acoustic_sources}, this subsection specifies the exact telemetry-to-audio equations, input units, parameter values, clamping rules, and modeling simplifications implemented in the synthesis pipeline (consolidated in Table~\ref{tab:implemented_equations}; all symbols and units are summarized in Appendix~\ref{app:nomenclature}). Across the codebase, all kinematic, rolling, aeroacoustic, and weather modulation curves use translational speed $v = \|\mathbf{v}\|$ in $\text{m/s}$, wheel circumference $C_{\text{w}}$ in $\text{m}$, and shaft rotational speed $n$ in $\text{min}^{-1}$ (\ac{RPM}). To make parameter provenance explicit, the numerical constants below fall into three distinct classes: (i)~literature-grounded scaling structures (firing orders, power-law \ac{ICE}/\ac{TPIN} dependencies, and \ac{EV} slotting harmonics \cite{zellerHandbuchFahrzeugakustikGrundlagen2018, tschoekeElektrifizierungAntriebsstrangsGrundlagen2019, nowakSoundSourceIdentification2023, curleInfluenceSolidBoundaries1955}), (ii)~measurement- or recording-derived constants (the nominal \qty{2000}{\RPM} base engine capture and the in-situ calibrated cabin filter in Section~\ref{sec:cabin_validation}), and (iii)~empirically tuned, asset-dependent defaults (gain slopes, perspective offsets, onset thresholds, and collision-impulse tiers) calibrated through iterative listening on the bundled WAV library for balanced consumer playback and exposed in the configuration file for user recalibration.

\subsubsection{Analytical Drivetrain and Engine Speed Model}
\label{sec:rpm_derivation}

Standard \ac{CARLA} vehicle control structures expose rated maximum \ac{RPM} rather than live shaft speed, and querying per-actor powertrain telemetry over \ac{RPC} adds latency while breaking pre-0.9.16 compatibility. CARLAcoustics therefore reconstructs crankshaft speed kinematically from wheel radius $r_{\text{w}}$, active gear ratio $i_{\text{g}}$, and final drive ratio $i_0$. Defining wheel circumference $C_{\text{w}} = 2\pi r_{\text{w}}$, wheel rotational frequency $n_{\text{w}} = v / C_{\text{w}}$, and total transmission ratio $i_{\text{tot}} = i_{\text{g}} \cdot i_0$,
\begin{align}
	C_{\text{w}} &= 2\pi r_{\text{w}}, \qquad n_{\text{w}} = \frac{v}{C_{\text{w}}}, \qquad i_{\text{tot}} = i_{\text{g}} \cdot i_0, \label{eq:drivetrain_helpers} \\
	n &= 60\, n_{\text{w}}\, i_{\text{tot}} = \frac{60 \cdot v}{2\pi r_{\text{w}}} \cdot i_{\text{g}} \cdot i_0 \quad [\text{min}^{-1}]. \label{eq:rpm_final}
\end{align}

\begin{figure}[!t]
	\begin{center}
		\includegraphics[width=\columnwidth]{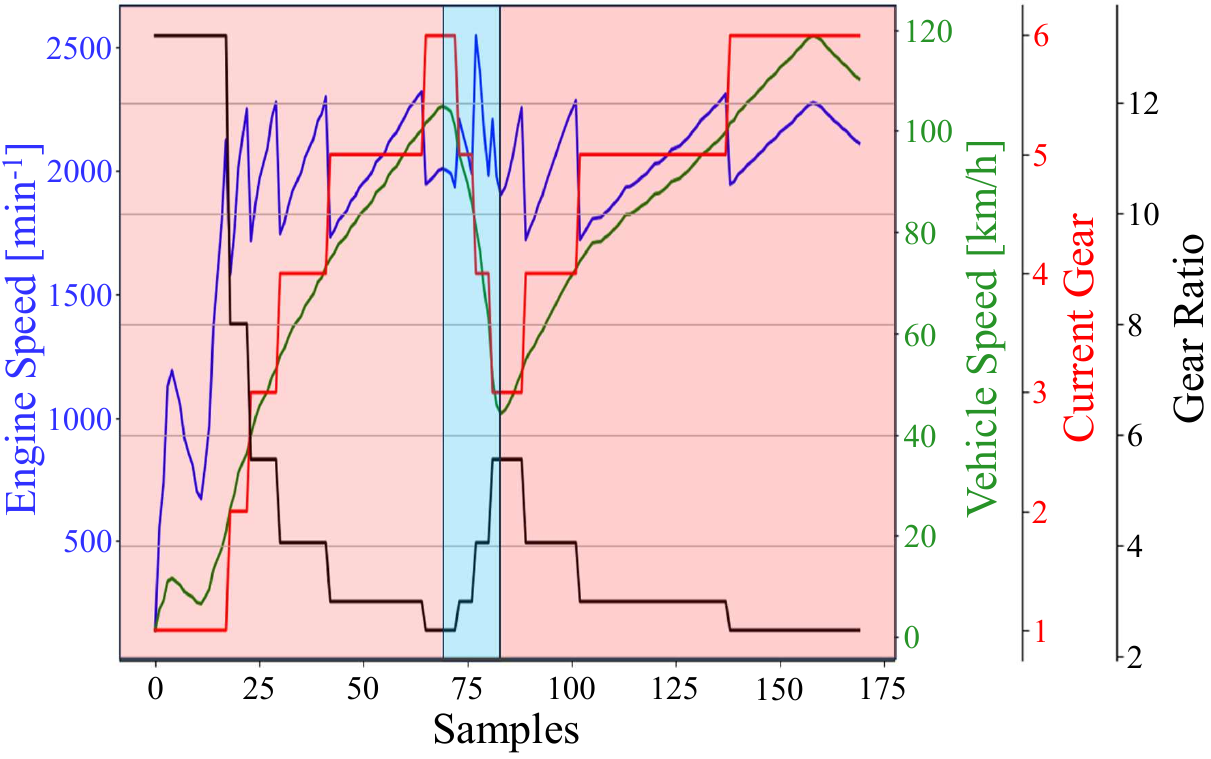}
	\end{center}
	\caption{Derived drivetrain profile across acceleration (red-shaded) and braking downshift (blue-shaded) phases over sequential telemetry log samples. Engine speed $n$ (blue) exhibits a sawtooth profile governed by vehicle speed $v$ (green), active gear state (red), and overall transmission ratio $i_{\text{tot}}$ (black).}
	\label{fig:rpm_graph}
\end{figure}

Equation~\ref{eq:rpm_final} assumes zero longitudinal slip ($s = 0$) and rigid coupling without torque-converter or clutch-slip smoothing, producing the sawtooth \ac{RPM} profile across automatic gear shifts shown in Figure~\ref{fig:rpm_graph}. Powertrain modulation updates whenever a forward or reverse gear is engaged ($g \neq 0$, using the first-gear ratio magnitude in reverse); at standstill or neutral ($g = 0$ or $v \to 0$), the engine loop holds its configured idle floors $(G_{\text{c,min}}, P_{\text{c,min}})$ to avoid mute artifacts, while rolling layers continue scaling with speed $v$.

\subsubsection{Internal Combustion Engine Noise Synthesis}
\label{sec:ice_synthesis}

Combustion engine audio scales both harmonic frequency and loudness with crankshaft speed $n$, using separate parameter sets to distinguish acceleration load ($u_{\mathrm{th}} > 0$) from trailing-throttle overrun ($u_{\mathrm{th}} = 0$). For a four-stroke engine, the $i$-th firing-order frequency $f_i$ scales linearly with $n$, while radiated \ac{SPL} follows an empirical rotational power law relative to reference speed $n_0$ with exponent $k$ \cite{zellerHandbuchFahrzeugakustikGrundlagen2018}:
\begin{align}
	f_i &= i \cdot \frac{n}{60} \quad [\text{Hz}], \label{eq:orders} \\
	L_{\text{ice}}(n) &\approx L_{\text{ice}}(n_0) + 10 \cdot \log_{10}\!\left(\frac{n}{n_0}\right)^{k}, \label{eq:moto_appr} \\
	F_{\text{Gain}} &= 10^{\frac{L_{\text{diff}}}{20}} = \left(\frac{n}{n_0}\right)^{\frac{k}{2}}, \label{eq:dBinf}
\end{align}
where $L_{\text{diff}} = L_{\text{ice}}(n) - L_{\text{ice}}(n_0)$ is converted to a linear \ac{OpenAL} amplitude multiplier $F_{\text{Gain}}$.

\begin{figure}[!t]
	\begin{center}
		\includegraphics[width=\columnwidth]{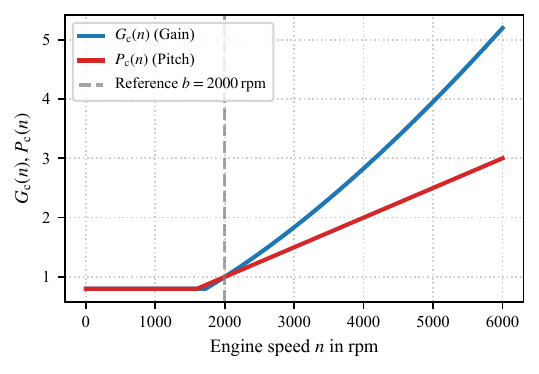}
	\end{center}
	\caption{Combustion engine gain and pitch modulation under load (default surrounding-traffic profile): gain ($a_{\text{g}} = 1$, $b = 2000\text{\,min}^{-1}$, $\gamma = 1.5$, $\delta_{\text{g}} = 0$, $G_{\text{c,min}} = 0.8$) and pitch ($a_{\text{p}} = 1$, $b_{\text{p}} = 2000\text{\,min}^{-1}$, $\delta_{\text{p}} = 0$, $P_{\text{c,min}} = 0.8$).}
	\label{fig:mo_c_aq1}
\end{figure}

To prevent low-\ac{RPM} dropouts, CARLAcoustics maps $n$ to raw combustion gain $G_{\text{c,raw}}(n)$ and pitch $P_{\text{c}}(n)$ via lower-clamped power-law and linear curves (Figure~\ref{fig:mo_c_aq1}):
\begin{align}
	G_{\text{c,raw}}(n) &= \max\!\left(a_{\text{g}} \cdot \left(\frac{n}{b}\right)^{\gamma} + \delta_{\text{g}}, \; G_{\text{c,min}}\right), \label{eq:gainfin_c_aq1} \\
	P_{\text{c}}(n) &= \max\!\left(a_{\text{p}} \cdot \frac{n}{b_{\text{p}}} + \delta_{\text{p}}, \; P_{\text{c,min}}\right), \label{eq:pitchfin_c}
\end{align}
with dimensionless scale factors $a_{\text{g}}, a_{\text{p}}$, reference speeds $b, b_{\text{p}}$, exponent $\gamma$, additive offsets $\delta_{\text{g}}, \delta_{\text{p}}$, and lower floors $G_{\text{c,min}}, P_{\text{c,min}}$. Adding a perspective offset $\Delta G_{\text{persp}}$ (with an ego pre-offset cap of \num{1.2}) and a global floor of \num{0.05} yields the applied ego and traffic gains:
\begin{align}
	G_{\text{c,ego}}(n)   &= \max\!\left(\min\!\big(G_{\text{c,raw}}(n),\, 1.2\big) + \Delta G_{\text{persp}}, \; 0.05\right), \label{eq:gain_c_ego} \\
	G_{\text{c,other}}(n) &= \max\!\left(G_{\text{c,raw}}(n) + \Delta G_{\text{persp}}, \; 0.05\right). \label{eq:gain_c_other}
\end{align}
Complete load and overrun defaults across all four \ac{ICE} vehicle classes (ego car, passenger car, truck, and motorcycle) are listed in Table~\ref{tab:implemented_equations}.

\subsubsection{Electric Powertrain Noise Synthesis}
\label{sec:ev_synthesis}

\begin{figure}[!t]
	\begin{center}
		\includegraphics[width=\columnwidth]{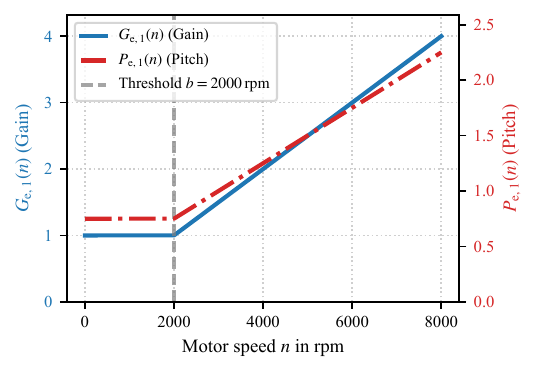}
	\end{center}
	\caption{Gain (left axis) and pitch (right axis) modulation of continuous electric motor hum ($S_{\text{e},1}$). Gain: $a_{\text{g}} = 1.0$, $b = 2000\text{\,min}^{-1}$, $\delta_{\text{g}} = 0$, $G_{\text{e},1,\min}=1.0$. Pitch: $a_{\text{p}} = 0.5$, $b_{\text{p}} = 2000\text{\,min}^{-1}$, $\delta_{\text{p}} = 0.25$, $P_{\text{e},1,\min}=0.75$.}
	\label{fig:mo_e_aq2}
\end{figure}

\begin{figure}[!t]
	\begin{center}
		\includegraphics[width=\columnwidth]{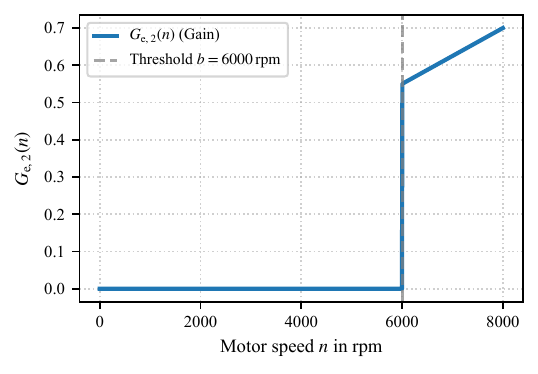}
	\end{center}
	\caption{Gain modulation of high-frequency inverter whine ($S_{\text{e},2}$). Parameters: $a_{\text{g}} = 0.45$, $b = 6000\text{\,min}^{-1}$, $\delta_{\text{g}} = 0.1$ (step onset from \num{0} to \num{0.55} above \qty[per-mode=power]{6000}{\per\minute}).}
	\label{fig:mo_e_aq1}
\end{figure}

Because standard \ac{CARLA} telemetry does not expose motor torque or stator current, \ac{EV} synthesis adopts speed-only modulation as a deliberate real-time simplification, combining a continuous motor hum ($S_{\text{e},1}$) with a high-speed inverter whine ($S_{\text{e},2}$). Physically, tonal slotting harmonic frequencies $f_{\text{slot}}$ scale with motor shaft speed $n$, slot/pole count $N_{\text{slots}}$, and fundamental inverter frequency $f_{\text{fund}}$ \cite{tschoekeElektrifizierungAntriebsstrangsGrundlagen2019}:
\begin{equation}
	\label{eq:ev_slot}
	f_{\text{slot}} = N_{\text{slots}} \cdot \frac{n}{60} \pm 2 \cdot f_{\text{fund}} \quad [\text{Hz}].
\end{equation}
The continuous motor hum $S_{\text{e},1}$ is driven by clamped linear gain and pitch curves (Figure~\ref{fig:mo_e_aq2}), while $S_{\text{e},2}$ activates at constant unit pitch ($P_{\text{e},2} = 1.0$) above threshold speed $b$ (Figure~\ref{fig:mo_e_aq1}):
\begin{align}
	G_{\text{e},1}(n) &= \max\!\left(a_{\text{g}} \cdot \frac{n}{b} + \delta_{\text{g}}, \; G_{\text{e},1,\min}\right), \label{eq:gainfin_e_aq2} \\
	P_{\text{e},1}(n) &= \max\!\left(a_{\text{p}} \cdot \frac{n}{b_{\text{p}}} + \delta_{\text{p}}, \; P_{\text{e},1,\min}\right), \label{eq:pitchfin_e_aq2} \\
	G_{\text{e},2}(n) &=
	\begin{cases}
		a_{\text{g}}\cdot\frac{n}{b}+\delta_{\text{g}}, & \text{for } n > b, \\
		0, & \text{for } n \le b.
	\end{cases}
	\label{eq:gainfin_e_aq1}
\end{align}
Two implementation behaviors merit attention (full defaults in Figures~\ref{fig:mo_e_aq2}--\ref{fig:mo_e_aq1} and Table~\ref{tab:implemented_equations}). First, loudness normalization of the bundled \ac{EV} audio assets allows clean unit-scale gain modulation ($a_{\text{g}} = 1.0$, $G_{\text{e},1,\min} = 1.0$) without requiring artificial pre-attenuation boosts. Second, $G_{\text{e},2}(n)$ steps discontinuously from \num{0} to \num{0.55} at \qty{6000}{\RPM} without crossfading, which can introduce an audible onset step during rapid high-speed acceleration. Dedicated multi-tone \ac{UNECE} R138 \ac{AVAS} warning signals below \qty{20}{\km\per\hour} \cite{unece_r138} are left to future work, as the regulation specifies acoustic bounds rather than a single standardized tone profile.

\subsubsection{Tire-Pavement Interaction Noise Synthesis}
\label{sec:tpin_synthesis}

Rolling noise combines a primary speed-coupled tread layer with a secondary dry/wet road-surface contact layer (complete mappings and defaults in Table~\ref{tab:implemented_equations}). Converting the empirical logarithmic \ac{TPIN} speed relation \cite{zellerHandbuchFahrzeugakustikGrundlagen2018, nowakSoundSourceIdentification2023} into a linear amplitude factor yields
\begin{align}
	L_{\text{tire}}(v) &= L_{\text{tire}}(v_0) + 10a \log_{10}\!\left(\frac{v}{v_0}\right), \label{eq:tire_scaling} \\
	F_{\text{tire}}(v) &= \left(\frac{v}{v_0}\right)^{\frac{a}{2}}. \label{eq:gain_tire}
\end{align}
Although exterior pass-by measurements typically yield $a \approx 3\text{--}4$ ($a/2 \approx 1.5\text{--}2.0$) \cite{zellerHandbuchFahrzeugakustikGrundlagen2018, nowakSoundSourceIdentification2023}, CARLAcoustics compresses the primary rolling exponent (referenced at $v_0 = \qty{11.11}{\m\per\s}$, or \qty{40}{\km\per\hour}) to $\gamma = 1.3$ ($a = 2.6$, or \qty{26}{\dB\per\decade}). This shallower slope keeps low-speed urban rolling cues audible on uncalibrated consumer playback hardware without saturating highway levels, paired with a bounded linear pitch curve and perspective-specific gain offsets (active for $v > 0$, muted at standstill). The secondary surface-contact layer (one chassis emitter in performance mode, or four wheel-hub emitters otherwise) applies empirically tuned square-root gain and wheel-frequency pitch curves, switching from dry asphalt (muted inside the cabin to avoid double-counting rumble) to wet-spray assets whenever simulator surface wetness exceeds the empirical \qty{30}{\percent} threshold ($D_{\text{w}} > 30$).

\subsubsection{Aeroacoustic Wind Noise Synthesis}
\label{sec:wind_synthesis}

As noted in Section~\ref{chp:drive_noise}, surface-dipole aeroacoustic pressure scales theoretically as $v^3$ \cite{curleInfluenceSolidBoundaries1955}, which would span an excessive dynamic range across \qtyrange{0}{42}{\m\per\s} (\qtyrange{0}{150}{\km\per\hour}), causing clipping or uncomfortably loud highway wind on uncalibrated consumer playback hardware. CARLAcoustics therefore approximates ego boundary-layer wind above a perspective-dependent onset speed threshold $v_{\text{th}}$ ($v > v_{\text{th}}$) via a gentler linear excess-speed ramp in $\text{m/s}$:
\begin{equation}
	\label{eq:gain_wind}
	G_{\text{wind}}(v) = \max\!\left( a_{\text{w}} \cdot (v - v_{\text{th}}) + \delta_{\text{w}}, \, 0 \right),
\end{equation}
with $\delta_{\text{w}} = 0$, exterior onset $v_{\text{th,out}} = \qty{8.33}{\m\per\s}$ (\qty{30}{\km\per\hour}), interior cabin onset $v_{\text{th,in}} = \qty{20.83}{\m\per\s}$ (\qty{75}{\km\per\hour}), and slope $a_{\text{w}} = 0.009\text{\,s/m}$ (\qty{0.0025}{(\km\per\hour)^{-1}}). Here $v_{\text{th,in}}$ reflects the speed regime above which aerodynamic wind typically becomes perceptible over powertrain and tire noise inside a closed cabin \cite{zellerHandbuchFahrzeugakustikGrundlagen2018}, $v_{\text{th,out}}$ introduces exterior flow earlier for open perspectives, and $a_{\text{w}}$ is empirically tuned so \qty{100}{\km\per\hour} of excess speed maps to \num{0.25} gain on the loudness-normalized wind asset. A separate ambient weather-wind stream scales with simulator wind intensity $w \in [0, 100]$ (and vehicle speed inside the cabin) using empirically balanced asset weights (Table~\ref{tab:implemented_equations}). Both wind streams bypass the offline cabin biquad filter; interior wind muffling is instead approximated by the higher \qty{75}{\km\per\hour} ego onset threshold, attenuated interior weather gain, and lowered ambient playback pitch (\num{0.6} vs.\ \num{1.0} exterior).

\subsubsection{Salient Signaling Cues, Collisions, and Kinematic Doppler Synthesis}
\label{sec:doppler_synthesis}

Emergency sirens and horns delegate kinematic Doppler pitch shifting directly to \ac{OpenAL} Soft by updating transformed 3D velocity vectors $\mathbf{v}_L$ and $\mathbf{v}_S$ (in $\text{m/s}$) at each step, allowing \ac{OpenAL} to evaluate Equations~\ref{eq:doppler_vector}--\ref{eq:u_sl} natively within its compiled C/C++ audio engine independently of powertrain pitch modulation. Collision impacts reported by \ac{CARLA}'s collision sensor (normal impulse magnitude $I$ in $\text{N}\cdot\text{s}$) map onto four intensity tiers (metal scraping, soft, medium, and hard crashes) separated by thresholds empirically calibrated against observed \ac{CARLA} impact impulses (\qty{200}{\newton\second} to \qty{60}{\kilo\newton\second}), using linear impulse-to-gain scaling and clamped Gaussian pitch randomization to avoid repetitive impact artifacts. Table~\ref{tab:implemented_equations} consolidates all implemented synthesis equations, default parameters, units, clamping rules, and operating states.

\begin{table*}[t]
	\centering
	\caption{Implemented Synthesis Equations, Default Configuration Parameters, Input Units, Clamping/Smoothing, and Operating States. Layer subscripts on $G_{\text{raw}}, G_{\min}, P_{\min}, \Delta G$ are omitted for compactness ($\Delta G_{\text{in/out}}$ denotes interior/exterior perspective offsets); spatial caps ($N_{\text{max}}, R_{\text{data}}$) are defined in Section~\ref{sec:rendering_pipeline}.}
	\label{tab:implemented_equations}
	\scriptsize
	\setlength{\tabcolsep}{3.5pt}
	\renewcommand{\arraystretch}{1.16}
	\begin{tabularx}{\linewidth}{@{} >{\RaggedRight}p{2.55cm} >{\RaggedRight}p{2.05cm} >{\RaggedRight}X >{\RaggedRight}X >{\RaggedRight\arraybackslash}X @{}}
		\toprule
		\textbf{Audio Layer} & \textbf{Inputs \& Units} & \textbf{Implemented Gain / Pitch Mapping} & \textbf{Default Configuration Parameters} & \textbf{Clamping, Smoothing \& States} \\
		\midrule
		\textbf{ICE Ego} (load / overrun) & $n$ [$\text{min}^{-1}$], $u_{\mathrm{th}} \in [0,1]$, gear $g$ & $G_{\text{raw}}{=}\max(a_{\text{g}}(n/b)^{\gamma}{+}\delta_{\text{g}},$ $G_{\min})$; $G{=}\max(\min(G_{\text{raw}},1.2)$ ${+}\Delta G, 0.05)$; $P{=}\max(a_{\text{p}}(n/b_{\text{p}})$ ${+}\delta_{\text{p}}, P_{\min})$ & Load: $a_{\text{g}}{=}1$, $b{=}2500\text{\,min}^{-1}$, $\gamma{=}1.1$, $\delta_{\text{g}}{=}0$, $G_{\min}{=}0.5$; $a_{\text{p}}{=}1$, $b_{\text{p}}{=}2000\text{\,min}^{-1}$, $\delta_{\text{p}}{=}0$, $P_{\min}{=}0.5$. Overrun: $\delta_{\text{g}}{=}{-}0.4$, $\delta_{\text{p}}{=}{-}0.3$; $\Delta G_{\text{in/out}}{=}{-}0.3/{+}0.6$ & Instantaneous switch at $u_{\mathrm{th}} > 0$ vs.\ \num{0} (no temporal slew); held at floor at standstill ($v \to 0$) or neutral ($g = 0$); stereo unspatialized in cabin \\
		\addlinespace[0.2em]
		\textbf{ICE Traffic} (car, truck, moto) & $n$ [$\text{min}^{-1}$], $u_{\mathrm{th}} \in [0,1]$, gear $g$ & $G{=}\max(\max(a_{\text{g}}(n/b)^{\gamma}{+}\delta_{\text{g}},$ $G_{\min}){+}\Delta G, 0.05)$; $P{=}\max(a_{\text{p}}(n/b_{\text{p}})$ ${+}\delta_{\text{p}}, P_{\min})$ & Load: $a_{\text{g}}{=}1$, $b{=}b_{\text{p}}{=}2000\text{\,min}^{-1}$, $\gamma{=}1.5$, $\delta_{\text{g}}{=}0$, $G_{\min}{=}0.8$, $P_{\min}{=}0.8$. Overrun: $\gamma{=}1.3$, $\delta_{\text{g}}{=}{-}0.2$, $\delta_{\text{p}}{=}{-}0.5$; $\Delta G_{\text{in/out}}{=}{-}0.5/{-}0.2$ & Mono 3D point source (+forward chassis offset); cabin biquad cascade applied in Mode 1 \\
		\addlinespace[0.2em]
		\textbf{EV Hum \& Whine} ($S_{\text{e},1}, S_{\text{e},2}$) & $n$ [$\text{min}^{-1}$], gear $g$ & $G_{\text{e},1}{=}\max(n/b, 1.0)$; $P_{\text{e},1}{=}\max(0.5(n/b_{\text{p}})$ ${+}0.25, 0.75)$; $G_{\text{e},2}{=}0.45(n/b){+}0.1$ ($n{>}b$) else \num{0} & $S_{\text{e},1}$: $a_{\text{g}}{=}1.0$, $b{=}b_{\text{p}}{=}2000\text{\,min}^{-1}$, $G_{\min}{=}1.0$; $S_{\text{e},2}$: $a_{\text{g}}{=}0.45$, $b{=}6000\text{\,min}^{-1}$, $\delta_{\text{g}}{=}0.1$, $P_{\text{e},2}{=}1.0$ & Speed-only simplification (no torque/current term); $S_{\text{e},2}$ steps $0 \to 0.55$ at \qty[per-mode=power]{6000}{\per\minute} without crossfade \\
		\addlinespace[0.2em]
		\textbf{Primary Rolling} (tire tread pattern) & $v$ [$\text{m/s}$] & $G_{\text{raw}}{=}0.2(v/v_0)^{1.3}$; $G{=}\max(G_{\text{raw}}{+}\Delta G, 0.05)$; $P{=}\min(0.6\,v/v_0, 1.8)$ & $v_0{=}11.11\text{\,m/s}$ (\qty{40}{\km\per\hour}), $\gamma{=}1.3$ ($a{=}2.6$ compressed); $\Delta G$: \num{-0.05} (ego in), \num[retain-explicit-plus]{+0.2} (ego out), $+0.2{+}(0.9\text{\,s/m})v$ (traffic out) & Active for $v > 0$ (forward \& reverse), stopped at standstill; cabin biquad cascade in Mode 1 \\
		\addlinespace[0.2em]
		\textbf{Surface Contact} (secondary texture contact) & $v$ [$\text{m/s}$], $C_{\text{w}}$ [$\text{m}$], $D_{\text{w}} \in [0,100]$ & $G{=}\max(a_{\text{s}}\sqrt{v}$ ${+}\delta_{\text{s}}, 0.02)$ (ego dry cabin: $G{=}0$); $P{=}a_{\text{s,p}}(v / C_{\text{w}}) + 1$ & Dry ($D_{\text{w}} \le 30$): $a_{\text{s}}{=}0.06\text{\,(s/m)}^{1/2}$, $\delta_{\text{s}}{=}{-}0.05$, $a_{\text{s,p}}{=}0.25\text{\,s}$. Wet ($D_{\text{w}} > 30$): $a_{\text{s}}{=}0.12\text{\,(s/m)}^{1/2}$, $\delta_{\text{s}}{=}{-}0.05$, $a_{\text{s,p}}{=}0.02\text{\,s}$ & 1 source/veh (perf.\ mode) or 4 wheel sources; $v / C_{\text{w}}$ is wheel rotational frequency $n_{\text{w}}$ [$\text{s}^{-1}$] \\
		\addlinespace[0.2em]
		\textbf{Ego \& Weather Wind} & $v$ [$\text{m/s}$], wind $w \in [0,100]$ & Ego: $G{=}\max(a_{\text{w}}(v{-}v_{\text{th}}), 0)$; Weather in: $G{=}\max(0.0012w{+}(0.0015\text{\,s/m})v$ ${-}0.04, 0.05)$ & $a_{\text{w}}{=}0.009\text{\,s/m}$, $v_{\text{th,in}}{=}20.83\text{\,m/s}$, $v_{\text{th,out}}{=}8.33\text{\,m/s}$; Weather out: $G{=}0.0025w$, $P{=}1.0$; Weather in: $P{=}0.6$ & Unfiltered audio assets (bypass cabin biquad filter); weather polled every \qty{0.5}{\s} \\
		\addlinespace[0.2em]
		\textbf{Sirens, Horns \& Crashes} & $\mathbf{p}_i, \mathbf{v}_i$ [$\text{m}, \text{m/s}$], impulse $I$ [$\text{N}\cdot\text{s}$] & Native \ac{OpenAL} 3D Doppler (Eq.~\ref{eq:doppler_vector}); Crash $G{=}\max(I / I_{\text{div}} + G_0, 0.05)$ across \num{4} tiers & Siren: $G{=}1$, $P{=}1$ (\qty{0.75}{\s} poll); Horn: $G{=}1$; Crash thresholds: $200, 800, 10\text{k}, 15\text{k}, 60\text{k}\text{\,N}\cdot\text{s}$ ($I_{\text{div}} \in \{4\text{k}, 40\text{k}\}\text{\,N}\cdot\text{s}$, $G_0 \in \{0, 0.2, 0.4\}$) & Sirens bypass $N_{\text{max}}{=}10$ eviction inside $R_{\text{data}}{=}\qty{100}{\m}$; Gaussian crash pitch $P \in [0.8, 1.2]$ \\
		\bottomrule
	\end{tabularx}
\end{table*}

\subsection{Spatial Audio Perspectives and Observer Modes}
\label{sec:observer_modes}

\begin{figure*}[!t]
	\begin{center}
		\includegraphics[width=\textwidth]{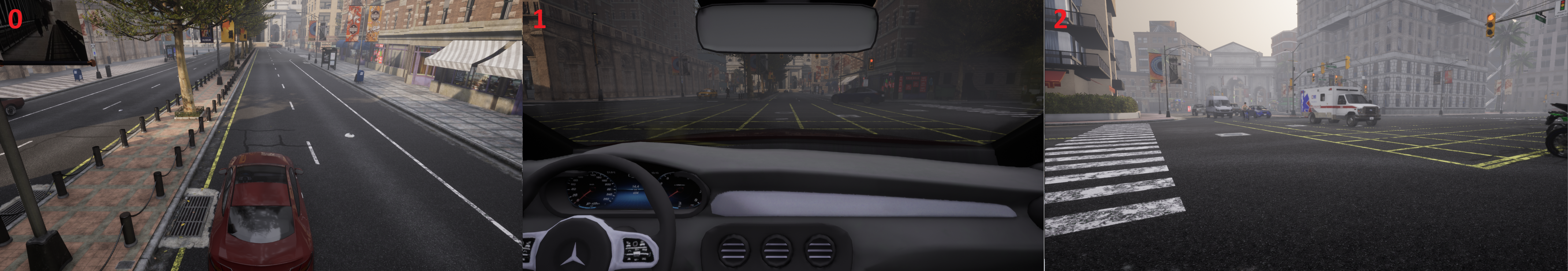}
	\end{center}
	\caption{Visualization of observation modes. Left: Third-Person Ego (Mode 0). Center: First-Person Interior (Mode 1). Right: Free Spectator (Mode 2).}
	\label{fig:spec_modes}
\end{figure*}

The listener manager binds the \ac{OpenAL} virtual listener to three discrete observation perspectives (Figure~\ref{fig:spec_modes}). In Mode~0 (Third-Person Ego Chase), the listener attaches to the external chase camera behind the ego vehicle using the unfiltered exterior asset pool. In Mode~1 (First-Person Cabin Interior), the listener binds to the driver's head position inside the cabin, activating the interior cabin asset pool (Section~\ref{sec:dsp_filtering}) alongside stereo unspatialized ego layers. In Mode~2 (Free Spectator), the listener attaches to an independent spectator camera for external traffic observation using the unfiltered exterior pool.

\subsection{Acoustic Rendering Pipeline and Resource Management}
\label{sec:rendering_pipeline}

To bound computational load in multi-agent traffic, CARLAcoustics combines distance-tiered telemetry polling, spatial priority culling, and explicit OpenAL handle budgeting.

\subsubsection{Vehicle Data Telemetry Synchronization}\label{chp:vd_rendering}
\begin{figure}[!t]
	\begin{center}
		\includegraphics[width=\columnwidth]{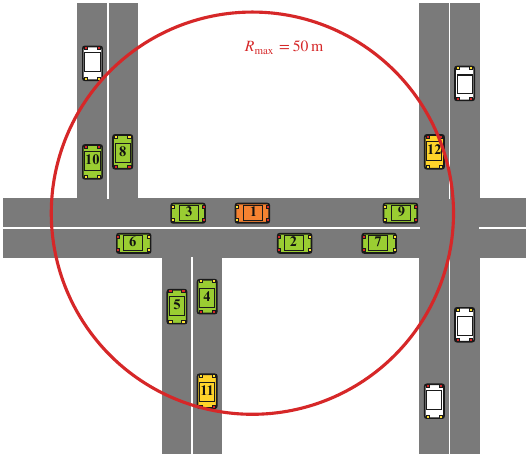}
	\end{center}
	\caption{Spatial culling and priority channel allocation around the ego vehicle (\#1, orange). Active audio rendering is capped at $N_{\text{max}} = 10$ vehicles within $R_{\text{max}}$ (shown schematically at \qty{50}{\m}, red circle; default \qty{80}{\m}), activating the 9 closest surrounding vehicles (\#2--\#10, green) while excess vehicles (\#11--\#12, yellow) and distant actors (white) remain muted.}
	\label{fig:aq_rendering}
\end{figure}

Static vehicle attributes (wheel radius, gear ratios, final drive) are cached once upon actor discovery, while a background daemon thread polls dynamic states (\qty{10}{\ms} sleep interval). Actor positions are checked globally for distance sorting, full state polling is restricted to an outer data radius $R_{\text{data}}$ (default \qty{100}{\m}), and non-siren audio rendering is restricted to an inner render radius $R_{\text{max}} \le R_{\text{data}}$ (default \qty{80}{\m}; illustrated schematically at \qty{50}{\m} in Figure~\ref{fig:aq_rendering}). These configurable defaults restrict active mixing to areas of urban proximity that are relevant to perception, while maintaining a \qty{20}{\m} telemetry prefetch margin and an extended warning range for approaching emergency sirens.

\subsubsection{Dynamic Audio Source Culling and Handle Accounting}
\label{sec:aq_render}

Within $R_{\text{max}}$, vehicles are sorted by Euclidean distance to the listener and capped at a priority pool of $N_{\text{max}} = 10$ rendered vehicles (ego plus the \num{9} nearest traffic actors; Figure~\ref{fig:aq_rendering}). Reconciling voice counts requires distinguishing allocated \ac{OpenAL} source handles from simultaneously playing voices via internal source accounting. At the $N_{\text{max}} = 10$ cap in performance mode, each active vehicle pre-allocates approximately \num{10} \ac{OpenAL} source handles covering continuous layers plus idle event slots (horn/bell, turn signal, drift, suspension bump, and collision), totaling \numrange{103}{105} vehicular handles alongside \num{10} global environmental and cabin UI handles (\num{4} semantic map emitters, \num{2} weather streams, \num{1} city loop, \num{2} radio handles, and \num{1} seatbelt alert), or \numrange{113}{115} allocated handles in total; disabling performance mode expands per-vehicle wheel rolling and bump handles to \numrange{185}{186}.

By contrast, simultaneously playing voices remain much lower at \numrange{31}{42} active voices: during steady-state driving in performance mode, each moving vehicle actively plays \numrange{3}{4} continuous layers (powertrain, primary rolling contact, consolidated secondary tire noise, plus ego wind), yielding roughly \numrange{30}{41} playing vehicular voices alongside \numrange{1}{3} active ambient streams, well below \ac{OpenAL} Soft's default \num{256}-voice mixer limit.
When a vehicle leaves $R_{\text{max}}$ or drops out of the nearest-\num{10} set, its non-siren sources are stopped while cached static metadata inside $R_{\text{data}}$ is retained.

\paragraph{Emergency Vehicle Siren Override}
To prevent safety-critical warning signals from being culled in dense traffic, any emergency vehicle with active special lights retains its active siren source throughout the outer telemetry radius $R_{\text{data}}$ (\qty{100}{\m} default), even when displaced from the nearest-\num{10} pool.

\subsubsection{Spatially Distributed Environmental Audio}
\label{sec:env_audio}
\begin{figure}[!t]
	\begin{center}
		\includegraphics[width=\columnwidth]{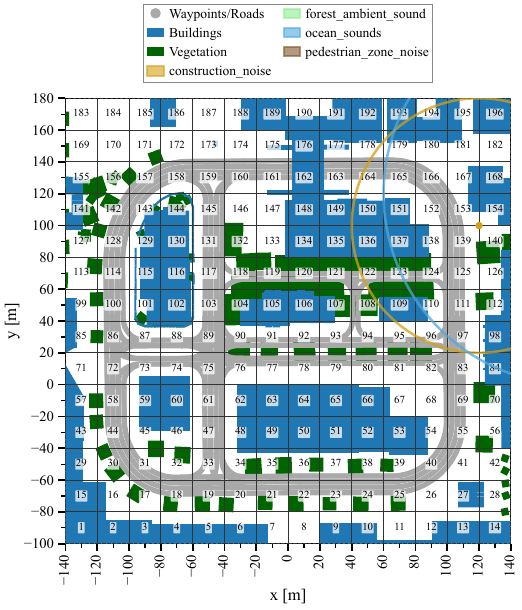}
	\end{center}
	\caption{Semantic map grid (\qtyproduct{20 x 20}{\m} numbered cells 1--196 in Town10HD) defining spatial coordinates, circular point-source radii (e.g., construction noise), and area ambient zones (e.g., pedestrian zones, waterfront sounds).}
	\label{fig:map}
\end{figure}

The map-loading module overlays localized ambient soundscapes onto a \qtyproduct{20 x 20}{\m} semantic grid (Figure~\ref{fig:map}) using two topologies: monophonic 3D point sources with configurable reference radii (e.g., construction or waterfront emitters) and unspatialized stereo area sources triggered when the listener enters polygonal cell sets (e.g., parks or pedestrian zones).

\subsubsection{Performance Degradation Mode}
Enabling performance mode (active by default) disables per-frame per-wheel physics \ac{RPC} queries and consolidates four-wheel rolling/bump emitters into a single chassis-centered source per vehicle, substantially reducing client-server polling latency in dense scenes (Section~\ref{sec:runtime_eval}).

\subsection{Perceptual Cabin Filtering, Resampling Order, and Buffer Caching}
\label{sec:dsp_filtering}

CARLAcoustics models airborne sound transmission into the cabin as a lightweight perceptual approximation using offline two-biquad \ac{IIR} asset conditioning implemented in process via SciPy second-order sections: a high-shelf stage (corner frequency $f_c = 100\text{\,Hz}$, shelf gain $G_{\text{shelf}} = -34\text{\,dB}$, slope $S = 0.7$) cascaded with a low-frequency cavity peaking stage (center frequency $f_{\text{peq}} = 45\text{\,Hz}$, peaking gain $G_{\text{peq}} = +4.5\text{\,dB}$, quality factor $Q = 2.0$), calibrated in Section~\ref{sec:cabin_validation}. While this cascade captures airborne spectral muffling, it does not synthesize structure-borne impact transients such as individual raindrops striking roof sheet metal.

\subsubsection{Processing Order and Pitch-Resampling Interaction}
Because the cabin filter $H_{\text{cabin}}(f)$ is applied offline to base WAV assets prior to \ac{OpenAL}'s dynamic time-scale pitch resampling by factor $p$, resampling stretches the spectrum of the already-filtered buffer. An output frequency $f$ during playback at pitch factor $p$ originates from pre-resampled buffer frequency $f / p$, yielding the pitch-dependent effective cabin transfer function
\begin{equation}
	\label{eq:cabin_pitch_shift}
	H_{\text{effective}}(f; p) = H_{\text{cabin}}\!\left(\frac{f}{p}\right).
\end{equation}
Consequently, doubling playback pitch ($p = 2.0$) shifts the apparent shelf corner from \qty{100}{\Hz} to \qty{200}{\Hz} and the cavity peak from \qty{45}{\Hz} to \qty{90}{\Hz}, whereas halving pitch ($p = 0.5$) lowers them to \qty{50}{\Hz} and \qty{22.5}{\Hz}. Above \qty{1}{\kHz}, where $H_{\text{cabin}}$ approaches its flat \qty{-34}{\dB} shelf asymptote, $H_{\text{effective}}(f; p)$ remains nearly invariant with respect to $p$. Section~\ref{sec:cabin_validation} quantifies this bandwise drift across $p \in [0.5, 2.0]$.

\subsubsection{Shared PCM Buffer Cache and Pre-Staged Perspective Pools}
Without pre-staging and in-memory caching, switching between exterior and interior perspectives would trigger a synchronous offline cabin-filtering step, and each rank-10 vehicle swap would re-open audio files from disk. In CARLAcoustics, both exterior (spatialized traffic and stereo ego variants) and interior (cabin-filtered variants) asset pools are pre-staged once at initialization and preloaded into a shared in-memory buffer cache. Runtime perspective switches and rank-10 traffic handoffs therefore rebind lightweight audio source handles directly against resident memory with zero runtime filtering or disk I/O (benchmarked live in Section~\ref{sec:runtime_eval}).

\section{Acoustic Verification, Cabin Calibration, and Runtime Characterization}
\label{sec:eval_obj}

Validating a decoupled client-side audio framework requires verifying three consecutive layers of the pipeline before assessing human perception: source signal generation, cabin acoustic transfer, and real-time runtime scalability alongside \ac{CARLA}. We therefore organize the technical evaluation into three targeted tasks: (1)~source synthesis verification (Section~\ref{sec:rpm_verification}), which checks whether \ac{OpenAL} pitch resampling of a single base recording preserves proportional firing-order progression (Equation~\ref{eq:orders}) and spectral-envelope consistency across speeds relative to a reference engine synthesizer; (2)~cabin transfer calibration (Section~\ref{sec:cabin_validation}), which tests how closely the lightweight two-biquad cascade approximates measured single-vehicle airborne insertion loss compared with simpler filter baselines and bounds the spectral shift caused by pre-filtering before pitch resampling; and (3)~runtime scalability characterization (Section~\ref{sec:runtime_eval}), which measures audio-update execution, background telemetry polling, live perspective-switch duration, and co-hosted server frame rates up to \num{50} vehicles to establish real-time margins and bottlenecks. Together, these steps establish technical signal fidelity and system feasibility, while human perceptual effectiveness is evaluated separately in Section~\ref{sec:eval_sub}. Extended measurement parameters, bandwise cabin residuals, and runtime diagnostic breakdowns are documented in Appendices~\ref{app:cabin} and~\ref{app:runtime}.

\subsection{Implementation Verification of Engine Harmonic Scaling}
\label{sec:rpm_verification}
\begin{figure*}[t]
	\centering
	\begin{minipage}[b]{0.485\textwidth}
		\centering
		\includegraphics[width=\textwidth]{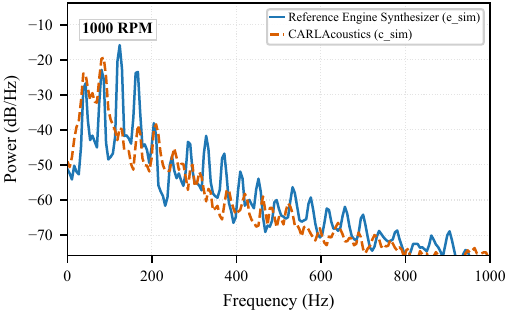}\\[-2pt]
		{\footnotesize (a) \qty{1000}{\RPM}}
	\end{minipage}\hfill
	\begin{minipage}[b]{0.485\textwidth}
		\centering
		\includegraphics[width=\textwidth]{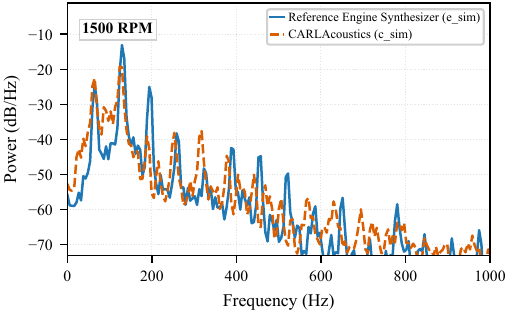}\\[-2pt]
		{\footnotesize (b) \qty{1500}{\RPM}}
	\end{minipage}\\[6pt]
	\begin{minipage}[b]{0.485\textwidth}
		\centering
		\includegraphics[width=\textwidth]{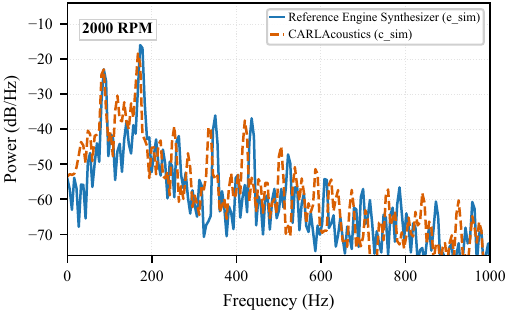}\\[-2pt]
		{\footnotesize (c) \qty{2000}{\RPM}}
	\end{minipage}\hfill
	\begin{minipage}[b]{0.485\textwidth}
		\centering
		\includegraphics[width=\textwidth]{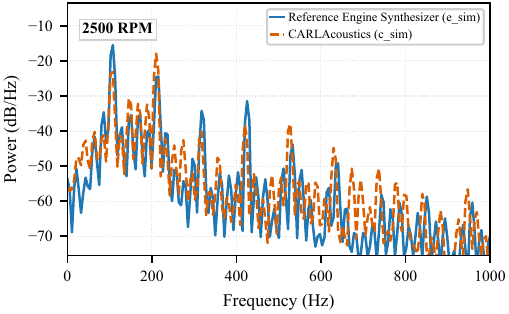}\\[-2pt]
		{\footnotesize (d) \qty{2500}{\RPM}}
	\end{minipage}
	\caption{Normalized frequency spectra comparing the reference engine synthesizer (\textit{e\_sim}) against the resampled CARLAcoustics output (\textit{c\_sim}) across four stationary speeds: (a)~\qty{1000}{\RPM}, (b)~\qty{1500}{\RPM}, (c)~\qty{2000}{\RPM} (nominal base recording), and (d)~\qty{2500}{\RPM}.}
	\label{fig:rpm_spectra}
\end{figure*}

To check whether \ac{OpenAL} real-time pitch resampling preserves proportional firing-order progression, we compared the spectral output of an open-source physical engine synthesizer (\textit{e\_sim}) \cite{angeyaghiEngineSimulatorCommunity} against CARLAcoustics (\textit{c\_sim}) at \num{1000}, \num{1500}, \num{2000}, and \qty{2500}{\RPM} (Figure~\ref{fig:rpm_spectra}). Because CARLAcoustics' nominal ego-engine loop was recorded directly from a steady \qty{2000}{\RPM} operating point of \textit{e\_sim}, this experiment constitutes implementation verification of the resampling pipeline rather than independent validation against a physical engine dynamometer.

Visually, Figure~\ref{fig:rpm_spectra} shows that as engine speed increases from \num{1000} to \qty{2500}{\RPM}, the discrete combustion firing-order peaks shift proportionally upward in frequency, and the dashed CARLAcoustics spectrum (\textit{c\_sim}) aligns closely with the reference synthesizer (\textit{e\_sim}) in both harmonic peak spacing and overall spectral roll-off below roughly \qty{500}{\Hz} to \qty{1}{\kHz}. To quantify this tracking across the \qty{4.15}{\s} recordings, Table~\ref{tab:rpm_harmonic_metrics} estimates the fundamental firing frequency $f_0$ as the median of $f_k / k$ over the first five harmonic peaks (where $f_k$ is the frequency of the $k$-th harmonic peak, $k \in \{1, \dots, 5\}$) from full-record Hann-windowed \acp{FFT} (frequency bin spacing $\Delta f = 0.24\text{\,Hz}$), together with the \num{1}/\num{3}-octave Welch \ac{PSD} correlation $r_{1/3}$ (\qty{25}{\Hz}--\qty{1}{\kHz}). To separate pipeline verification from inter-recording differences, we assess two explicit criteria: (i)~internal pitch-scaling linearity within $\le \qty{2}{\percent}$ of $n / 2000$ (consistent with Equation~\ref{eq:orders}), and (ii)~broadband spectral-envelope consistency with $r_{1/3} \ge 0.80$ across \qty{25}{\Hz}--\qty{1}{\kHz}. Across the four operating points, \textit{c\_sim} tracks $n / 2000$ within \qtyrange{0.0}{0.2}{\percent} at \num{1500} and \qty{2500}{\RPM} and \qty{-1.9}{\percent} at \qty{1000}{\RPM} ($f_0$ progressing from \num{41.26} to \qty{105.13}{\Hz}), satisfying the $\le \qty{2}{\percent}$ resampling-fidelity criterion and remaining smaller than the \qtyrange{0.4}{3.7}{\percent} operating-point offsets relative to the standalone \textit{e\_sim} captures (including at \qty{2000}{\RPM}, where the stored asset operates near \qty{2018}{\RPM} versus \qty{2095}{\RPM} in \textit{e\_sim}). Likewise, \num{1}/\num{3}-octave spectral-shape correlation meets the $r_{1/3} \ge 0.80$ threshold across all speeds ($r_{1/3} \in [0.82, 0.88]$). In practical terms, this confirms that pitch-resampling a single base recording in \ac{OpenAL} suffices to reproduce accurate low-order engine harmonic cues without authoring multi-\ac{RPM} wavetable banks, at the expected trade-off that upper-order harmonic amplitudes above \qty{1}{\kHz} diverge moderately at off-nominal speeds because uniform time-scale resampling shifts fixed intake and exhaust formant resonances together with shaft orders instead of recomputing gas-dynamic resonances per cycle.

\begin{table}[t]
	\centering
	\caption{Quantitative Engine Harmonic Scaling Verification Across \qty{4.15}{\s} Stationary Recordings (Bin Spacing $\Delta f = 0.24\text{\,Hz}$; Fundamental Frequencies $f_{0,\text{c}}$ for \textit{c\_sim}, $f_{0,\text{e}}$ for \textit{e\_sim}, and Difference $\Delta f_0 = f_{0,\text{c}} - f_{0,\text{e}}$)}
	\label{tab:rpm_harmonic_metrics}
	\scriptsize
	\setlength{\tabcolsep}{3.0pt}
	\renewcommand{\arraystretch}{1.14}
	\begin{tabular}{@{}rccccc@{}}
		\toprule
		\textbf{RPM} & $f_{0,\text{c}}$ [Hz] & \textbf{Ratio (Exp.)} & $f_{0,\text{e}}$ [Hz] & $\Delta f_0$ [Hz (\%)] & $r_{1/3}$ \\
		\midrule
		\num{1000} & \num{41.26}  & \num{0.491} (\num{0.500}) & \num{41.09}  & \num[retain-explicit-plus]{+0.18} (\qty[retain-explicit-plus]{+0.4}{\percent}) & \num{0.82} \\
		\num{1500} & \num{63.20}  & \num{0.751} (\num{0.750}) & \num{65.00}  & \num{-1.81} (\qty{-2.8}{\percent}) & \num{0.87} \\
		\num{2000} & \num{84.10}  & \num{1.000} (\num{1.000}) & \num{87.29}  & \num{-3.19} (\qty{-3.7}{\percent}) & \num{0.87} \\
		\num{2500} & \num{105.13} & \num{1.250} (\num{1.250}) & \num{106.41} & \num{-1.28} (\qty{-1.2}{\percent}) & \num{0.88} \\
		\bottomrule
	\end{tabular}
\end{table}

\subsection{Single-Vehicle Cabin Filter Calibration and Pitch-Shift Analysis}
\label{sec:cabin_validation}

This subsection evaluates how closely a lightweight two-biquad filter approximates the measured airborne cabin attenuation of a single passenger vehicle and quantifies how offline pre-filtering interacts with subsequent \ac{OpenAL} pitch resampling. All filter comparisons below represent an in-sample calibration against one measured vehicle geometry, distinct from the composite interior-perspective ratings in Section~\ref{sec:eval_sub}.

\subsubsection{Operational Transfer Function and Two-Biquad Filter}

We quantify airborne cabin attenuation via the operational insertion loss $\textit{IL}(f)$, defined from the exterior-to-interior ratio of complex sound pressure spectra $p_{\text{ext}}(f)$ (measured \qty{0.8}{\m} outside the vehicle body) and $p_{\text{int}}(f)$ (at the driver's head position):
\begin{equation}
	\textit{IL}(f) = 20 \log_{10} \left| \frac{p_{\text{ext}}(f)}{p_{\text{int}}(f)} \right| = -20 \log_{10} \left| \frac{p_{\text{int}}(f)}{p_{\text{ext}}(f)} \right| \quad [\text{dB}].
	\label{eq:insertion_loss}
\end{equation}
Physically, the measured curve exhibits three regimes: low-frequency cabin cavity behavior below \qty{80}{\Hz}, a rising attenuation transition up to roughly \qty{1}{\kHz}, and a finite high-frequency leakage plateau. Unlike an unbounded low-pass filter, a high-shelf structure preserves this nonzero high-frequency transmission plateau (although perceived audibility in playback still depends on source level, playback gain, and acoustic masking).

CARLAcoustics approximates this response with a discrete-time two-biquad cascade in the $z$-domain, combining a high-shelf transfer function $H_{\text{shelf}}(z)$ and a peaking equalizer $H_{\text{peq}}(z)$ (with frequency response $H_{\text{cabin}}(f) = H_{\text{cabin}}(e^{j 2\pi f / f_s})$ at sampling rate $f_s$):
\begin{equation}
	H_{\text{cabin}}(z) = H_{\text{shelf}}(z) \cdot H_{\text{peq}}(z).
\end{equation}
Both stages follow Robert Bristow-Johnson's standard audio equalizer biquad formulation (Audio EQ Cookbook) \cite{bristowjohnsonAudioEQCookbook2021}, evaluated via SoX in the \qty{48}{\kHz} sweep calibration below and realized identically via in-process SciPy second-order sections in the current framework, cascading the high-shelf stage (corner frequency $f_c=100\text{\,Hz}$, gain $G_{\text{shelf}}=-34\text{\,dB}$, slope $S=0.7$) with the low-frequency peaking equalizer (center frequency $f_{\text{peq}}=45\text{\,Hz}$, gain $G_{\text{peq}}=+4.5\text{\,dB}$, quality factor $Q=2.0$) tuned to the in-situ reference below.

\subsubsection{Measurement Protocol and Reference Uncertainty}

\begin{figure*}[ht]
	\centering
	\includegraphics[width=\textwidth]{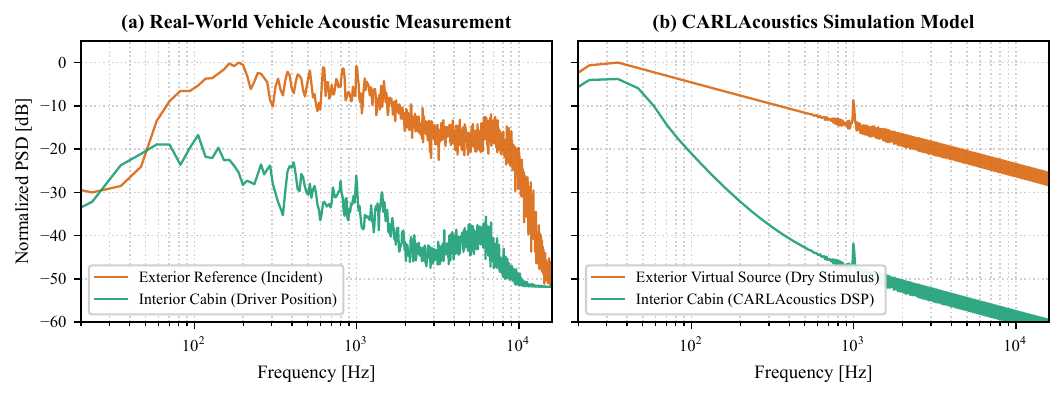}
	\caption{Peak-normalized power spectral density (\acs{PSD}) recorded outside versus inside the cabin: (a)~in-situ stationary vehicle measurement (\qty{0.8}{\m} exterior vs.\ driver's head position); (b)~dry excitation sweep vs.\ CARLAcoustics two-biquad output.}
	\label{fig:lpf_spectra}
\end{figure*}

\begin{figure}[ht]
	\centering
	\includegraphics[width=\columnwidth]{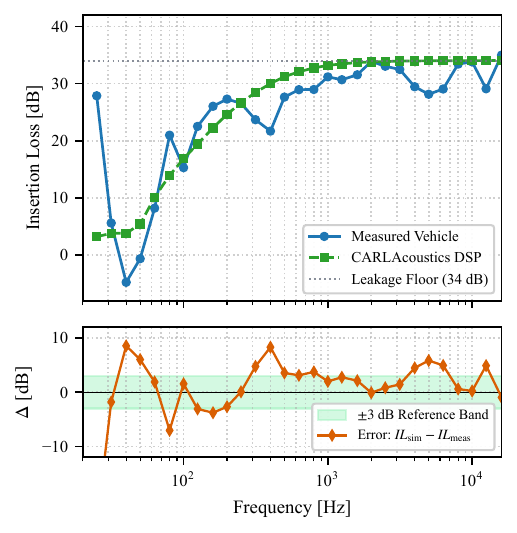}
	\caption{Calibrated vs.\ measured cabin insertion loss $\textit{IL}(f)$ across \num{1}/\num{3}-octave bands. Top: Insertion loss curves and \qty{34}{\dB} shelf asymptote. Bottom: Calibration residual ($\Delta = \textit{IL}_{\text{sim}} - \textit{IL}_{\text{meas}}$) plotted with a $\pm$\,\qty{3}{\dB} visual reference guide.}
	\label{fig:lpf_transfer}
\end{figure}

A fixed external loudspeaker reproduced a \qty{10}{\s} exponential sweep (\qty{20}{\Hz}--\qty{20}{\kHz}) beside a stationary passenger vehicle with doors and windows closed, while a single fixed-gain omnidirectional recorder captured sequential exterior and interior passes. After lag alignment, the transfer function was estimated via Welch cross-spectra ($H_1$ estimator; Appendix~\ref{app:cabin}) and aggregated across \num{29} standard \num{1}/\num{3}-octave bands (\qty{25}{\Hz}--\qty{16}{\kHz}); Figure~\ref{fig:lpf_spectra} compares the peak-normalized spectra, and Figure~\ref{fig:lpf_transfer} displays the resulting bandwise insertion loss (tabulated in full in Table~\ref{tab:cabin_validation_metrics}).

Because this protocol captures a single vehicle, incidence angle, and sequential pass pair rather than simultaneous dual-microphone sweeps across multiple cabins, the resulting curve serves as a prototype calibration reference rather than vehicle-independent acoustic ground truth. In particular, coherence was low below \qty{40}{\Hz} (mean \num{0.09}) and moderate across \qty{100}{\Hz}--\qty{16}{\kHz} (mean \num{0.36}), and high-frequency insertion loss showed estimator sensitivity across the non-stationary sweep segments. The reported fit errors therefore quantify agreement with this single-vehicle reference rather than out-of-sample generalization.

\begin{table}[t]
	\centering
	\caption{In-Sample \num{1}/\num{3}-Octave Calibration-Fit \acs{RMSE} [dB] Compared Against Explicit Baseline Filter Families}
	\label{tab:cabin_baselines}
	\scriptsize
	\setlength{\tabcolsep}{2.8pt}
	\renewcommand{\arraystretch}{1.14}
	\begin{tabularx}{\columnwidth}{@{} L r r r @{}}
		\toprule
		\textbf{Filter Model (Fitted on Same Sweep)} & \textbf{0.1--16\,kHz} & \textbf{40\,Hz--16\,kHz} & \textbf{25\,Hz--16\,kHz} \\
		\midrule
		2nd-order Butterworth LPF ($f_c{=}505.7$\,Hz) & \num{19.21} & \num{18.27} & \num{18.41} \\
		1st-order unity-DC LPF ($f_c{=}48.5$\,Hz) & \num{10.14} & \num{9.95} & \num{10.85} \\
		Constant flat attenuator ($\textit{IL}{=}28.67$\,dB) & \num{4.54} & \num{10.41} & \num{10.92} \\
		1-stage SoX high-shelf (\qty{100}{\Hz}, \qty{-34}{\dB}, $S{=}0.7$) & \num{3.52} & \num{4.65} & \num{6.33} \\
		\textbf{2-stage shelf + \qty{45}{\Hz} PEQ (Ours)} & \textbf{\num{3.52}} & \textbf{\num{4.08}} & \textbf{\num{6.04}} \\
		\bottomrule
	\end{tabularx}
\end{table}

\subsubsection{Calibration Fit and Baseline Comparison}

Comparing the exterior and interior \acp{PSD} in Figure~\ref{fig:lpf_spectra}(a) illustrates why cabin isolation cannot be modeled accurately as a steep low-pass filter: real-world interior attenuation is minimal below roughly \qty{80}{\Hz} (where both curves nearly converge due to cabin cavity transmission) and then stabilizes into a roughly constant \qtyrange{30}{34}{\dB} vertical separation above \qty{1}{\kHz} until loudspeaker roll-off near \qty{10}{\kHz}. Figure~\ref{fig:lpf_spectra}(b) shows that CARLAcoustics' two-biquad filter reproduces this widening transition and flat \qty{34}{\dB} high-frequency separation, confirming that shelf-based models fit this single-vehicle calibration reference better than the tested unbounded low-pass baselines while preserving a finite high-frequency transmission plateau.

Figure~\ref{fig:lpf_transfer} directly overlays the resulting \num{1}/\num{3}-octave insertion loss curves (top) and bandwise calibration residuals (bottom). The simulated curve tracks all three physical regimes of the measured vehicle (low-frequency cavity dip near \qtyrange{40}{60}{\Hz}, rising transition from \qty{80}{\Hz} to \qty{1}{\kHz}, and \qty{34}{\dB} leakage plateau above \qty{1}{\kHz}), while residuals stay near the $\pm$\,\qty{3}{\dB} visual reference guide across most bands except at the low-coherence \qty{25}{\Hz} band and narrow chassis-specific structural resonances (\qtyrange{40}{80}{\Hz}, \qty{400}{\Hz}, and \qty{5}{\kHz}). Consequently, two biquad stages capture the broadband airborne attenuation envelope at negligible computational cost while intentionally leaving narrow vehicle-specific resonances unmodeled (complete bandwise residuals appear in Table~\ref{tab:cabin_validation_metrics}; the $\pm$\,\qty{3}{\dB} band is strictly a visual reference rather than a perceptual-equivalence threshold).

Quantitatively across the primary \qty{100}{\Hz}--\qty{16}{\kHz} calibration range, shelf-based models substantially outperformed unbounded low-pass baselines (Table~\ref{tab:cabin_baselines}): first- and second-order low-pass fits yielded \ac{RMSE} values of \num{10.14} and \qty{19.21}{\dB}, respectively, and a constant flat attenuator yielded \qty{4.54}{\dB}, whereas both shelf-based configurations achieved \qty{3.52}{\dB}. Adding the \qty{45}{\Hz} peaking stage lowered \ac{RMSE} over the extended \qty{40}{\Hz}--\qty{16}{\kHz} range from \num{4.65} to \qty{4.08}{\dB} (and from \num{6.33} to \qty{6.04}{\dB} when including the low-coherence \qty{25}{\Hz} band), improving the low-frequency cavity fit without altering the \qty{100}{\Hz}--\qty{16}{\kHz} error.

\begin{table}[t]
	\centering
	\caption{Effect of Filter-Before-Resampling Order $H_{\text{effective}}(f; p) = H_{\text{cabin}}(f/p)$ Across Playback Pitch Factors $p$ (Effective Frequencies $f_{c,\text{eff}} = p f_c$ and $f_{\text{peq,eff}} = p f_{\text{peq}}$; Analytical Bristow-Johnson Two-Biquad Cascade~\cite{bristowjohnsonAudioEQCookbook2021} at Sampling Rate $f_s = 44.1\text{\,kHz}$, Yielding \qty{3.51}{\dB} at $p = 1.00$ vs.\ \qty{3.52}{\dB} From \qty{48}{\kHz} SoX Sweep Deconvolution in Tables~\ref{tab:cabin_baselines} and~\ref{tab:cabin_validation_metrics}; Max Bandwise Difference $\le$\,\qty{0.05}{\dB})}
	\label{tab:cabin_pitch_shift}
	\scriptsize
	\setlength{\tabcolsep}{2.8pt}
	\renewcommand{\arraystretch}{1.14}
	\begin{tabular}{@{}ccccccc@{}}
		\toprule
		\textbf{Pitch} & $f_{c,\text{eff}}$ / $f_{\text{peq,eff}}$ & \multicolumn{2}{c}{\textbf{Effective $\textit{IL}$ [dB]}} & \multicolumn{2}{c}{\textbf{RMS Drift vs.\ $p{=}1$}} & \textbf{RMSE vs.} \\
		$p$ & [Hz] & \qty{100}{\Hz} & \qty{250}{\Hz} & \qtyrange{0.1}{1}{\kHz} & \qtyrange{1}{16}{\kHz} & \textbf{Meas. [dB]} \\
		\midrule
		\num{0.50} & $50.0 / 22.5$  & \num{24.73} & \num{31.16} & \qty{4.59}{\dB} & \qty{0.17}{\dB} & \num{4.93} \\
		\num{0.75} & $75.0 / 33.8$  & \num{20.36} & \num{28.87} & \qty{2.15}{\dB} & \qty{0.09}{\dB} & \num{3.90} \\
		\num{1.00} & $100.0 / 45.0$ & \num{16.87} & \num{26.64} & \qty{0.00}{\dB} & \qty{0.00}{\dB} & \num{3.51} \\
		\num{1.25} & $125.0 / 56.3$ & \num{13.95} & \num{24.57} & \qty{1.91}{\dB} & \qty{0.11}{\dB} & \num{3.61} \\
		\num{1.50} & $150.0 / 67.5$ & \num{11.30} & \num{22.68} & \qty{3.64}{\dB} & \qty{0.24}{\dB} & \num{4.04} \\
		\num{1.80} & $180.0 / 81.0$ & \num{8.04}  & \num{20.64} & \qty{5.59}{\dB} & \qty{0.42}{\dB} & \num{4.82} \\
		\num{2.00} & $200.0 / 90.0$ & \num{5.92}  & \num{19.40} & \qty{6.82}{\dB} & \qty{0.55}{\dB} & \num{5.43} \\
		\bottomrule
	\end{tabular}
\end{table}

\subsubsection{Quantifying Filter-Before-Resampling Frequency Drift}

Because CARLAcoustics applies $H_{\text{cabin}}$ offline before \ac{OpenAL} pitch resampling, dynamic playback at pitch factor $p$ realizes the frequency-scaled response $H_{\text{cabin}}(f/p)$ (Equation~\ref{eq:cabin_pitch_shift}) rather than a pitch-invariant filter. To quantify this interaction across $p \in [0.50, 2.00]$, Table~\ref{tab:cabin_pitch_shift} evaluates the analytical Bristow-Johnson two-biquad cascade \cite{bristowjohnsonAudioEQCookbook2021} at the \qty{44.1}{\kHz} asset sampling rate (agreeing with the \qty{48}{\kHz} SoX sweep deconvolution within \qty{0.05}{\dB} per band at $p = 1.00$). Over \qtyrange{1}{16}{\kHz}, where the shelf approaches its flat \qty{-34}{\dB} asymptote, RMS drift relative to nominal pitch remained at most \qty{0.55}{\dB}. In the \qty{100}{\Hz}--\qty{1}{\kHz} transition band, however, frequency scaling induced up to \qty{6.82}{\dB} of RMS drift and raised \qty{100}{\Hz}--\qty{16}{\kHz} calibration \ac{RMSE} from \qty{3.51}{\dB} at $p = 1.00$ to \qty{4.82}{\dB} at the rolling cap ($p = 1.80$) and \qty{5.43}{\dB} at $p = 2.00$. Nominal-pitch sweep calibration therefore does not fully capture dynamically resampled playback; moving the cabin biquad stage downstream of pitch resampling (e.g., via an \ac{OpenAL} Soft auxiliary effect) remains a practical future refinement for pitch-invariant cabin coloration.

\subsection{Soft-Real-Time Runtime Characterization}
\label{sec:runtime_eval}

With pre-staged assets and bounded source rendering, main-loop audio updates remained predominantly within the \qty{10}{\ms} (\qty{100}{\Hz}) target budget across all tested traffic densities, whereas background telemetry polling became the limiting factor in dense scenes. Figure~\ref{fig:runtime_scaling} and Table~\ref{tab:runtime_scaling} separate client-side audio execution and telemetry polling from the frame-rate impact on the co-hosted \ac{CARLA} server. All timings characterize software execution and perspective-switch duration on the test workstation rather than end-to-end telemetry-to-acoustic output latency.

\subsubsection{Benchmark Setup and Source Accounting}

CARLAcoustics and \ac{CARLA} ran on the same Windows~11 mobile
workstation, equipped with an Intel Core i7-9750H,
\qty{31.8}{\GB} RAM, and an NVIDIA GeForce RTX~2070 with Max-Q
Design. Trials used isolated worker subprocesses and
high-resolution nanosecond performance counter timing. All three benchmark phases were recorded in a single run on the pre-SciPy build across the \num{38}-asset pre-release WAV pool using external SoX~14.4.2 startup pre-staging, prior to the public release replacing external SoX pre-staging with in-process SciPy biquads and swapping purged third-party WAVs for \num{50} normalized open-licensed demonstration assets (exact tested revision and archived benchmark logs are pinned in Appendix~\ref{app:runtime}). In the asset conditioning phase, exterior file staging and interior SoX~14.4.2 biquad filtering were timed across the \num{38} WAV assets over \num{5} repeats after a disk-cache warm-up pass. In the traffic scaling phase (free-spectator listener with all traffic vehicles using pitch-shift combustion synthesis), \ac{CARLA}~0.9.16 ran on Town10HD\_Opt at Low quality and \num{1280}$\,\times\,$\num{720} resolution in free-running asynchronous mode, spawning Traffic Manager vehicles around the urban intersection hub at $N \in \{0, 1, 5, 10, 20, 30, 50\}$ across audio-disabled, performance-mode-enabled (\textit{perf-on}), and mode-disabled (\textit{perf-off}) runs; each measurement window lasted \qty{10.0}{\s} after a \qty{1.5}{\s} settling period and \qty{3.0}{\s} discarded warm-up. In the perspective switching phase, an ego vehicle underwent \num{6} alternating exterior/interior toggles with \num{150} steady-state steps after each toggle.

Spatial culling restricts active audio rendering to the nearest \num{10} vehicles within an \qty{80}{\m} radius; the $N = 50$ condition therefore evaluates a dense traffic scene with a bounded audible subset rather than \num{50} concurrently mixed vehicles. Enabling performance mode further reduces allocated \ac{OpenAL} handles (from \numrange{185}{186} to \numrange{113}{115} handles at $N \ge 20$, including \num{10} global handles) by replacing four wheel-contact emitters per vehicle with a single chassis-centered rolling source (Section~\ref{sec:aq_render}).

\subsubsection{Steady-State Audio Updates and Rank Turnover}

Main-loop audio-update duration scaled with the active audible subset and plateaued once the \num{10}-vehicle spatial cap saturated (Figure~\ref{fig:runtime_scaling}a, Table~\ref{tab:runtime_scaling}). With performance mode enabled, median step time rose from \qty{1.50}{\ms} at $N = 10$ to \qtyrange{3.99}{5.15}{\ms} across $N \in \{20, 30, 50\}$, with \num{95}th-percentile times at or below \qty{6.91}{\ms}. Because resident \ac{PCM} buffers avoid disk access during culling-boundary handoffs, deadline compliance remained high: no recorded steps exceeded \qty{10}{\ms} for $N \le 10$, and empirical percentile bounds indicate compliance above \qty{99}{\percent} at $N \in \{20, 30\}$ and at least \qty{95}{\percent} at $N = 50$ (\qtyrange{1}{5}{\percent} of steps exceeding \qty{10}{\ms}, with a \num{99}th-percentile duration of \qty{15.10}{\ms}). Disabling performance mode added only \qtyrange{0.38}{1.08}{\ms} to the median audio-update step at $N \ge 20$, indicating that its primary effect lies in telemetry polling rather than audio-loop execution.

\subsubsection{Telemetry Polling and State Freshness}

Background telemetry polling was the dominant scaling bottleneck at high vehicle counts. Bypassing per-wheel physics queries in performance mode reduced median polling time by \num{7.9}$\times$ to \num{77.6}$\times$ across active traffic scenes (Table~\ref{tab:runtime_scaling}) and kept polling below \qty{0.45}{\ms} for $N \le 10$. At $N = 50$, however, unbatched per-actor \ac{RPC} calls still required a median of \qty{58.19}{\ms} (\qty{14.2}{\Hz} state refresh) with performance mode enabled, versus \qty{498.94}{\ms} (\qty{2.0}{\Hz}) when disabled. Because \ac{OpenAL} Soft mixes continuously on its own audio thread, playback continues uninterrupted between state refreshes, but traffic kinematics in dense scenes do not update at the nominal \qty{100}{\Hz} audio-step rate. Currently, the polling loop issues separate synchronous \ac{RPC} calls for each actor's transform and velocity; reading all actor transforms and velocities from a single batched world-snapshot query per simulation tick would replace $O(N)$ network round-trips with one state-packet read, offering a direct path to lowering this overhead in future versions.

\subsubsection{Startup Cost and Live Perspective Switching}

Pre-staging shifts offline cabin conditioning from runtime switching to initialization. In the benchmarked pre-SciPy build, filtering the \num{38}-asset library via external SoX~14.4.2 subprocesses required a median of \qty{5.97}{\s}, whereas toggling between resident interior and exterior asset pools completed in a median of \qty{1.27}{\ms} when entering the cabin and \qty{6.85}{\ms} when returning outside, both below the \qty{10}{\ms} audio-step budget. Once buffers are preloaded into \ac{OpenAL} memory, steady-state main-loop steps and perspective switches do not invoke offline filtering; replacing external SoX pre-staging with in-process SciPy biquads in the public release therefore eliminates external subprocess overhead at initialization without altering steady-state update or switching paths. This low switching overhead trades off against initialization latency and memory footprint: in the benchmarked run, cold-start constructor execution required \qtyrange{13.8}{15.8}{\s} (with an elevated first-step warm-up of \qtyrange{186.6}{223.1}{\ms}), and process working-set memory remained \qtyrange{918}{924}{\MB}.

\subsubsection{Simulator Frame-Rate Impact and Polling Trade-Offs}

\begin{figure*}[t]
	\centering
	\includegraphics[width=\textwidth]{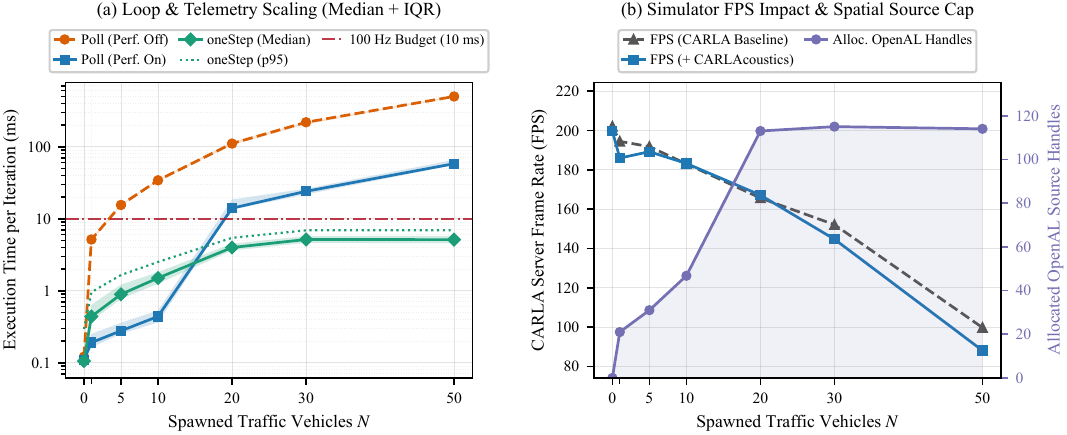}
	\caption{Live co-hosted runtime characterization across spawned traffic vehicles $N$ on mobile workstation hardware: (a)~steady-state iteration time (logarithmic scale, median with \ac{IQR} shading) comparing telemetry polling (performance mode on vs.\ off) and main-loop audio updates against the \qty{10}{\ms} (\qty{100}{\Hz}) step budget; (b)~\ac{CARLA} server \ac{FPS} with and without CARLAcoustics alongside allocated \ac{OpenAL} source handles bounded by the \qty{80}{\m} / \num{10}-vehicle spatial cap.}
	\label{fig:runtime_scaling}
\end{figure*}

On the co-hosted workstation, \ac{CARLA} server \ac{FPS} remained close to the audio-disabled baseline for $N \le 20$ ($\Delta\text{FPS}$ between \qty{-4.4}{\percent} and \qty[retain-explicit-plus]{+0.9}{\percent}; Figure~\ref{fig:runtime_scaling}b, Table~\ref{tab:runtime_scaling}), before declining by \qty{4.9}{\percent} at $N = 30$ and \qty{11.7}{\percent} at $N = 50$ (\qty{88.1}{\FPS} vs.\ \qty{99.8}{\FPS} baseline). Enabling performance mode improved telemetry freshness substantially without consistently raising server \ac{FPS}; in several densities, \textit{perf-off} produced slightly higher server frame rates while delivering far fewer actor queries per second (\qty{2.0}{\Hz} vs.\ \qty{14.2}{\Hz} at $N = 50$). This behavior is consistent with self-throttled polling imposing lower aggregate query load on the server, although run-to-run variation in free-running asynchronous traffic limits strict causal attribution, and exact frame-rate margins remain specific to the tested hardware and workload.

\begin{table*}[t]
	\centering
	\caption{Live Co-Hosted Runtime Characterization Across Spawned Traffic Densities (\qty{100}{\Hz} Target Step Budget, Town10HD\_Opt, Performance Mode Enabled Except ``Poll Off'' / ``FPS Off''). Exceedance bounds are derived from empirical step percentiles. Allocated handles cover vehicles within the \qty{80}{\m} render radius (capped at \num{10}) plus \num{10} global handles once active, whereas column~2 counts polled actors within $R_{\text{data}} = 100\text{\,m}$.}
	\label{tab:runtime_scaling}
	\scriptsize
	\setlength{\tabcolsep}{4.2pt}
	\renewcommand{\arraystretch}{1.15}
	\begin{tabular}{@{}rrrcccccccc@{}}
		\toprule
		$N$ & \textbf{In \qty{100}{\m}} & \textbf{Alloc.} & \textbf{Audio Step Med (IQR) / p95} & \textbf{Steps} & \textbf{Poll On Med / p95} & \textbf{Poll Off} & \textbf{Poll} & \textbf{Client CPU /} & \textbf{CARLA FPS} & $\Delta$\,\textbf{FPS} \\
		\textbf{Veh.} & \textbf{Radius} & \textbf{Handles} & \textbf{[ms]} & $>10$\,\textbf{ms} & \textbf{[ms]} & \textbf{Med [ms]} & \textbf{Speedup} & \textbf{RAM [MB]} & \textbf{Base / On / Off} & \textbf{On [\%]} \\
		\midrule
		0  & 0.0  & 0.0   & 0.11 (0.05) / 0.30 & \qty{0}{\percent}       & 0.11 / 0.28   & 0.12   & \num{1.1}$\times$  & 1.5\% / 918 & 202.2 / 199.7 / 190.5 & \qty{-1.2}{\percent} \\
		1  & 1.0  & 21.0  & 0.44 (0.26) / 0.96 & \qty{0}{\percent}       & 0.19 / 0.40   & 5.15   & \num{27.0}$\times$ & 1.6\% / 918 & 194.5 / 186.1 / 192.6 & \qty{-4.4}{\percent} \\
		5  & 5.0  & 31.0  & 0.89 (0.45) / 1.66 & \qty{0}{\percent}       & 0.28 / 0.53   & 15.55  & \num{55.9}$\times$ & 1.9\% / 919 & 191.9 / 189.3 / 192.7 & \qty{-1.3}{\percent} \\
		10 & 8.0  & 46.8  & 1.50 (0.56) / 2.51 & \qty{0}{\percent}       & 0.44 / 0.74   & 34.20  & \num{77.6}$\times$ & 2.6\% / 921 & 183.1 / 183.3 / 178.8 & \qty[retain-explicit-plus]{+0.1}{\percent} \\
		20 & 18.7 & 113.0 & 3.99 (0.88) / 5.43 & $<$\,\qty{1}{\percent}      & 14.01 / 19.66 & 110.67 & \num{7.9}$\times$  & 4.1\% / 920 & 165.7 / 167.2 / 163.4 & \qty[retain-explicit-plus]{+0.9}{\percent} \\
		30 & 24.6 & 115.0 & 5.15 (1.12) / 6.91 & $<$\,\qty{1}{\percent}      & 24.05 / 30.77 & 218.76 & \num{9.1}$\times$  & 4.2\% / 920 & 152.2 / 144.8 / 137.8 & \qty{-4.9}{\percent} \\
		50 & 36.9 & 114.0 & 5.13 (1.21) / 6.91 & \qtyrange{1}{5}{\percent} & 58.19 / 79.21 & 498.94 & \num{8.6}$\times$  & 3.8\% / 923 & 99.8 / 88.1 / 91.0   & \qty{-11.7}{\percent} \\
		\bottomrule
	\end{tabular}
\end{table*}

\section{Exploratory Multimedia Perception Study}
\label{sec:eval_sub}

To assess the perceptual feasibility of CARLAcoustics and identify perceptual failure modes, we conducted an exploratory online multimedia perception study ($N = 52$) using prerecorded audio-visual (\num{1920}$\,\times\,$\num{1080}, \num{2}-channel \qty{48}{\kHz} AAC) and audio-only stimuli captured from \ac{CARLA}. Because participants watched prerecorded clips on self-owned playback hardware rather than steering interactively in a calibrated simulator cab, the study evaluates multimedia perceptual feasibility across four tasks: (1)~out-of-view hazard identification (audio-visual vs.\ silent video), (2)~pure-audio lateral and trajectory localization, (3)~perceived realism across exterior and cabin-isolation perspectives, and (4)~velocity estimation for a highway driving stimulus.

\subsection{Participants, Stimuli, and Statistical Analysis Plan}

\begin{figure*}[ht]
	\centering
	\includegraphics[width=\textwidth]{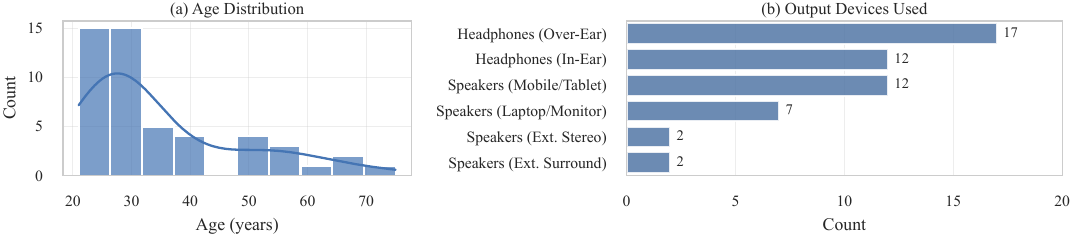}
	\caption{Participant demographics ($N = 52$): valid age distribution ($n = 50$, left) and playback hardware grouped into Headphones ($n = 29$) and Speakers ($n = 23$) (right).}
	\label{fig:demo1}
\end{figure*}

Participants were recruited via convenience and snowball sampling through university email invitations and campus flyers at Karlsruhe University of Applied Sciences. Eligibility was open to consenting adults (at least \num{18}\,years of age) without compensation; headphone playback was recommended in the study invitation but not enforced as an exclusion criterion. Fifty-two adults completed the anonymous \qtyrange{10}{15}{\minute} online questionnaire (item structure and response scales summarized in Table~\ref{tab:app_questionnaire}, Appendix~\ref{app:survey}) with no missing perceptual-task responses (\num{35} male, \num{17} female; \num{51}/\num{52} holding a valid passenger-car driver's license; \num{47} reporting unrestricted hearing and \num{5} mildly restricted hearing; \num{50} valid numeric age entries, mean $35.1 \pm 13.6$\,years, after excluding two implausible entries from age descriptives only). Participation was voluntary and fully anonymous (no names, contact details, or IP addresses were logged), all respondents provided electronic informed consent before starting the non-interventional multimedia tasks, and results are reported exclusively in aggregated form. Based on a preliminary inquiry describing this anonymous, non-interventional adult survey protocol, the Ethics Committee of Karlsruhe University of Applied Sciences indicated that a formal ethics vote did not appear required; no formal ethics-committee review was conducted and no formal clearance certificate was issued. Participants listened on self-owned hardware grouped into headphones ($n = 29$) and speakers ($n = 23$; Figure~\ref{fig:demo1}). Because both groups evaluated identical prerecorded two-channel binaural streams, hardware comparisons reflect playback of a shared binaural render on self-owned devices rather than separately optimized headphone and loudspeaker mixes. For copyright compliance, unverified third-party recordings used in the pre-release stimulus mix were purged from public version history and replaced in the public repository by \num{50} loudness-normalized, open-licensed audio assets with equivalently adapted configuration gains. These public replacement assets serve as functional demonstrations rather than study stimuli, and the original prerecorded study clips cannot be publicly redistributed.

To control false positives across multiple comparisons, the eight task-level outcomes in Table~\ref{tab:survey_stats} form a single primary test family adjusted with the Holm--Bonferroni procedure ($\alpha = 0.05$), whereas playback-hardware, sim-racing, driving-frequency, and collision-loudness analyses are treated as exploratory. Within-participant contrasts use paired tests suited to each response scale: paired binary tests for audio-versus-silence hazard detection, binomial tests against \qty{50}{\percent} chance for lateral side identification, and non-parametric paired rank tests for ordinal realism ratings and speed-bracket shifts. Independent subgroup comparisons use non-parametric rank or contingency tests; for overall realism, each participant's \num{14} item ratings were averaged first so participants remained the independent unit of analysis. Exact test formulations, \ac{CI} estimators, demographic counts, and exploratory test summaries are documented in Appendix~\ref{app:survey}.

\begin{table*}[t]
	\centering
	\caption{Summary of Primary Perceptual Outcomes ($N = 52$, Holm--Bonferroni Adjusted Across $m = 8$ Primary Tests; Raw/Adjusted $p_{\text{raw}}, p_{\text{Holm}}$). McNemar tuples list paired counts $(n_{00}, n_{01}, n_{10}, n_{11})$ (both incorrect, audio-only correct, silent-only correct, both correct), with continuity-corrected $\chi^2_{\text{cc}}$ shown descriptively alongside exact McNemar $p_{\text{raw}}$; $k$ denotes binomial successes, $n_{\neq 0}$ non-zero paired differences, $W$ the Wilcoxon signed-rank statistic (tie-corrected normal approximation without continuity correction), and $\Delta$ the mean paired shift. Under an exact tie-aware sign-flip permutation sensitivity check, speed absolute error yields $p = 0.0531$, whereas all other primary outcomes remain strongly significant (Appendix~\ref{app:survey}).}
	\label{tab:survey_stats}
	\scriptsize
	\setlength{\tabcolsep}{3.0pt}
	\renewcommand{\arraystretch}{1.15}
	\begin{tabularx}{\linewidth}{@{} >{\RaggedRight}X l c c l c c c @{}}
		\toprule
		\textbf{Task / Outcome} & \textbf{Test \& Counts / Ties} & \textbf{Baseline} & \textbf{Audio / Obs.} & \textbf{Effect Size \& \qty{95}{\percent} CI} & \textbf{Stat.} & $p_{\text{raw}}$ & $p_{\text{Holm}}$ \\
		\midrule
		\textit{S01} Ambulance detection & McNemar $(1, 50, 0, 1)$ & \qty{1.9}{\percent} (\num{1}/\num{52}) & \qty{98.1}{\percent} (\num{51}/\num{52}) & \qty[retain-explicit-plus]{+96.2}{\pp} $[+84.7, +98.4]$ & $\chi^2_{\text{cc}}{=}48.02$ & \num[tight-spacing=true]{1.78e-15} & \num[tight-spacing=true]{1.42e-14} \\
		\textit{S03} Truck overtake & McNemar $(20, 24, 1, 7)$ & \qty{15.4}{\percent} (\num{8}/\num{52}) & \qty{59.6}{\percent} (\num{31}/\num{52}) & \qty[retain-explicit-plus]{+44.2}{\pp} $[+28.4, +56.9]$ & $\chi^2_{\text{cc}}{=}19.36$ & \num[tight-spacing=true]{1.55e-6} & \num[tight-spacing=true]{7.75e-6} \\
		\textit{O1} Left side (audio) & Binomial (\num{52} vs.\ \qty{50}{\percent}) & \qty{50.0}{\percent} & \qty{78.8}{\percent} (\num{41}/\num{52}) & Wilson $[66.0\%, 87.8\%]$ & $k{=}41$ & \num[tight-spacing=true]{3.59e-5} & \num[tight-spacing=true]{1.44e-4} \\
		\textit{O2} Right side (audio) & Binomial (\num{52} vs.\ \qty{50}{\percent}) & \qty{50.0}{\percent} & \qty{73.1}{\percent} (\num{38}/\num{52}) & Wilson $[59.7\%, 83.2\%]$ & $k{=}38$ & \num{0.0012} & \num{0.0024} \\
		Cabin Wind ($\text{In}{-}\text{Out}$) & Wilcoxon ($n_{\neq 0}{=}31$, \num{21} ties) & $2.46 \pm 1.04$ & $3.12 \pm 0.98$ & $\Delta{=}{+}0.65$ $[+0.37, +0.93]$, $r_{\text{rb}}{=}0.79$ & $W{=}52.5$ & \num[tight-spacing=true]{7.13e-5} & \num[tight-spacing=true]{2.14e-4} \\
		Cabin Rain ($\text{In}{-}\text{Out}$) & Wilcoxon ($n_{\neq 0}{=}31$, \num{21} ties) & $4.04 \pm 0.68$ & $3.31 \pm 0.96$ & $\Delta{=}{-}0.73$ $[-0.96, -0.50]$, $r_{\text{rb}}{=}{-}0.95$ & $W{=}12.5$ & \num[tight-spacing=true]{9.79e-7} & \num[tight-spacing=true]{5.88e-6} \\
		Speed signed error & Wilcoxon ($n_{\neq 0}{=}42$, \num{10} ties) & \num{-1.46} (med \num{-2}) & \num[retain-explicit-plus]{+0.50} (med \num{0}) & $\Delta{=}{+}1.96$ $[+1.54, +2.38]$, $r_{\text{rb}}{=}0.96$ & $W{=}17.0$ & \num[tight-spacing=true]{7.25e-9} & \num[tight-spacing=true]{5.07e-8} \\
		Speed absolute error & Wilcoxon ($n_{\neq 0}{=}36$, \num{16} ties) & $2.08 \pm 1.43$ & $1.58 \pm 1.39$ & $\Delta{=}{-}0.50$ $[-0.97, -0.03]$, $r_{\text{rb}}{=}{-}0.35$ & $W{=}216.0$ & \num{0.0374} & \num{0.0374} \\
		\bottomrule
	\end{tabularx}
\end{table*}

\subsection{Out-of-View Hazard Identification (Audio vs.\ Silence)}

\begin{figure*}[t]
	\centering
	\includegraphics[width=\textwidth]{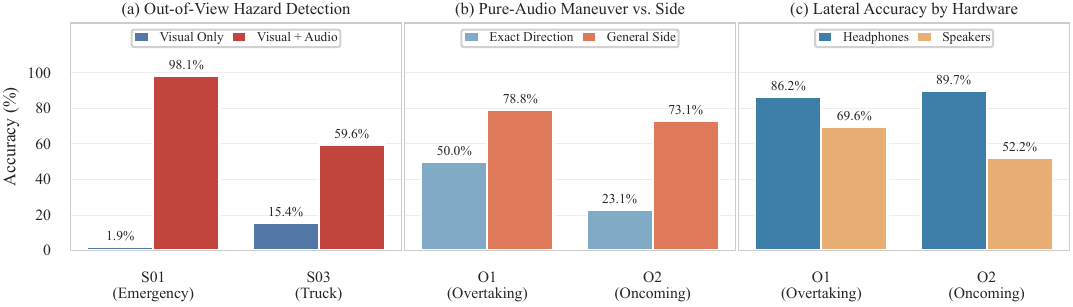}
	\caption{Perceptual accuracy outcomes ($N = 52$): (a)~out-of-view hazard identification (\textit{Visual Only} vs.\ \textit{Visual + Audio}) for the ambulance (\textit{S01}) and overtaking truck (\textit{S03}); (b)~pure-audio exact maneuver vs.\ lateral side accuracy for overtaking-left (\textit{O1}) and oncoming-right (\textit{O2}) traffic; and (c)~exploratory lateral side detection stratified by playback hardware (Headphones, $n = 29$, vs.\ Speakers, $n = 23$) on identical binaural streams.}
	\label{fig:hazard_localization}
\end{figure*}

Identification was higher for the audio-enabled presentations than for the preceding silent presentations in both tested clips (Figure~\ref{fig:hazard_localization}a, Table~\ref{tab:survey_stats}). Correct identification of the approaching ambulance (\textit{S01}) reached \qty{98.1}{\percent} (\num{51}/\num{52}) with audio compared with \qty{1.9}{\percent} (\num{1}/\num{52}) in the preceding silent presentation (\num[retain-explicit-plus]{+96.2} percentage points, $p_{\text{Holm}} = 1.42 \times 10^{-14}$), and identification of the overtaking heavy truck (\textit{S03}) reached \qty{59.6}{\percent} (\num{31}/\num{52}) compared with \qty{15.4}{\percent} (\num{8}/\num{52}; \num[retain-explicit-plus]{+44.2} percentage points, $p_{\text{Holm}} = 7.75 \times 10^{-6}$). Although these differences illustrate the salience of audible hazard cues under restricted visual information, the silent baseline and fixed silent-first presentation order do not isolate spatialization or Doppler cues from monaural alerting or task familiarity (Section~\ref{sec:discussion}).

\subsection{Pure-Audio Lateral and Trajectory Localization}

In the two audio-only scenarios, an overtaking vehicle on the left (\textit{O1}) and an oncoming vehicle on the right (\textit{O2}), listeners reliably identified the lateral side of the sound source while showing asymmetric front--back trajectory accuracy (Figure~\ref{fig:hazard_localization}b, Table~\ref{tab:survey_stats}). Lateral side accuracy reached \qty{78.8}{\percent} in \textit{O1} ($p_{\text{Holm}} = 1.44 \times 10^{-4}$) and \qty{73.1}{\percent} in \textit{O2} ($p_{\text{Holm}} = 0.0024$), both significantly exceeding the \qty{50}{\percent} chance baseline. Exact maneuver classification reached \qty{50.0}{\percent} (\num{26}/\num{52}, Wilson \qty{95}{\percent} \ac{CI} $[36.9\%, 63.1\%]$; exact binomial vs.\ \num{1}/\num{7} chance $p = 1.14 \times 10^{-9}$) in \textit{O1}, but dropped to \qty{23.1}{\percent} (\num{12}/\num{52}, $[13.7\%, 36.1\%]$; vs.\ \num{1}/\num{7} chance $p = 0.0752$) in \textit{O2} (paired \textit{O1} vs.\ \textit{O2} exact McNemar $p = 0.0043$). Conditional on selecting the correct lateral side and a travel direction ($n = 32$ per scenario), longitudinal accuracy reached \qty{81.2}{\percent} (\num{26}/\num{32}; exact binomial vs.\ \qty{50}{\percent} $p = 0.0005$) in \textit{O1} versus \qty{37.5}{\percent} (\num{12}/\num{32}; $p = 0.2153$) in \textit{O2}, where \qty{38.5}{\percent} of all participants (\num{20}/\num{52}) perceived the oncoming-right vehicle as overtaking from behind on the right (full maneuver counts appear in Table~\ref{tab:app_localization}). Across both clips, listeners nonetheless differentiated the two trajectories in the expected direction: among the \num{36} respondents who chose a travel direction in both clips, \num{13} classified both directions correctly (\textit{O1} overtaking, \textit{O2} oncoming) versus only \num{2} who inverted both (exact binomial $p = 0.0074$), while \num{17} selected overtaking in both clips. Because the right-handed coordinate transformation (Equation~\ref{eq:coord_trans}) was active during stimulus capture, this asymmetry is not caused by an inverted coordinate basis; plausible, unisolated contributors include front-to-back ambiguity along the cone of confusion under static, non-individualized generic \acp{HRTF} without head tracking or visual anchors \cite{blauertSpatialHearingPsychophysics1996} and right-hand traffic priors favoring left-side overtaking over right-side oncoming traffic, although the two-clip design does not separate these factors from clip-specific spectral differences.

\subsubsection{Exploratory Playback-Hardware Comparison}

Stratified by self-reported playback device (Figure~\ref{fig:hazard_localization}c, Table~\ref{tab:app_exploratory}), headphone listeners achieved higher lateral accuracy than speaker listeners in both \textit{O1} (\qty{86.2}{\percent} vs.\ \qty{69.6}{\percent}; Yates $p = 0.2638$) and \textit{O2} (\qty{89.7}{\percent} vs.\ \qty{52.2}{\percent}; \num[retain-explicit-plus]{+37.5} percentage points, \qty{95}{\percent} \ac{CI} $[+12.9, +57.8]$, Yates $p = 0.0067$, Fisher exact $p = 0.0040$). For exact maneuver classification, headphones likewise outperformed speakers in \textit{O1} (\qty{65.5}{\percent} vs.\ \qty{30.4}{\percent}; \num[retain-explicit-plus]{+35.1} percentage points, \qty{95}{\percent} \ac{CI} $[+7.7, +55.9]$, Yates $p = 0.0255$, Fisher exact $p = 0.0245$), whereas both groups remained near \qty{23}{\percent} in \textit{O2} (\qty{24.1}{\percent} vs.\ \qty{21.7}{\percent}; Fisher exact $p = 1.0000$), indicating that front-to-back reversals in \textit{O2} persisted even over headphones. Loudspeaker crosstalk, particularly on closely spaced smartphone or tablet speakers used by \num{12} of the \num{23} speaker listeners, offers a plausible explanation for the degradation of binaural cues, though self-selected hardware groups prevent causal attribution.

\subsection{Perceived Realism and Cabin-Isolation Condition}

\begin{figure*}[ht]
	\centering
	\includegraphics[width=\textwidth]{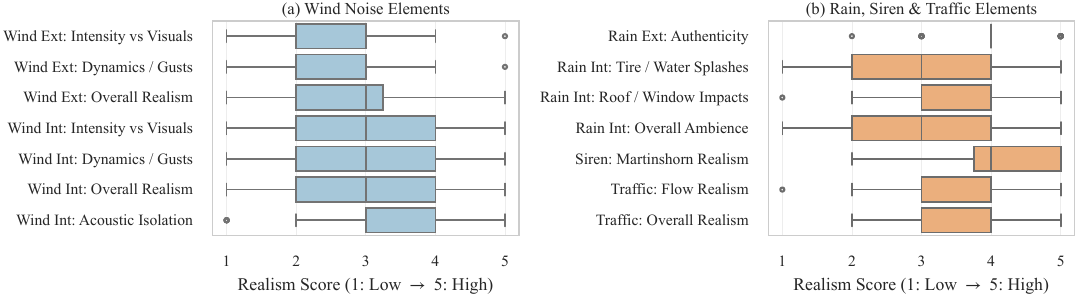}
	\caption{Perceived realism ratings on a 5-point Likert scale ($N = 52$). ``Martinshorn'' denotes the European two-tone emergency siren; interior wind and rain items reflect the cabin-isolation perspective.}
	\label{fig:realism}
\end{figure*}

Across \num{14} sound items rated on a \num{5}-point scale (``Not realistic at all'' to ``Very realistic''; Figure~\ref{fig:realism}), participant-level mean realism was $3.22 \pm 0.69$ (median \num{3.18}, \ac{IQR} \numrange{2.70}{3.79}). The two-tone emergency siren and exterior rain achieved the highest ratings (means \num{4.13} and \num{4.04}; medians \num{4.0}, tied with traffic flow and overall traffic), whereas exterior wind intensity and gusts received the lowest (medians \num{2.0}). Participant-level realism did not differ significantly between headphone and speaker listeners (Hodges--Lehmann difference, HL, \num{-0.21}, \qty{95}{\percent} \ac{CI} $[-0.64, +0.21]$, $p = 0.2568$; Table~\ref{tab:app_exploratory}).

\subsubsection{Cabin-Isolation Condition (Interior vs.\ Exterior Perspective)}

\begin{figure}[ht]
	\centering
	\includegraphics[width=\columnwidth]{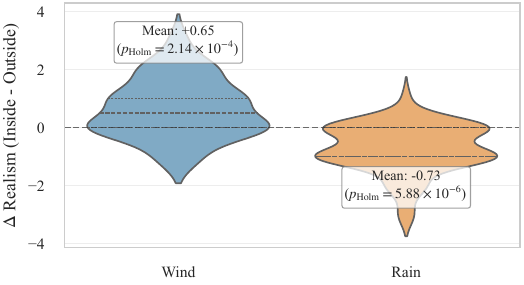}
	\caption{Paired realism difference ($\text{Inside} - \text{Outside}$ cabin-isolation condition, $N = 52$) for continuous wind (\num[retain-explicit-plus]{+0.65}) versus precipitation (\num{-0.73}).}
	\label{fig:echo_chamber}
\end{figure}

Switching from exterior to interior perspective shifted perceived realism of wind and rain in opposite directions (Figure~\ref{fig:echo_chamber}, Table~\ref{tab:survey_stats}): wind ratings improved by \num[retain-explicit-plus]{+0.65} points ($p_{\text{Holm}} = 2.14 \times 10^{-4}$), whereas rain ratings decreased by \num{-0.73} points ($p_{\text{Holm}} = 5.88 \times 10^{-6}$). Because toggling perspective simultaneously changes camera pose, source balance, separate interior wind adjustments (Section~\ref{sec:wind_synthesis}), and offline cabin biquad filtering, these shifts reflect the composite interior presentation rather than $H_{\text{cabin}}(z)$ alone. In particular, the lower interior-rain rating highlights airborne-filtered precipitation as a clear modeling priority, plausibly due to the absence of structure-borne raindrop impacts on roof and windshield glass.

\subsection{Single-Stimulus Highway Speed Estimation}

\begin{figure}[ht]
    \centering
    \includegraphics[width=\columnwidth]{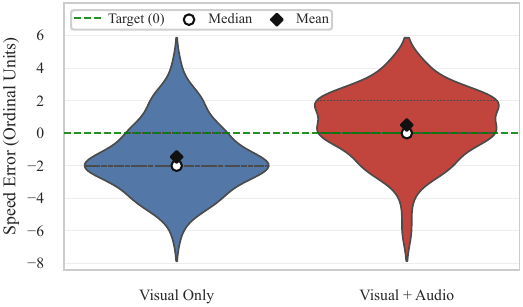}
    \caption{Signed bracket-based speed estimation error
    (adjacent brackets separated by \num{2} coded units; zero denotes
    the single \qtyrange{100}{110}{\km\per\hour} target bracket, $N=52$)
    under \textit{Visual Only} and \textit{Visual + Audio},
    showing quartiles, medians (circles), and means (diamonds).}
    \label{fig:speed_estimation}
\end{figure}

Participants estimated the speed of a single \qtyrange{100}{110}{\km\per\hour} highway clip on six ordered brackets ($\le 50$ to $\ge$\,\qty{140}{\km\per\hour}; coded in \num{2}-unit bracket steps centered at zero on the target bracket, representing ordinal bracket error rather than direct metric error in km/h; Figure~\ref{fig:speed_estimation}). Under \textit{Visual Only}, participants systematically underestimated speed (median signed error \num{-2} units, mean $-1.46 \pm 2.06$). In the subsequent \textit{Visual + Audio} presentation, estimates shifted upward by \num[retain-explicit-plus]{+1.96} coded units ($p_{\text{Holm}} = 5.07 \times 10^{-8}$; exact tie-aware permutation $p = 1.55 \times 10^{-11}$; Table~\ref{tab:survey_stats}), moving the median signed error to \num{0} (mean $+0.50 \pm 2.05$).

By contrast, evidence for improved estimation accuracy was inconclusive. Mean absolute error changed from \num{2.08} to \num{1.58} units (paired change \num{-0.50}, with \num{24} participants closer to target, \num{12} farther, and \num{16} tied), yielding $p_{\text{Holm}} = 0.0374$ under the tie-corrected normal-approximation Wilcoxon test without continuity correction ($p = 0.0382$ with continuity correction). Because \num{35} of the \num{36} non-zero absolute-error differences shared exact magnitude \num{2}, an exact tie-aware sign-flip permutation test yielded $p = 0.0531$ (exact sign test $p = 0.0652$; Appendix~\ref{app:survey}). Likewise, exact-bracket hits changed from \qty{21.2}{\percent} (\num{11}/\num{52}) to \qty{34.6}{\percent} (\num{18}/\num{52}) without reaching significance (exact McNemar $p = 0.2295$), and \qty{44.2}{\percent} (\num{23}/\num{52}) selected a bracket above the target once audio was enabled. Thus, the clear result was an upward shift in speed estimates relative to the preceding silent presentation rather than improved estimation accuracy, accompanied by frequent overestimation. Because only one speed level was tested in fixed silent-first order at uncontrolled listener volume, order effects and playback gain cannot be separated from acoustic cues in this design (Section~\ref{sec:discussion}).

\subsubsection{Exploratory Subgroup and Loudness Checks}

Three exploratory checks examined crash-sound loudness and prior driving experience (complete test statistics in Table~\ref{tab:app_exploratory}). First, \qty{76.9}{\percent} of participants (\num{40}/\num{52}) rated the collision sound as too quiet, with no monotonic association between collision-loudness ratings and visual-only speed error (Spearman $r_s = 0.028$, $p = 0.8442$). Second, audio-condition absolute speed error did not differ significantly between regular drivers ($n = 36$, $1.61 \pm 1.42$) and infrequent drivers ($n = 16$, $1.50 \pm 1.37$; $p = 0.8507$). Third, regular sim-racers ($n = 12$) and non-racers ($n = 40$) did not differ significantly in overall realism (\num{3.32} vs.\ \num{3.19}, $p = 0.4339$) or visual-only speed error (\num{1.83} vs.\ \num{2.15}, $p = 0.5378$); sim-racers showed lower audio-condition absolute speed error (\num{0.83} vs.\ \num{1.80} coded units, unadjusted $p = 0.0318$), an unadjusted exploratory observation in a small subgroup.

\subsection{Discussion and Methodological Limitations}
\label{sec:discussion}

Taken together, the exploratory study indicates that lightweight client-side audio synthesis already provides perceptually useful driving cues in stock \ac{CARLA}, while revealing concrete synthesis priorities and three methodological boundaries on what the present experimental design can establish.

\paragraph{Perceptual Findings and Engineering Implications}
The large differences in out-of-view hazard identification between the audio-enabled and preceding silent clips (\qty[retain-explicit-plus]{+96.2}{\pp} for the approaching ambulance and \qty[retain-explicit-plus]{+44.2}{\pp} for the overtaking truck) are consistent with multisensory alerting literature showing that auditory cues compensate for line-of-sight and \ac{FOV} restrictions \cite{hoMultisensoryDriverImplications2008}. From an architectural standpoint, this suggests that even direct-path \ac{OpenAL} rendering without ray-traced geometric occlusion can deliver salient situational-awareness cues for visually obstructed traffic. Similarly, the upward shift in highway speed estimates (\num[retain-explicit-plus]{+1.96} coded units, moving the median error from \num{-2} to \num{0}) aligns directionally with prior simulator studies linking missing vehicle noise to lower perceived speed \cite{horswillDevelopmentValidationApplication1999, meratDrivingSimulatorStudy2011, hellierInfluenceAuditoryFeedback2011}. At the same time, the inconclusive change in absolute error (exact permutation $p = 0.0531$) and the fact that \qty{44.2}{\percent} of participants selected a bracket above target with audio underscore that loudness calibration and curve compression (Sections~\ref{sec:tpin_synthesis} and~\ref{sec:wind_synthesis}) are critical: uncalibrated rolling or wind levels can push judgments past the true speed rather than improving estimation accuracy.

Several item-level ratings map directly onto specific modeling assumptions in Sections~\ref{sec:framework} and~\ref{sec:eval_obj}. Most notably, switching into the cabin improved perceived wind realism (\num[retain-explicit-plus]{+0.65}) but reduced rain realism (\num{-0.73}). This divergence is consistent with the physical scope of our two-biquad filter (Section~\ref{sec:cabin_validation}): airborne spectral muffling (combined with interior pitch lowering) approximates muffled exterior wind plausibly, whereas interior rain is dominated by structure-borne droplet impacts on windshield glass and roof sheet metal that an airborne filter alone cannot recreate. Likewise, the low median realism for exterior wind (\num{2.0}) and the \qty{76.9}{\percent} ``too quiet'' rating for collision sounds point to immediate, low-cost tuning priorities in the configuration file, namely introducing organic gust modulation for ambient wind and lowering the collision impulse divisors $I_{\text{div}}$ (or applying dynamic range compression) to match visual impact severity.

Finally, the exploratory playback-hardware contrast in lateral localization (\qty{89.7}{\percent} on headphones vs.\ \qty{52.2}{\percent} on speakers in \textit{O2}, where \num{12} of \num{23} speaker listeners used closely spaced smartphone or tablet speakers) reinforces the deployment guideline in Section~\ref{sec:spatial_formulation}. Binaural \ac{HRTF} rendering preserves \acp{ITD} and \acp{ILD} effectively over headphones, whereas multi-speaker simulator rigs should disable \ac{HRTF} processing and rely on native loudspeaker panning to avoid transaural crosstalk degradation.

\paragraph{Methodological Limitations}
Three boundaries qualify the interpretation of these results. First, pure-audio longitudinal localization remains asymmetrically constrained by static, non-individualized generic \acp{HRTF}. While lateral side identification reached \qty{78.8}{\percent} and \qty{73.1}{\percent} and exact maneuver classification reached \qty{50.0}{\percent} (\qty{65.5}{\percent} on headphones) for the overtaking-left stimulus (\textit{O1}), exact accuracy dropped to \qty{23.1}{\percent} for the oncoming-right stimulus (\textit{O2}), with \qty{38.5}{\percent} of participants reversing the oncoming vehicle in \textit{O2} to an overtaking trajectory. This asymmetry is consistent with front-to-back reversals along the cone of confusion in the absence of head tracking or visual context \cite{blauertSpatialHearingPsychophysics1996} and potentially with right-hand traffic priors favoring rear-left overtaking over front-right oncoming traffic, neither of which was isolated across the two tested clips. Evaluating dynamic head tracking or individualized \acp{HRTF} in an interactive setup is therefore needed to assess potential improvements in longitudinal localization accuracy.

Second, several experimental contrasts were confounded or presented in a fixed order. Presenting \textit{Visual Only} before \textit{Visual + Audio} without counterbalancing introduces task-familiarity carryover, and comparing audio against silence does not separate the benefit of spatialized rendering from a simple monaural alert. Likewise, the Mode~1 versus Mode~0 cabin comparison varies listener pose, gain offsets, and pitch simultaneously rather than toggling $H_{\text{cabin}}(z)$ alone, and speed estimation tested a single \qtyrange{100}{110}{\km\per\hour} stimulus.

Third, uncalibrated consumer playback hardware cannot substitute for interactive \ac{HITL} driving evaluation. Uncontrolled playback levels and loudspeaker crosstalk are plausible contributors to the observed hardware difference in \textit{O2} (\qty{52.2}{\percent} vs.\ \qty{89.7}{\percent}) and speed overestimation above \qty{110}{\km\per\hour} (\qty{44.2}{\percent}), neither of which was isolated experimentally. Because no steering, braking, gaze, or physiological presence metrics were collected, claims regarding closed-loop driving behavior, immersion, or simulator validity require dedicated interactive \ac{HITL} experiments incorporating counterbalanced condition orders, monaural and filter-off ablation controls, calibrated \ac{SPL} reference levels, and multi-speed scenarios.

\section{Conclusion and Future Work}
\label{sec:con}

CARLAcoustics integrates dynamic vehicle and environmental audio into stock \ac{CARLA} through a decoupled Python and \ac{OpenAL} client, without modifying the simulator server. Rather than introducing a new physical wave solver, the framework provides a reproducible software architecture combining telemetry-driven synthesis, right-handed 3D spatialization, bounded channel management, pre-staged perspective pools, and lightweight two-biquad cabin attenuation.

The technical evaluation characterizes both the capabilities and the current boundaries of these approximations. Spectral measurements verify proportional engine harmonic scaling against the reference synthesizer. Single-vehicle cabin calibration shows that shelf-based models fit measured airborne attenuation substantially better than unbounded low-pass baselines (\qty{3.52}{\dB} \ac{RMSE} across \qty{100}{\Hz}--\qty{16}{\kHz} for both one- and two-stage filters, with the second \qty{45}{\Hz} peaking stage lowering wider-band \qty{40}{\Hz}--\qty{16}{\kHz} error from \num{4.65} to \qty{4.08}{\dB}) while quantifying low-mid-frequency shift when filtering precedes pitch resampling. Co-hosted runtime benchmarks confirm sub-\qty{10}{\ms} typical client main-loop execution (\qty{5.13}{\ms} median, \qty{6.91}{\ms} p95 at $N = 50$, measuring software step execution rather than end-to-end audio latency) under a \num{10}-vehicle spatial cap and millisecond perspective switching, alongside initialization overhead, occasional tail overruns, and a \qty{14.2}{\Hz} background traffic-state refresh rate at $N = 50$ caused by unbatched actor \ac{RPC} queries.

In the exploratory online perception study ($N = 52$), audio-enabled clips were associated with higher out-of-view hazard identification, above-chance lateral localization, and upward-shifted speed estimates relative to the preceding silent presentation of the tested highway clip, while exposing asymmetric front--back trajectory reversals under static generic \acp{HRTF} and lower interior-rain realism. These findings indicate multimedia perceptual feasibility for selected driving cues while motivating controlled interactive validation before generalizing to closed-loop driving behavior.

\subsection{Future Work}

Immediate priorities focus on controlled interactive \ac{HITL} evaluation and pipeline refinements within our open-source CARLAverse \cite{reblingCARLAverseHighlyModular2026}. Follow-up simulator experiments should incorporate counterbalanced condition orders, monaural and filter-off ablation controls, calibrated playback levels, and multi-speed profiles to isolate the effects of spatialization and filtering on driving behavior. From an engineering perspective, priority updates include switching from per-actor \ac{RPC} calls to batched world-tick snapshots and applying cabin biquad filtering downstream of pitch resampling.

Longer-term extensions include synthesizing structure-borne rain impacts, adding torque-coupled electric powertrain modulation, quantitatively benchmarking the optional granular ego-combustion synthesizer added in the public release alongside smooth gear and load crossfades, and integrating head tracking or individualized \acp{HRTF} to mitigate front--back ambiguity. To further broaden the framework's research utility, we will explore driver-oriented playback, geometric occlusion and diffraction, virtual microphone-array rendering for machine hearing, regulatory low-speed warning profiles, and cross-platform Linux benchmarks.

\section*{Code and Data Availability}

The MIT-licensed CARLAcoustics framework source code, configuration files, unit tests, and \num{50} open-licensed demonstration audio assets are publicly available at \url{https://git.ieem-ka.de/simulator-environments/carlaverse/carlacoustics} (main branch, commit 0e0192a). The runtime benchmark harness and raw timing logs are archived on the repository's performance-test branch (exact benchmark revision and log commit pinned in Appendix~\ref{app:runtime}). The unpurged pre-release study audio snapshot, prerecorded study clips, single-vehicle cabin-sweep calibration recordings, survey analysis scripts, and raw participant rows are retained internally; full aggregated study outcomes are reported in Tables~\ref{tab:survey_stats}, \ref{tab:app_localization}, and~\ref{tab:app_exploratory}.

\section*{Acknowledgments}

This work was developed in the projects KIIWI (reference number: 16DHBKI060) which is funded by the German Federal Ministry of Research, Technology and Space (BMFTR) and Real2Sim (reference number: BW7\_2199/2) which is funded by the Baden-Wuerttemberg Ministry of Economic Affairs, Labor and Tourism.

During the preparation of this work, the authors used Google Gemini and Claude Code for language editing. The authors reviewed and edited the content and take full responsibility for the publication.

\section*{Definitions, Acronyms, Abbreviations}
\vspace{7pt}
\begin{small}
\begin{acronym}[LGSVL\quad\quad]
	\acro{AD}{autonomous driving}
	\acro{API}{application programming interface}
	\acro{AV}{autonomous vehicle}
	\acro{AVAS}{acoustic vehicle alerting system}
	\acro{BVH}{bounding volume hierarchy}
	\acro{CARLA}{Car Learning to Act}
	\acro{CI}{confidence interval}
	\acro{CPU}{central processing unit}
	\acro{DIL}{driver-in-the-loop}
	\acro{DoA}{direction of arrival}
	\acro{DSP}{digital signal processing}
	\acro{EV}{electric vehicle}
	\acro{FDTD}{finite-difference time-domain}
	\acro{FFT}{fast Fourier transform}
	\acro{FIR}{finite impulse response}
	\acro{FOV}{field of view}
	\acro{FPS}{frames per second}
	\acro{HIL}{hardware-in-the-loop}
	\acro{HITL}{human-in-the-loop}
	\acro{HRTF}{head-related transfer function}
	\acro{ICE}{internal combustion engine}
	\acro{IIR}{infinite impulse response}
	\acro{ILD}{interaural level difference}
	\acro{IQR}{interquartile range}
	\acro{ISM}{image source model}
	\acro{ITD}{interaural time difference}
	\acro{JACK}{JACK Audio Connection Kit}
	\acro{LGSVL}{LG Electronics Silicon Valley Lab}
	\acro{Lidar}{light detection and ranging}
	\acro{NLOS}{non-line-of-sight}
	\acro{NVH}{noise, vibration, and harshness}
	\acro{OEM}{original equipment manufacturer}
	\acro{OpenAL}{Open Audio Library}
	\acro{PCM}{pulse-code modulation}
	\acro{PEQ}{peak equalizer}
	\acro{PSD}{power spectral density}
	\acro{PWM}{pulse-width modulation}
	\acro{Radar}{radio detection and ranging}
	\acro{RMSE}{root mean square error}
	\acro{RPC}{remote procedure call}
	\acro{RPM}{revolutions per minute}
	\acro{SNR}{signal-to-noise ratio}
	\acro{SPL}{sound pressure level}
	\acro{SVM}{support vector machine}
	\acro{TPIN}{tire-pavement interaction noise}
	\acro{UNECE}{United Nations Economic Commission for Europe}
	\acro{VR}{virtual reality}
	\acro{VRU}{vulnerable road user}
	\acro{VST}{Virtual Studio Technology}
	\acro{WBT}{wave-based technique}
	\acro{XR}{extended reality}
\end{acronym}
\end{small}

\printbibliography

\clearpage
\appendices

\section{Nomenclature}
\label{app:nomenclature}

Table~\ref{tab:nomenclature} summarizes the mathematical symbols, variables, and units used throughout this paper, grouped by modeling and evaluation domain. Standard statistical notations ($N$, $n$, $p$) are retained in Section~\ref{sec:eval_sub} and Appendix~\ref{app:survey} and listed separately from kinematic and acoustic variables.

\begin{table*}[t]
	\centering
	\caption{Summary of Mathematical Symbols, Variables, and Units Used in CARLAcoustics and Its Evaluation}
	\label{tab:nomenclature}
	\scriptsize
	\setlength{\tabcolsep}{3.5pt}
	\renewcommand{\arraystretch}{1.12}
	\begin{tabularx}{\linewidth}{@{} l L l @{\hspace{12pt}} l L l @{}}
		\toprule
		\textbf{Symbol} & \textbf{Description} & \textbf{Unit / Domain} & \textbf{Symbol} & \textbf{Description} & \textbf{Unit / Domain} \\
		\midrule
		\multicolumn{6}{@{}l}{\textit{\textbf{Spatial Geometry, Doppler, and Audio Backend}}} \\
		$\mathbf{p}_L, \mathbf{p}_S, \mathbf{p}_i$ & 3D position of listener, source, emitter $i$ & $\text{m}$ &
		$c$ & Ambient speed of sound in air & $\text{m/s}$ \\
		$\mathbf{v}_L, \mathbf{v}_S, \mathbf{v}_i$ & 3D translational velocity vectors & $\text{m/s}$ &
		$d, d_{\text{ref}}, d_{\max}$ & Source--listener, reference, and max.\ distance & $\text{m}$ \\
		$v = \|\mathbf{v}\|$ & Scalar translational vehicle speed & $\text{m/s}$ &
		$\rho, G_{\text{att}}$ & OpenAL roll-off factor; distance attenuation & -- \\
		$\mathbf{u}_{SL}$ & Unit line-of-sight vector (source $\to$ listener) & -- &
		$R_{\text{data}}, R_{\text{max}}$ & Outer telemetry radius; inner render radius & $\text{m}$ \\
		$\mathbf{u}_{\text{at},L}, \mathbf{u}_{\text{up},L}$ & Listener forward and up orientation vectors & -- &
		$N_{\text{max}}$ & Max.\ concurrently rendered vehicles (cap) & -- \\
		$\mathbf{M}_{\text{C}\to\text{AL}}$ & CARLA-to-OpenAL basis-change matrix & -- &
		$\mathbf{s}_L, \mathbf{s}_i$ & Listener and point-source spatial state tuples & -- \\
		\addlinespace[0.25em]
		\multicolumn{6}{@{}l}{\textit{\textbf{Drivetrain Kinematics and Telemetry-Driven Synthesis}}} \\
		$r_{\text{w}}, C_{\text{w}}$ & Wheel radius and circumference ($2\pi r_{\text{w}}$) & $\text{m}$ &
		$a_{\text{g}}, a_{\text{p}}$ & Gain and pitch scaling factors (ICE / EV) & -- \\
		$n_{\text{w}}$ & Wheel rotational frequency ($v / C_{\text{w}}$) & $\text{s}^{-1}$ &
		$b, b_{\text{p}}$ & Reference / activation shaft speeds & $\text{min}^{-1}$ \\
		$i_{\text{g}}, i_0, i_{\text{tot}}$ & Active gear, final drive, and total ratio & -- &
		$\gamma$ & Implemented power-law gain exponent & -- \\
		$g, u_{\mathrm{th}}$ & Active gear index; normalized throttle & $\mathbb{Z},\, [0,1]$ &
		$\delta_{\text{g}}, \delta_{\text{p}}$ & Additive gain and pitch curve offsets & -- \\
		$n, n_0$ & Shaft speed; reference shaft speed & $\text{min}^{-1}$ &
		$G_{(\cdot)}, P_{(\cdot)}$ & Linear OpenAL gain and pitch multipliers & -- \\
		$f_0, f_i, f_L$ & Emitted, $i$-th firing-order, Doppler frequency & $\text{Hz}$ &
		$\Delta G_{\text{persp}}$ & Interior/exterior perspective gain offset & -- \\
		$f_{\text{slot}}, f_{\text{fund}}$ & EV rotor-slot and fundamental inverter freq. & $\text{Hz}$ &
		$v_0, v_{\text{th}}$ & Rolling reference speed; wind onset speed & $\text{m/s}$ \\
		$N_{\text{cyl}}, N_{\text{slots}}$ & Engine cylinder count; motor slot/pole count & -- &
		$a_{\text{s}}, \delta_{\text{s}}, a_{\text{s,p}}$ & Surface-contact gain scale, offset, pitch slope & $(\text{s/m})^{1/2}$, --, $\text{s}$ \\
		$P_{\text{ac}}, P_{\text{tire}}$ & Radiated acoustic power (ICE, tire) & $\text{W}$ &
		$a_{\text{w}}, \delta_{\text{w}}$ & Ego wind ramp slope and additive offset & $\text{s/m}$, -- \\
		$L_{\text{ice}}, L_{\text{tire}}$ & Radiated combustion and tire \ac{SPL} & $\text{dB}$ &
		$D_{\text{w}}, w$ & Surface wetness and ambient wind intensity & $[0,100]$ \\
		$k, a$ & Empirical ICE and TPIN speed exponents & -- &
		$I, I_{\text{div}}, G_0$ & Collision impulse, tier divisor, base gain offset & $\text{N}\cdot\text{s}$, $\text{N}\cdot\text{s}$, -- \\
		$S_{\text{e},1}, S_{\text{e},2}$ & EV continuous hum and inverter whine layers & -- &
		$F_{\text{Gain}}, F_{\text{tire}}$ & Linearized ICE and TPIN amplitude factors & -- \\
		\addlinespace[0.25em]
		\multicolumn{6}{@{}l}{\textit{\textbf{Cabin DSP Filtering and Acoustic Verification}}} \\
		$H_{\text{cabin}}, H_{\text{effective}}$ & Cabin biquad cascade; pitch-shifted response & -- &
		$\textit{IL}(f), \Delta$ & Insertion loss; residual ($\textit{IL}_{\text{sim}} - \textit{IL}_{\text{meas}}$) & $\text{dB}$ \\
		$H_{\text{shelf}}, H_{\text{peq}}$ & High-shelf and peaking equalizer stages & -- &
		$p_{\text{ext}}, p_{\text{int}}$ & Complex exterior and interior sound pressures & $\text{Pa}$ \\
		$f_c, G_{\text{shelf}}, S$ & High-shelf corner freq., gain, and slope & $\text{Hz}$, $\text{dB}$, -- &
		$H_1(f)$ & Welch transfer estimator ($S_{xy} / S_{xx}$) & -- \\
		$f_{\text{peq}}, G_{\text{peq}}, Q$ & Peaking EQ center freq., gain, quality factor & $\text{Hz}$, $\text{dB}$, -- &
		$S_{xy}, S_{xx}$ & Cross- and auto-power spectral densities & $\text{Pa}^2/\text{Hz}$ \\
		$p$ & OpenAL playback pitch resampling factor & $[0.5, 2.0]$ &
		$f_{0,\text{c}}, f_{0,\text{e}}$ & Estimated fundamental freq.\ (\textit{c\_sim}, \textit{e\_sim}) & $\text{Hz}$ \\
		$f_s, \Delta f$ & Audio sampling rate; FFT/Welch bin spacing & $\text{Hz}$ &
		$r_{1/3}$ & \num{1}/\num{3}-octave Welch PSD correlation & $[-1,1]$ \\
		\addlinespace[0.25em]
		\multicolumn{6}{@{}l}{\textit{\textbf{Runtime Characterization and Perception Study (Sections~\ref{sec:runtime_eval} and~\ref{sec:eval_sub})}}} \\
		$T_{\text{target}}, T_{\text{poll}}, T_{\text{step}}$ & Target step period; poll and audio-step durations & $\text{ms}$ &
		$\alpha, p_{\text{raw}}, p_{\text{Holm}}$ & Significance level; raw and Holm-adjusted $p$ & $[0,1]$ \\
		$\Delta t_{\text{poll}}, \Delta t_{\text{sleep}}$ & Background poll yield and loop pacing sleeps & $\text{ms}$ &
		$\chi^2_{\text{cc}}, W, U$ & McNemar/Yates, Wilcoxon, Mann--Whitney stats & -- \\
		$N$ & Spawned traffic vehicles (Sec.~\ref{sec:runtime_eval}); sample size (Sec.~\ref{sec:eval_sub}) & -- &
		$r_{\text{rb}}, r_s$ & Rank-biserial effect size; Spearman correlation & $[-1,1]$ \\
		$n, n_{\neq 0}, k$ & Subgroup size; non-zero pairs; binomial hits & -- &
		$n_{00}, n_{01}, n_{10}, n_{11}$ & Paired McNemar contingency cell counts & -- \\
		\bottomrule
	\end{tabularx}
\end{table*}

\section{Cabin Calibration: Measurement and Diagnostic Details}
\label{app:cabin}

The single lateral-incidence exterior/interior pass pair was recorded at \qty{48}{\kHz} (\num{32}-bit IEEE float \ac{PCM}) with fixed preamplifier gain, fixed loudspeaker drive level, and the same omnidirectional microphone across both positions to minimize transducer mismatch (\qty{13.36}{\s} aligned length, \num{-7132}-sample lag). Welch transfer estimation used $H_1(f) = S_{xy}(f) / S_{xx}(f)$ (where $S_{xy}(f)$ is the exterior-to-interior cross-spectral density and $S_{xx}(f)$ is the exterior auto-spectral density) with \num{8192}-sample Hann windows (\qty{171}{\ms} segments), \qty{50}{\percent} overlap, and frequency bin spacing $\Delta f = 5.86\text{\,Hz}$, aggregated across \num{29} standard \num{1}/\num{3}-octave bands (\qty{25}{\Hz}--\qty{16}{\kHz}; Table~\ref{tab:cabin_validation_metrics}). Coherence averaged \num{0.09} (median \num{0.02}) over \qtyrange{20}{40}{\Hz}, \num{0.44} over \qtyrange{40}{100}{\Hz}, \num{0.37} over \qty{100}{\Hz}--\qty{1}{\kHz}, \num{0.31} over \qtyrange{1}{8}{\kHz}, and \num{0.40} over \qtyrange{8}{16}{\kHz} (overall \qty{100}{\Hz}--\qty{16}{\kHz} mean \num{0.36}), reflecting sequential passes and non-stationary sweep segments. Above \qty{1}{\kHz}, mean insertion loss was \qty{31.59}{\dB} under $H_1$ versus \qty{25.56}{\dB} under auto-\ac{PSD} ratios, illustrating estimator sensitivity.

The operational shelf response transitions at roughly \qtyrange{6}{12}{\dB\per\octave} to a finite \qtyrange{31}{35}{\dB} leakage plateau, in contrast to an unbounded $K$th-order low-pass slope of $6K\text{\,dB/octave}$. Bandwise calibration residuals remained below \qty{1.0}{\dB} at \num{2}, \num{8}, \num{10}, and \qty{16}{\kHz}, while reaching \qty[retain-explicit-plus]{+8.32}{\dB} at \qty{400}{\Hz} and \qty[retain-explicit-plus]{+5.86}{\dB} at \qty{5}{\kHz}. The constant-gain baseline (\qty{28.67}{\dB}) yielded \qty{10.41}{\dB} \ac{RMSE} over \qty{40}{\Hz}--\qty{16}{\kHz}, and including the low-coherence \qty{25}{\Hz} band gave \qty{6.04}{\dB} two-stage \ac{RMSE} over \qty{25}{\Hz}--\qty{16}{\kHz} (Table~\ref{tab:cabin_baselines}). Pitch-resampling drift was evaluated across $p \in [0.50, 2.00]$ (bounded by resampled Nyquist $22.05p\text{\,kHz}$, effective shelf corner $100p\text{\,Hz}$), including the rolling cap ($p = 1.8$) and \qty{4000}{\RPM} case ($p = 2.0$). At \qty{100}{\Hz}, effective attenuation was \num{24.73}, \num{16.87}, \num{8.04}, and \qty{5.92}{\dB} for $p = 0.5$, \num{1.0}, \num{1.8}, and \num{2.0}, respectively; analytical Bristow-Johnson two-biquad \ac{RMSE} at $f_s = 44.1\text{\,kHz}$ (within \qty{0.05}{\dB} per band of the \qty{48}{\kHz} SoX sweep deconvolution in Tables~\ref{tab:cabin_baselines} and~\ref{tab:cabin_validation_metrics}) was \num{3.51}, \num{4.82}, and \qty{5.43}{\dB} at $p = 1.0$, \num{1.8}, and \num{2.0} (complete grid in Table~\ref{tab:cabin_pitch_shift}).

\begin{table}[ht]
	\centering
	\caption{Complete \num{29}-Band \num{1}/\num{3}-Octave Measured vs.\ Calibrated Cabin Insertion Loss (\qty{25}{\Hz}--\qty{16}{\kHz})}
	\label{tab:cabin_validation_metrics}
	\scriptsize
	\setlength{\tabcolsep}{2.4pt}
	\renewcommand{\arraystretch}{1.1}
	\begin{tabular}{@{}rccc@{\hspace{7pt}}rccc@{}}
		\toprule
		$f$ [Hz] & Meas. & Sim. & $\Delta$ [dB] & $f$ [Hz] & Meas. & Sim. & $\Delta$ [dB] \\
		\midrule
		\num{25.0} & \num{27.87} & \num{3.22} & \num{-24.65} & \num{1000} & \num{31.18} & \num{33.19} & \num[retain-explicit-plus]{+2.01} \\
		\num{31.5} & \num{5.62}  & \num{3.82} & \num{-1.80}  & \num{1250} & \num{30.68} & \num{33.45} & \num[retain-explicit-plus]{+2.77} \\
		\num{40.0} & \num{-4.75} & \num{3.81} & \num[retain-explicit-plus]{+8.57}  & \num{1600} & \num{31.54} & \num{33.68} & \num[retain-explicit-plus]{+2.14} \\
		\num{50.0} & \num{-0.62} & \num{5.42} & \num[retain-explicit-plus]{+6.04}  & \num{2000} & \num{33.88} & \num{33.79} & \num{-0.09} \\
		\num{63.0} & \num{8.22}  & \num{10.12}& \num[retain-explicit-plus]{+1.90}  & \num{2500} & \num{33.04} & \num{33.86} & \num[retain-explicit-plus]{+0.83} \\
		\num{80.0} & \num{20.98} & \num{13.95}& \num{-7.04}  & \num{3150} & \num{32.47} & \num{33.93} & \num[retain-explicit-plus]{+1.45} \\
		\num{100}  & \num{15.30} & \num{16.87}& \num[retain-explicit-plus]{+1.56}  & \num{4000} & \num{29.45} & \num{33.96} & \num[retain-explicit-plus]{+4.50} \\
		\num{125}  & \num{22.52} & \num{19.44}& \num{-3.08}  & \num{5000} & \num{28.14} & \num{33.99} & \num[retain-explicit-plus]{+5.86} \\
		\num{160}  & \num{26.04} & \num{22.26}& \num{-3.78}  & \num{6300} & \num{29.06} & \num{34.01} & \num[retain-explicit-plus]{+4.95} \\
		\num{200}  & \num{27.29} & \num{24.63}& \num{-2.67}  & \num{8000} & \num{33.41} & \num{34.02} & \num[retain-explicit-plus]{+0.61} \\
		\num{250}  & \num{26.56} & \num{26.64}& \num[retain-explicit-plus]{+0.08}  & \num{10000}& \num{33.80} & \num{34.02} & \num[retain-explicit-plus]{+0.23} \\
		\num{315}  & \num{23.69} & \num{28.45}& \num[retain-explicit-plus]{+4.77}  & \num{12500}& \num{29.10} & \num{34.02} & \num[retain-explicit-plus]{+4.92} \\
		\num{400}  & \num{21.69} & \num{30.01}& \num[retain-explicit-plus]{+8.32}  & \num{16000}& \num{34.98} & \num{34.03} & \num{-0.95} \\
		\num{500}  & \num{27.64} & \num{31.21}& \num[retain-explicit-plus]{+3.57}  & \multicolumn{4}{l}{} \\
		\num{630}  & \num{28.94} & \num{32.07}& \num[retain-explicit-plus]{+3.13}  & \multicolumn{3}{l}{\textbf{RMSE (\qty{100}{\Hz}--\qty{16}{\kHz})}} & \textbf{\num{3.52}} \\
		\num{800}  & \num{28.97} & \num{32.74}& \num[retain-explicit-plus]{+3.76}  & \multicolumn{3}{l}{\textbf{RMSE (\qty{40}{\Hz}--\qty{16}{\kHz})}}  & \textbf{\num{4.08}} \\
		\bottomrule
	\end{tabular}
\end{table}

\section{Runtime Platform and Benchmark Diagnostics}
\label{app:runtime}

Benchmarks were recorded in a single run against code revision 63e4af9, with the benchmark harness and raw timing logs archived on the repository's performance-test branch at commit 739be37. Trials ran on a Windows~11 workstation with an Intel Core i7-9750H (\num{6} cores / \num{12} logical threads, \qty{2.60}{\GHz}), \qty{31.8}{\GB} RAM, and an NVIDIA GeForce RTX~2070 with Max-Q Design (\qty{8.0}{\GB} VRAM), using Python~3.12.14, PyOpenAL~0.2.1, \ac{OpenAL} Soft~1.23.1, and SoX~14.4.2 for startup pre-staging (replaced in the public release by in-process SciPy biquad filtering). Each traffic-scaling window captured $>$\,\num{600} main-loop iterations; perspective switching used the Mercedes-Benz Coupe 2020 ego vehicle alternating between spectator modes~0 and~1. Independent asynchronous runs exhibited approximately \qtyrange{1}{4}{\percent} trajectory and thermal variation (e.g., at $N = 5$, mean vehicles within \qty{100}{\m} were \num{5.0} in \textit{perf-on} vs.\ \num{3.0} in \textit{perf-off}), which qualifies cross-run \ac{FPS} comparisons. Table~\ref{tab:app_runtime_diag} summarizes the auxiliary runtime diagnostics complementing Table~\ref{tab:runtime_scaling}.

\begin{table}[ht]
	\centering
	\caption{Supplementary Runtime Platform, Tail-Latency, and Perspective-Switching Diagnostics}
	\label{tab:app_runtime_diag}
	\scriptsize
	\setlength{\tabcolsep}{3.0pt}
	\renewcommand{\arraystretch}{1.15}
	\begin{tabularx}{\columnwidth}{@{} l L @{}}
		\toprule
		\textbf{Metric Category} & \textbf{Observed Values (Supplement to Table~\ref{tab:runtime_scaling})} \\
		\midrule
		Source handles & \textit{perf-on}: \numrange{113}{115} allocated ($N \ge 20$), \numrange{41}{42} actively playing; \textit{perf-off}: \numrange{185}{186} ($N \ge 30$), incl.\ env./UI handles. \\
		Audio-step tails & \textit{perf-on}: max $\le$\,\qty{7.93}{\ms} ($N \le 10$); p99 $\le$\,\qty{9.22}{\ms} ($N \in \{20, 30\}$); at $N = 50$, p95 \num{6.91}, p99 \num{15.10}, max \qty{17.82}{\ms}. \textit{perf-off} ($N \ge 20$): med \qtyrange{4.37}{6.21}{\ms}, p95 $\le$\,\qty{8.08}{\ms}. \\
		Listener callback & World-tick listener-pose callback: med \qtyrange{68.0}{93.3}{\us}, p95 $\le$\,\qty{0.21}{\ms}. \\
		Telemetry polling & \textit{perf-on} speedup \num{7.9}--\num{77.6}$\times$ ($N \ge 1$); $N \le 10$: med $<$\,\qty{0.45}{\ms}, p95 $\le$\,\qty{0.74}{\ms}; $N = 20$: \qty{14.01}{\ms} (\qty{38.7}{\Hz}); $N = 50$: \qty{58.19}{\ms} (\qty{14.2}{\Hz}, \num{142} sweeps/\qty{10}{\s}) vs.\ \textit{perf-off} \qty{498.94}{\ms} (p95 \qty{514.55}{\ms}; \qty{2.0}{\Hz}, \num{20} sweeps/\qty{10}{\s}). At $N = 5$: \textit{perf-off} \qty{38.7}{\Hz} (\num{387} sweeps) vs.\ \textit{perf-on} $\approx$\,\qtyrange{94}{100}{\Hz}. \\
		Asset staging (pre-SciPy) & \num{38} WAVs: exterior copy med \qty{115.6}{\ms} (IQR \qty{1.0}{\ms}, \qty{3.04}{\ms\per\file}); SoX~14.4.2 startup filter med \qty[group-minimum-digits=4]{5970.2}{\ms} (IQR \qty{405.1}{\ms}, \qty{157.1}{\ms\per\file}). \\
		Startup \& switch & Cold-start constructor \qtyrange{13.8}{15.8}{\s}; first-step warm-up peak \qtyrange{186.6}{223.1}{\ms}. Enter cabin: med \qty{1.27}{\ms} (IQR \num{0.07}, max \qty{1.40}{\ms}); exit outside: med \qty{6.85}{\ms} (IQR \num{0.46}, max \qty{7.08}{\ms}); post-switch steady-state med \qty{3.16}{\ms}, p95 \qty{5.93}{\ms}. \\
		Client \& server & \textit{perf-on} client: \qtyrange{1.5}{4.2}{\percent} system \ac{CPU} (\qtyrange{18.4}{49.8}{\percent} of \num{1} logical thread), \qtyrange{918}{923}{\MB} RAM (\qtyrange{918}{924}{\MB} switching). Server \ac{FPS} remained $\ge$\,\qty{88}{\FPS} across all \textit{perf-on} densities. \\
		\bottomrule
	\end{tabularx}
\end{table}

\section{Perception Study: Questionnaire Protocol, Detailed Descriptives, and Exploratory Analyses}
\label{app:survey}

\subsection*{Questionnaire Structure and Anonymity}
The online questionnaire was administered in German via LimeSurvey in the fixed block order summarized in Table~\ref{tab:app_questionnaire} (English translations of the task prompts and response scales). To preserve participant anonymity, no personally identifying fields or IP addresses were collected, and individual response rows (which include timing metadata, exact ages, and optional free-text comments) are not published; all quantitative outcomes are reported in aggregated form across Tables~\ref{tab:survey_stats}, \ref{tab:app_localization}, and~\ref{tab:app_exploratory}.

\begin{table*}[!t]
	\centering
	\caption{Structure, Fixed Presentation Order, Translated Prompts, and Response Scales of the Online Perception Questionnaire ($N = 52$)}
	\label{tab:app_questionnaire}
	\scriptsize
	\setlength{\tabcolsep}{3.2pt}
	\renewcommand{\arraystretch}{1.08}
	\begin{tabularx}{\linewidth}{@{} l >{\hsize=0.70\hsize}L >{\hsize=1.35\hsize}L >{\hsize=0.95\hsize}L @{}}
		\toprule
		\textbf{Order / Block} & \textbf{Modality \& Scenario} & \textbf{Item Focus / Prompt Summary (Translated from German)} & \textbf{Response Scale / Options} \\
		\midrule
		1. \textit{D01} (7 items) & Text only (Demographics) & Gender, age, valid car license, everyday driving frequency, sim-racing frequency, self-rated hearing, playback hardware. & Single choice (2--6 options); numeric free text for age. \\
		\addlinespace[0.15em]
		2. \textit{S01a}, \textit{S03a} & Silent video (dusk urban; multi-lane traffic) & \textit{S01}: ``Which event requires your immediate attention?'' \textit{S03}: ``Which nearby vehicle restricts a potential lane change?'' & Single choice (6 options incl.\ target hazard, distractors, and ``None of these''). \\
		\addlinespace[0.15em]
		3. \textit{O1}, \textit{O2}, \textit{O3} & Audio only (driver seat, windows open) & \textit{O1} (overtaking left), \textit{O2} (oncoming right): locate side and travel direction solely from audio; \textit{O3}: perceived vehicle class. & 7 spatial options (left/right $\times$ oncoming/overtaking/uncertain + ``Don't know''); 4 vehicle classes. \\
		\addlinespace[0.15em]
		4. \textit{R01Q01--Q05} (14 items) & Audio + video (exterior/interior wind \& rain; roadside siren/traffic) & Exterior wind (3 items: intensity match, organic gusts, overall); interior storm deceleration (4 items: + cabin insulation); exterior rain (1 item); interior wet-road rain (3 items: wet-tire spray, rain on body/glass, blend); roadside observer (3 items: Martinshorn siren, traffic flow, overall). & 5-point Likert scale: 1 (``Not realistic at all'') to 5 (``Very realistic''). \\
		\addlinespace[0.15em]
		5. \textit{R01Q06--Q07} & Audio + video (3-collision drive) & Loudness and impact appropriateness of collisions 1, 2, and 3 relative to driving speed; optional free-text remarks on sound artifacts. & 5-point scale (``Much too quiet'' to ``Much too loud''); optional free text. \\
		\addlinespace[0.15em]
		6. \textit{G01a}, \textit{G01b} & Video (static dashboard): silent, then audio & Open-road acceleration clip: ``What maximum speed was reached at the end of the sequence?'' (evaluated without audio, then repeated with audio). & 6 ordered brackets ($\le 50$, 60--70, 80--90, 100--110 [target], 120--130, $\ge 140$\,km/h). \\
		\addlinespace[0.15em]
		7. \textit{S01b}, \textit{S03b}, \textit{F01} & Audio + video (repeat of \textit{S01}, \textit{S03}) & Re-evaluation of \textit{S01} and \textit{S03} with CARLAcoustics audio enabled, followed by optional overall free-text feedback. & Identical 6 single-choice options as Block~2; optional free text. \\
		\bottomrule
	\end{tabularx}
\end{table*}

\subsection*{Statistical Estimators}
All primary inferences (Table~\ref{tab:survey_stats}) were adjusted across $m = 8$ tests with the Holm--Bonferroni step-down procedure at $\alpha = 0.05$; exploratory comparisons (Table~\ref{tab:app_exploratory}) report unadjusted two-sided $p$-values. Paired binary outcomes use exact McNemar tests (reported alongside descriptive continuity-corrected $\chi^2_{\text{cc}}$ and Newcombe paired score \qty{95}{\percent} \acp{CI} combining single-sample Wilson limits with the observed paired correlation $\phi$); single-sample proportions use two-sided exact binomial tests against \qty{50}{\percent} with Wilson \qty{95}{\percent} intervals; paired ordinal shifts use two-sided Wilcoxon signed-rank tests dropping zero differences with a tie-corrected normal approximation without continuity correction (checked via exact tie-aware sign-flip permutation tests across all $2^{n_{\neq 0}}$ sign assignments), paired Student-$t$ \qty{95}{\percent} \acp{CI} for mean paired shifts $\Delta$, and matched-pairs rank-biserial correlations $r_{\text{rb}}$; independent group comparisons use Mann--Whitney $U$ tests (with Hodges--Lehmann location shifts and exact Bauer \qty{95}{\percent} \acp{CI}) or Yates-corrected $\chi^2$ and Fisher's exact tests (with Newcombe--Wilson independent score \qty{95}{\percent} \acp{CI}); and monotonic associations use Spearman $r_s$ with deterministic Fieller-adjusted Fisher-$z$ \qty{95}{\percent} \acp{CI}.

\subsection*{Participant and Playback Breakdown}
All \num{52} participants (\num{35} male, \num{17} female; \num{51} with a valid car driver's license; \num{36} regular and \num{16} infrequent everyday drivers; \num{12} regular sim-racers and \num{40} non-racers; \num{47} reporting unrestricted hearing and \num{5} mildly restricted hearing) completed every perceptual item, including all \num{52}$\,\times\,$\num{14} $=$ \num{728} realism ratings. Among \num{50} valid numeric age entries (range \numrange{21}{75}\,years, mean $35.1 \pm 13.6$, median \num{30.5}), age groups were \numrange{18}{24} (\num{10}), \numrange{25}{34} (\num{24}), \numrange{35}{44} (\num{5}), \numrange{45}{54} (\num{4}), \numrange{55}{64} (\num{4}), and \num{65}+ (\num{3}); two implausible free-text entries were excluded from age summaries only. Headphones (\num{29}/\num{52}, \qty{55.8}{\percent}) comprised \num{17} over-ear/headset and \num{12} in-ear listeners; speakers (\num{23}/\num{52}, \qty{44.2}{\percent}) comprised \num{12} smartphone/tablet, \num{7} laptop/monitor, \num{2} stereo 2.0/2.1, and \num{2} surround/soundbar listeners.

\subsection*{Hazard Identification and Pure-Audio Maneuver Counts}
Primary paired counts and adjusted $p$-values appear in Table~\ref{tab:survey_stats}. In \textit{S01}, \num{50} participants changed from incorrect to correct and none reversed (paired counts $(1, 50, 0, 1)$; the single silent hit used mirror reflections). In \textit{S03}, paired counts were $(20, 24, 1, 7)$ (discordant odds ratio \num{24.0}). Table~\ref{tab:app_localization} reports the exact maneuver classification and response breakdown for \textit{O1} and \textit{O2}, illustrating asymmetric front--back reversals under static generic \acp{HRTF}, alongside the exploratory vehicle-class item \textit{O3} (outside the eight-test primary family), in which \num{41}/\num{52} participants (\qty{78.8}{\percent}, Wilson \qty{95}{\percent} \ac{CI} $[66.0\%, 87.8\%]$) correctly identified the heavy vehicle (truck/bus) from audio alone.

\begin{table}[ht]
	\centering
	\caption{Pure-Audio Maneuver Classification, Exploratory Vehicle-Class Identification (\textit{O3}), and Response Counts ($N = 52$)}
	\label{tab:app_localization}
	\scriptsize
	\setlength{\tabcolsep}{2.5pt}
	\renewcommand{\arraystretch}{1.15}
	\begin{tabularx}{\columnwidth}{@{} >{\hsize=0.78\hsize}L >{\hsize=0.85\hsize}L >{\hsize=0.55\hsize}L >{\hsize=1.82\hsize}L @{}}
		\toprule
		\textbf{Scenario} & \textbf{Exact (\qty{95}{\percent} CI)} & \textbf{Lateral} & \textbf{Observed Response Breakdown} \\
		\midrule
		\textit{O1} (Overtaking left) & \num{26}/\num{52} (\qty{50.0}{\percent}; $[36.9, 63.1]$) & \num{41}/\num{52} (\qty{78.8}{\percent}) & \num{26} exact; \num{6} (\qty{11.5}{\percent}) left-oncoming; \num{9} (\qty{17.3}{\percent}) left-uncertain; \num{6} right-overtaking; \num{2} right-oncoming; \num{3} unsure. \\
		\textit{O2} (Oncoming right) & \num{12}/\num{52} (\qty{23.1}{\percent}; $[13.7, 36.1]$) & \num{38}/\num{52} (\qty{73.1}{\percent}) & \num{12} exact; \num{20} (\qty{38.5}{\percent}) right-overtaking; \num{6} (\qty{11.5}{\percent}) right-uncertain; \num{6} left-oncoming; \num{2} left-overtaking; \num{6} unsure. \\
		\textit{O3} (Vehicle class, expl.) & \num{41}/\num{52} (\qty{78.8}{\percent}; $[66.0, 87.8]$) & -- & \num{41} heavy vehicle (truck/bus); \num{8} (\qty{15.4}{\percent}) passenger car; \num{1} (\qty{1.9}{\percent}) motorcycle; \num{2} (\qty{3.8}{\percent}) unsure. \\
		\bottomrule
	\end{tabularx}
\end{table}

\begin{table*}[!t]
	\centering
	\caption{Summary of Exploratory Subgroup and Correlation Analyses ($N = 52$, Unadjusted Exploratory $p$-Values; HL Denotes Hodges--Lehmann Difference)}
	\label{tab:app_exploratory}
	\scriptsize
	\setlength{\tabcolsep}{3.0pt}
	\renewcommand{\arraystretch}{1.08}
	\begin{tabularx}{\linewidth}{@{} >{\hsize=1.05\hsize}L >{\hsize=1.05\hsize}L >{\hsize=1.05\hsize}L >{\hsize=1.05\hsize}L >{\hsize=0.80\hsize}L c @{}}
		\toprule
		\textbf{Exploratory Comparison} & \textbf{Group A / Variable} & \textbf{Group B / Reference} & \textbf{Effect Size \& \qty{95}{\percent} CI} & \textbf{Test Statistic} & $p$ \\
		\midrule
		\textit{O1} Lateral accuracy (hardware) & Headphones: \num{25}/\num{29} (\qty{86.2}{\percent}) & Speakers: \num{16}/\num{23} (\qty{69.6}{\percent}) & \qty[retain-explicit-plus]{+16.6}{\pp} $[-5.7, +38.7]$ & Yates $\chi^2 = 1.25$ & \num{0.2638} \\
		\textit{O2} Lateral accuracy (hardware) & Headphones: \num{26}/\num{29} (\qty{89.7}{\percent}) & Speakers: \num{12}/\num{23} (\qty{52.2}{\percent}) & \qty[retain-explicit-plus]{+37.5}{\pp} $[+12.9, +57.8]$ & Yates $\chi^2 = 7.35$ (Fisher $p{=}0.0040$) & \num{0.0067} \\
		\textit{O1} Exact maneuver (hardware) & Headphones: \num{19}/\num{29} (\qty{65.5}{\percent}) & Speakers: \num{7}/\num{23} (\qty{30.4}{\percent}) & \qty[retain-explicit-plus]{+35.1}{\pp} $[+7.7, +55.9]$ & Yates $\chi^2 = 4.99$ (Fisher $p{=}0.0245$) & \num{0.0255} \\
		\textit{O2} Exact maneuver (hardware) & Headphones: \num{7}/\num{29} (\qty{24.1}{\percent}) & Speakers: \num{5}/\num{23} (\qty{21.7}{\percent}) & \qty[retain-explicit-plus]{+2.4}{\pp} $[-21.0, +24.0]$ & Yates $\chi^2 = 0.00$ (Fisher $p{=}1.0000$) & \num{1.0000} \\
		Overall realism (hardware, \num{14}-item mean) & Headphones: $3.11 \pm 0.66$ (med \num{3.14}) & Speakers: $3.36 \pm 0.71$ (med \num{3.21}) & HL \num{-0.21} $[-0.64, +0.21]$, $r_{\text{rb}}{=}{-}0.19$ & $U = 271.5$ & \num{0.2568} \\
		Overall realism (sim-racing, \num{14}-item mean) & Sim-racers ($n{=}12$): $3.32 \pm 0.57$ & Non-racers ($n{=}40$): $3.19 \pm 0.72$ & HL \num[retain-explicit-plus]{+0.14} $[-0.29, +0.64]$, $r_{\text{rb}}{=}{+}0.15$ & $U = 276.5$ & \num{0.4339} \\
		Visual-only speed abs.\ error (sim-racing) & Sim-racers ($n{=}12$): $1.83 \pm 1.34$ & Non-racers ($n{=}40$): $2.15 \pm 1.46$ & $r_{\text{rb}} = -0.11$ & $U = 214.0$ & \num{0.5378} \\
		Audio speed abs.\ error (sim-racing) & Sim-racers ($n{=}12$): $0.83 \pm 1.03$ & Non-racers ($n{=}40$): $1.80 \pm 1.42$ & Unadjusted small-group contrast & $U = 151.0$ & \num{0.0318} \\
		Audio speed abs.\ error (driving freq.) & Regular ($n{=}36$): $1.61 \pm 1.42$ & Infrequent ($n{=}16$): $1.50 \pm 1.37$ & $r_{\text{rb}} = +0.03$ & $U = 297.0$ & \num{0.8507} \\
		Crash loudness vs.\ visual speed error & Too quiet: \num{40}/\num{52} (\qty{76.9}{\percent}) & Visual-only signed speed error & $r_s = 0.028$ (Fisher-$z$ CI $[-0.25, +0.31]$) & Spearman $r_s$ & \num{0.8442} \\
		\bottomrule
	\end{tabularx}
\end{table*}

\subsection*{Realism, Speed-Bracket Descriptives, and Exploratory Tests}
Overall participant-level realism averaged $3.22 \pm 0.69$ (median \num{3.18}, IQR \numrange{2.70}{3.79}), with exterior wind at $2.46 \pm 1.04$ (median \num{2.0}). Paired interior-minus-exterior changes were $+0.65 \pm 1.01$ for wind (\qty{95}{\percent} CI $[+0.37, +0.93]$, $W = 52.5$, $n_{\neq 0} = 31$, \num{21} ties, $p_{\text{Holm}} = 2.14 \times 10^{-4}$) and $-0.73 \pm 0.82$ for rain (\qty{95}{\percent} CI $[-0.96, -0.50]$, $W = 12.5$, $n_{\neq 0} = 31$, \num{21} ties, $p_{\text{Holm}} = 5.88 \times 10^{-6}$).

Speed-estimation responses used six ordered brackets ($\le 50$, \numrange{60}{70}, \numrange{80}{90}, \numrange{100}{110}, \numrange{120}{130}, and $\ge$\,\qty{140}{\km\per\hour}), coded in \num{2}-unit ordinal steps around the \qtyrange{100}{110}{\km\per\hour} target. Signed error moved from median \num{-2} (IQR \num{-2} to \num{0}, mean $-1.46 \pm 2.06$) without audio to median \num{0} (IQR \num{0} to \num[retain-explicit-plus]{+2}, mean $+0.50 \pm 2.05$) with audio, a paired shift of $+1.96 \pm 1.51$ (\qty{95}{\percent} CI $[+1.54, +2.38]$, $W = 17.0$, $n_{\neq 0} = 42$, \num{10} ties, $p_{\text{Holm}} = 5.07 \times 10^{-8}$). Absolute error fell from $2.08 \pm 1.43$ to $1.58 \pm 1.39$ (paired change $-0.50 \pm 1.67$, \qty{95}{\percent} CI $[-0.97, -0.03]$, $W = 216.0$, $n_{\neq 0} = 36$ comprising \num{1} change of \num{-4}, \num{23} of \num{-2}, and \num{12} of \num[retain-explicit-plus]{+2}, with \num{16} zero ties; $r_{\text{rb}} = -0.35$). Because \num{35} of \num{36} non-zero differences tied at magnitude \num{2}, significance depended on the discrete-tie treatment: the tie-corrected normal-approximation Wilcoxon test without continuity correction gave raw and Holm $p = 0.0374$ ($p = 0.0382$ with continuity correction; it would not pass single-step Bonferroni $\alpha/8 = 0.00625$), whereas an exact tie-aware sign-flip permutation test over all $2^{36}$ sign assignments yielded $p = 0.0531$ and an exact two-sided sign test (\num{24} vs.\ \num{12}) yielded $p = 0.0652$. Exact-bracket hits rose from \num{11}/\num{52} (\qty{21.2}{\percent}) to \num{18}/\num{52} (\qty{34.6}{\percent}; McNemar counts $(25, 16, 9, 2)$, exact $p = 0.2295$), while \num{23}/\num{52} (\qty{44.2}{\percent}) selected a bracket above target with audio. Collision-loudness ratings were \num{28} ``somewhat too quiet,'' \num{12} ``much too quiet,'' \num{9} ``just right,'' and \num{3} ``somewhat too loud'' (combined too-quiet \num{40}/\num{52}, \qty{76.9}{\percent}). Table~\ref{tab:app_exploratory} summarizes all exploratory subgroup and correlation analyses.

\end{document}